\documentclass[aps,prx,reprint,superscriptaddress,nofootinbib,floatfix,preprintnumbers]{revtex4-2}

\usepackage{amsmath}
\usepackage{amssymb}
\usepackage{graphicx}
\usepackage[hidelinks]{hyperref}
\usepackage{xcolor}
\usepackage{amsthm}
\usepackage{placeins}

\newtheoremstyle{apsstatement}{}{}{\normalfont}{1em}{\itshape}{.}{ }{}

\theoremstyle{apsstatement}
\newtheorem*{theorem}{Representation-threshold theorem}

\newtheorem*{remark}{Remark}
\newtheorem{appthm}{Theorem}[section]

\newtheorem{appprop}[appthm]{Proposition}
\newtheorem{appcor}[appthm]{Corollary}

\begin{document}

\title{Geometric Memory Thresholds and Hidden Bias in Learning Equilibrium States}

\author{Tae-Geun~Kim-Morgen}
\email[Contact author: ]{tgkim@fudan.edu.cn}
\affiliation{Key Laboratory of Nuclear Physics and Ion-beam Application (MOE),
Institute of Modern Physics, Fudan University, Shanghai 200433, China}
\affiliation{Shanghai Research Center for Theoretical Nuclear Physics,
NSFC and Fudan University, Shanghai 200438, China}
\affiliation{RIKEN Center for Interdisciplinary Theoretical and Mathematical Sciences (iTHEMS),
Wako, Saitama 351-0198, Japan}

\author{Lingxiao~Wang}
\email[Contact author: ]{lingxiao.wang@riken.jp}
\affiliation{RIKEN Center for Interdisciplinary Theoretical and Mathematical Sciences (iTHEMS),
Wako, Saitama 351-0198, Japan}
\affiliation{Institute for Physics of Intelligence, Graduate School of Science,
The University of Tokyo, Bunkyo-ku, Tokyo 113-0033, Japan}

\author{Guo-Liang~Ma}
\email[Contact author: ]{glma@fudan.edu.cn}
\affiliation{Key Laboratory of Nuclear Physics and Ion-beam Application (MOE),
Institute of Modern Physics, Fudan University, Shanghai 200433, China}
\affiliation{Shanghai Research Center for Theoretical Nuclear Physics,
NSFC and Fudan University, Shanghai 200438, China}

\preprint{RIKEN-iTHEMS-Report-26}

\begin{abstract}
Autoregressive neural samplers learn equilibrium states by mapping spatial interactions onto a sequence of conditional probabilities. When each conditional depends only on the $r$ most recently generated spins, the generation order determines whether exact representation is possible. We prove that, for finite-state systems with finite energies, an exact reach-$r$ representation exists if and only if $r\ge R(\pi)$, where $R(\pi)$ is the longest bond span in generation order $\pi$, with a direct extension to many-body interactions. For a fixed interaction graph, this geometric memory threshold is identical at every finite positive temperature, independent of the correlation length. Below it, every bond longer than $r$ loses its direct coupling in the learned Hamiltonian, while trained spin models develop many-body terms and compensating pair interactions predicted analytically at high temperature. These compensating terms can sustain correlations across missing bonds. Structural errors can persist even when the effective sample size is high and standard observables are accurately reproduced. Without reference samples, a local test based on mixed log-probability differences identifies exactly the omitted bonds across all models tested. Guided by the theorem, our folded-shell order in two dimensions and the Karakhanyan-Riordan order in three dimensions reduce the required reach from volume scaling to interface-area scaling. On the $12^3$ Ising lattice, a single model trained at this threshold achieves effective sample size above 0.9 across criticality. After importance reweighting, threshold models at $L=4,8,12$ yield effective critical exponents consistent with Wolff simulations at the same sizes.
\end{abstract}

\maketitle

\section{Introduction}
\label{sec:intro}

Learning to sample an equilibrium state requires representing the statistical dependencies encoded by its Hamiltonian. Autoregressive neural samplers build this representation one spin at a time, producing independent draws from the learned distribution with computable probabilities~\cite{wu2019,sharir2020}. Neural samplers can be trained variationally from Boltzmann weights without target samples~\cite{nicoli2020,albergo2019,kanwar2020,Wang:2026pmv}, while reweighting or a Metropolis test can correct residual bias~\cite{nicoli2020,nicoli2021}. These features are useful near criticality, where local Monte Carlo updates suffer from critical slowing down~\cite{hohenberg1977} and cluster methods offer relief for suitable interaction structures~\cite{swendsen1987,wolff1989,kandel1990}. The effectiveness of neural samplers depends on how faithfully they can encode the target interactions.

In an autoregressive sampler, the generation order maps spatial interactions onto dependencies along a one-dimensional chain. Processing the full history can become costly. For the dense variational autoregressive network~\cite{wu2019}, an implementation that re-evaluates the whole network at every generated spin costs $O(N^3)$ operations per configuration of $N$ spins~\cite{bialas2022,bialas2025_3d}. This cost has motivated hierarchical generation~\cite{bialas2025_3d,bialas2022}, Hamiltonian-informed inputs~\cite{biazzo2024}, and joint sampling of patches~\cite{bialas2026}. Local attention~\cite{beltagy2020,zhong2026flashvan} and causal convolutions~\cite{wavenet2016} reduce this cost by restricting each conditional to a finite part of the past. We consider a contiguous history of the last $r$ generated sites and call $r$ the reach. Since spatial neighbors can lie far apart on the chain, shortening the reach can exclude interactions needed by the target. The question is how short the reach can be while preserving the Boltzmann distribution, and whether this limit is set by thermal correlations or by interaction geometry.

Spatial locality alone does not settle this question. A sequential conditional sums over future spins and thereby induces effective interactions among the surviving variables. By the Markov property, conditioning on the generated spins bonded to ungenerated spins screens out the rest of the past~\cite{besag1974,lauritzen1996}. Earlier work exploits this structure through local fields and conditioning sets~\cite{biazzo2024,zhong2026flashvan,biazzo2023,dinesh2023}, while local architectures relate approximation quality to depth and correlation length~\cite{delbono2025}. This screening identifies a sufficient set of inputs but does not establish the shortest contiguous history or prove that a smaller reach fails. Weak dependence at short correlation length also need not vanish exactly.

We prove that, for finite-state systems with finite energies and Hamiltonians containing only on-site terms and irreducible pair interactions, the Boltzmann distribution admits an autoregressive representation with reach $r$ if and only if $r\ge R(\pi)$. Here $R(\pi)$ is the longest bond span $|\pi(x)-\pi(y)|$ along generation order $\pi$, equal to the bandwidth of the ordered interaction graph~\cite{chinn1982}. For a fixed Hamiltonian, this geometric memory threshold is unchanged at every finite positive temperature, independently of the thermal correlation length. It determines exact representability before training and is distinct from sampling and learning barriers associated with complex energy landscapes~\cite{ciarella2023,ghio2024}. Sufficient reach removes this structural obstruction, while network capacity and optimization still govern the accuracy attained in practice.

The theorem is architecture-independent. We examine its consequences for trained distributions with a local-attention sampler whose reach is set by the attention width and the number of layers. In the two-dimensional Ising, Potts, and clock systems we examined, the effective sample size drops sharply one step below the threshold when many bonds fall beyond reach. When the generation order, boundary conditions, lattice size, and depth are varied, the separation follows the threshold of each setting. The same threshold appears in a multilayer perceptron that takes the spins in the window directly as input, without attention. When only a few bonds are lost, however, the effective sample size can remain high.

For a positive model distribution $q$, the learned dimensionless Hamiltonian $\mathcal H_q=-\ln q+\mathrm{const}$ reveals what is lost below the threshold. Every target bond longer than the reach has zero conditional interaction. In trained spin models, conditional interactions and many-body terms absent from the target appear near the missing bonds. For the Ising model, a high-temperature expansion predicts which nearby pairs acquire interactions at second order. Removing one such interaction from the trained distribution reduces the correlations across two missing bonds at criticality.

Even with missing bonds, some trained models have deviations in all five standard observables within the ranges found at or above the threshold on the same target. We call this hidden bias. Mixed differences of the model log probability measure the conditional interactions directly and yield a target-bond presence test without reference samples. This test complements global assessments of sampler accuracy~\cite{nicoli2021,deldebbio2021}.

The threshold also provides a design principle for efficient sampling, namely to choose an order that shortens the longest bond without changing the target. On the periodic $L\times L$ lattice, raster order has threshold $L(L-1)$. Isoperimetric bounds imply that at some step at least $2L-1$ generated spins are bonded to ungenerated ones, so no order goes below $2L-1$. Even in raster order there are only $O(L)$ such spins, but the earliest of them can lie $L(L-1)$ steps back along the generation chain. Our folded-shell order brings all these spins within $2L-1$ steps, a minimum also attained by known orders~\cite{paterson1991}. The required reach thus changes from volume scaling to interface-area scaling. In an exact matrix product representation of a two-dimensional quantum state, entanglement entropy proportional to the interface size requires a bond dimension that grows at least exponentially with that size~\cite{schollwock2011,stoudenmire2012}. In autoregressive sampling, a contiguous window must reach the earliest generated spin still bonded to an ungenerated one.

The order also sets the computational cost. For untrained single-layer models at $L=128$ with the reach set to each order's threshold, folded-shell reduces sampling time by a factor of 15 and peak allocated memory during sampling by a factor of 34 relative to raster. In three dimensions, the Karakhanyan-Riordan order likewise attains the optimal reach of order $L^2$ on even-sided cubic lattices. With this order, a single trained model approximates the $12^3$ Ising distribution near criticality with a normalized effective sample size above 0.9 across all 11 evaluated temperatures spanning the critical region.

Section~\ref{sec:theory} proves the representation-threshold theorem and shows how boundary conditions and generation orders affect the threshold. Section~\ref{sec:trained} examines the threshold and hidden bias in trained distributions. Section~\ref{sec:results} presents the computational cost of different generation orders and three-dimensional sampling. Section~\ref{sec:discussion} discusses the reach required at finite accuracy and extensions to other interaction structures and continuous fields.

\section{Threshold for exact representation}
\label{sec:theory}

What reach does an autoregressive model that conditions only on the most recent contiguous past need to capture every interaction of a Boltzmann distribution? The reach must extend to the earlier-generated endpoint of the bond that the generation order stretches furthest. With any shorter reach, no model can represent the target exactly. This reach is fixed by the interaction graph and the generation order alone and is the same at every finite positive temperature.

\subsection{Boltzmann target and sequential conditionals}
\label{sec:theory-A}

Let $\Lambda$ be the set of sites of a finite lattice, $\mathcal B$ its set of bonds, and $N$ the number of sites. Each spin $\sigma_x$ takes values in a finite set with at least two elements. The target is the Boltzmann distribution
\begin{equation}
\begin{aligned}
p(\boldsymbol\sigma)&=\frac{1}{Z}e^{-\mathcal H(\boldsymbol\sigma)},\\
\mathcal H(\boldsymbol\sigma)&=\sum_{x\in\Lambda}U_x(\sigma_x)+\sum_{\{x,y\}\in\mathcal B}U_{xy}(\sigma_x,\sigma_y).
\end{aligned}
\label{eq:target}
\end{equation}

The inverse temperature is absorbed into the dimensionless Hamiltonian $\mathcal H=\beta H$, and $\mathcal H$ is taken to be finite on every configuration, so every configuration has positive probability. The interaction graph $(\Lambda,\mathcal B)$ is specified by the lattice and the Hamiltonian. Because the bond terms $U_{xy}$ may differ from bond to bond, Eq.~\eqref{eq:target} covers the Ising, Potts, and clock models as well as discrete spin glasses with disordered couplings.

An autoregressive model fixes a generation order $\pi$ and produces the spins one at a time. Let $\pi(x)\in\{1,\dots,N\}$ be the generation step of site $x$ and $x_t=\pi^{-1}(t)$ the site generated at step $t$, so that $\pi(x_t)=t$. For any order,
\begin{equation}
p(\boldsymbol\sigma)=\prod_{t=1}^{N}p(\sigma_{x_t}\mid\sigma_{x_1},\dots,\sigma_{x_{t-1}})
\label{eq:factorization}
\end{equation}
is an identity. At step $t$, sites before $t$ form the past and sites after $t$ form the future.

\begin{figure}[t]
\centering
\includegraphics[width=\columnwidth]{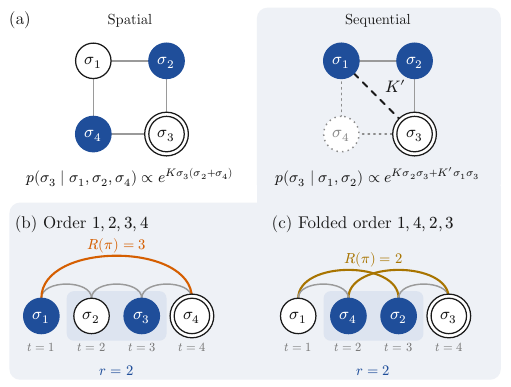}
\caption{Conditionals and generation chains of the zero-field four-spin Ising ring with $K\neq0$. Double circles mark the current spin, blue circles the spins its conditional depends on, and white circles the other given spins. The shaded region groups the sequential conditional in (a) with its unrolled chains in (b) and (c). (a) $\sigma_1$ drops out of the left spatial conditional but remains in the right sequential conditional of the order $1,2,3,4$ through $K'$ (dashed), produced by summing over the future $\sigma_4$ (dotted). (b) and (c) The ring unrolled in generation order, with the window of reach $r=2$ (blue band) at the last step $t=4$. (b) The window covers $\sigma_2,\sigma_3$ but misses $\sigma_1$, the endpoint of the bond of span $R(\pi)=3$ (orange). (c) In the folded order, $R(\pi)=2$, and $\sigma_1$, outside the window, is bonded only to spins already generated.}
\label{fig:conditioning}
\end{figure}

We call the conditionals in Eq.~\eqref{eq:factorization} sequential conditionals. A sequential conditional differs from the spatial conditional, in which all other spins are fixed. Consider the zero-field four-spin Ising ring with $\sigma_i=\pm1$, $\mathcal H=-K(\sigma_1\sigma_2+\sigma_2\sigma_3+\sigma_3\sigma_4+\sigma_4\sigma_1)$, and $K=\beta J$. The four sites form the ring on the left of Fig.~\ref{fig:conditioning}(a), with bond set $\mathcal B=\{\{1,2\},\{2,3\},\{3,4\},\{4,1\}\}$. The spatial conditional of $\sigma_3$ keeps only its bonds to its two neighbors,
\begin{equation}
p(\sigma_3\mid\sigma_1,\sigma_2,\sigma_4)=p(\sigma_3\mid\sigma_2,\sigma_4)\propto e^{K\sigma_3(\sigma_2+\sigma_4)} .
\label{eq:ring-spatial}
\end{equation}

The non-neighbor $\sigma_1$ drops out, screened by the fixed neighbors~\cite{besag1974,lauritzen1996}. When the spins are generated in the order $1,2,3,4$, however, the sequential conditional of $\sigma_3$ fixes only the past $\sigma_1,\sigma_2$ and sums over the future $\sigma_4$:
\begin{equation}
\begin{aligned}
p(\sigma_3\mid\sigma_1,\sigma_2)&\propto e^{K\sigma_2\sigma_3}\sum_{\sigma_4=\pm1}e^{K\sigma_4(\sigma_1+\sigma_3)}\\
&\propto e^{K\sigma_2\sigma_3+K'\sigma_1\sigma_3},\\
K'&=\tfrac12\ln\cosh 2K .
\end{aligned}
\label{eq:ring-sequential}
\end{equation}

Summing over the future spin $\sigma_4$ is a real-space decimation that creates an effective coupling $K'$ between $\sigma_1$ and $\sigma_3$ absent from the original Hamiltonian. Since $K'>0$ whenever $K\ne0$, flipping $\sigma_1$ at fixed $\sigma_2$ changes the probability that $\sigma_3=+1$. Generating $\sigma_3$ therefore requires the value of $\sigma_1$ even though the two spins are not directly coupled. At the last step, the sum over $\sigma_4$ in Eq.~\eqref{eq:ring-sequential} reappears as the denominator of its conditional probability, canceling the induced coupling in the product of the two conditionals. This last step, however, only distributes the probability already assigned to each three-spin configuration between the two possible values of $\sigma_4$. On general lattices, summing over future spins can induce effective interactions involving several past spins at once~\cite{biswal2026}.

\subsection{Bond span and representation-threshold theorem}
\label{sec:theory-B}

Which past spins can remain in a sequential conditional? In the ring, $\sigma_1$ remained because it was bonded to the summed future spin $\sigma_4$. On a general lattice, too, only past spins bonded to the current or a future spin can remain in the conditional. We call the set of all such spins the effective past. Conditioning on these spins screens out the rest of the past~\cite{besag1974,lauritzen1996} (Appendix~\ref{app:frontier}).

The positions of these spins along the generation order become visible when the lattice is laid out on a line in that order [Figs.~\ref{fig:conditioning}(b) and~\ref{fig:conditioning}(c)]. On this chain, the two endpoints of a bond $\{x,y\}$ lie $\lvert\pi(x)-\pi(y)\rvert$ steps apart. We call this value the span of the bond and write the longest span as
\begin{equation}
R_{\mathcal B}(\pi)=\max_{\{x,y\}\in\mathcal B}\lvert\pi(x)-\pi(y)\rvert ,
\label{eq:bandwidth}
\end{equation}
dropping the subscript and writing $R(\pi)$ when the bond set is clear from context. If there are no bonds, we set $R(\pi)=0$ (Appendix~\ref{app:frontier}). In graph theory this is the bandwidth of the interaction graph under the ordering $\pi$~\cite{chinn1982}. Two sites that are neighbors on the lattice can lie far apart on the chain.

The reach $r$ is a nonnegative integer. Each conditional is a normalized probability distribution that can depend only on spins within the last $r$ positions of the generation chain. We place no limit on the size of the network or on how it is trained. If the conditionals can be chosen freely for each step and each configuration in the window, can their product represent the target exactly?

\begin{theorem}
\label{thm:threshold}
On a finite lattice, let the Hamiltonian be finite on every configuration, and let no bond term be a sum of two single-spin terms. Then for any generation order $\pi$ and any integer $r\ge0$, the target~\eqref{eq:target} can be represented exactly as a product of conditionals with reach $r$ if and only if $r\ge R(\pi)$.
\end{theorem}

The second assumption means that every bond actually couples its two spins. Ising, Potts, and clock bonds satisfy it whenever the coupling constant is nonzero (Appendix~\ref{app:nondeg}).

\paragraph*{Sufficiency.}
If at step $t$ a past site $x$ ($\pi(x)<t$) is bonded to a current or future site $y$ ($\pi(y)\ge t$), then $t-\pi(x)\le\pi(y)-\pi(x)\le R(\pi)$. The effective past therefore lies within the most recent $R(\pi)$ steps. In Fig.~\ref{fig:conditioning}(c), when the last spin $\sigma_3$ is generated, $\sigma_1$ lies outside the window of $r=2$. However, the bonds of $\sigma_1$ go only to the already generated $\sigma_2$ and $\sigma_4$, so $p(\sigma_3\mid\sigma_1,\sigma_4,\sigma_2)=p(\sigma_3\mid\sigma_4,\sigma_2)$. Earlier work has likewise used the interaction structure to construct local fields~\cite{biazzo2024,biazzo2023} or to restrict the conditioning set~\cite{zhong2026flashvan,dinesh2023,biswal2026}.

\paragraph*{Necessity.}
If a product of conditionals equals the target, summing over the spins from the last step backward shows that each model conditional must equal the corresponding sequential conditional of the target (Appendix~\ref{app:threshold}). Representation is therefore impossible if a sequential conditional depends on the past outside the window at even a single step.

Summing over future spins can induce an effective coupling that cancels a direct bond in a sequential conditional (see Appendix~\ref{app:threshold} for an example). Such cancellation is impossible for a longest bond. Let $x$ and $y$ be its earlier and later endpoints, respectively. If $x$ were bonded to a site generated after $y$, that bond would span more than $R(\pi)$ steps. Hence, by the time $y$ is generated, all other neighbors of $x$ are already fixed. Summing over the future therefore produces no new factor depending on $\sigma_x$, and $\sigma_x$ enters the conditional only through the direct bond. Because $U_{xy}$ is not a sum of two single-spin terms, normalizing over $\sigma_y$ cannot remove this dependence. For some values, changing $\sigma_x$ changes the log odds of $\sigma_y$, so the conditional depends on a spin $R(\pi)$ steps back, outside any window with $r<R(\pi)$.

At the last step of Fig.~\ref{fig:conditioning}(b) there is no future to sum over, and the target conditional is $p(\sigma_4\mid\sigma_1,\sigma_2,\sigma_3)\propto e^{K\sigma_4(\sigma_1+\sigma_3)}$. Flipping $\sigma_1$ from $-1$ to $+1$ changes the log odds of $\sigma_4$ by $4K$. A model with $r=2$ does not have $\sigma_1$ in its window and must therefore give the same conditional in both cases.

The threshold is set by interaction geometry, not by thermal correlations. Multiplying a bond term by any finite $\beta>0$ does not turn it into a sum of two single-spin terms. For a fixed $H$, the threshold $R(\pi)$ is therefore the same at every finite positive temperature, however the correlation length $\xi(T)$ changes.

The magnitude of the error below the threshold, however, can depend on temperature. For the two past configurations in the example of Fig.~\ref{fig:conditioning}(b), the target probabilities of $\sigma_4=+1$ differ by $\lvert\tanh(2K)\rvert/2$. Since the $r=2$ model cannot distinguish these configurations, the larger of the two absolute errors is at least $\lvert\tanh(2K)\rvert/4$. This bound decreases linearly with $\lvert K\rvert$ at high temperature but remains positive at every finite positive temperature for $J\ne0$.

The theorem decides whether an exact representation exists. For $r<R(\pi)$, a distributional error remains that training cannot remove (Appendix~\ref{app:threshold}). For $r\ge R(\pi)$, the representational capacity of a particular network and the success of training are not guaranteed.

\subsection{Boundary conditions and generation orders}
\label{sec:theory-C}
\label{sec:orderings}

\begin{figure*}[t]
\centering
\includegraphics[width=\textwidth]{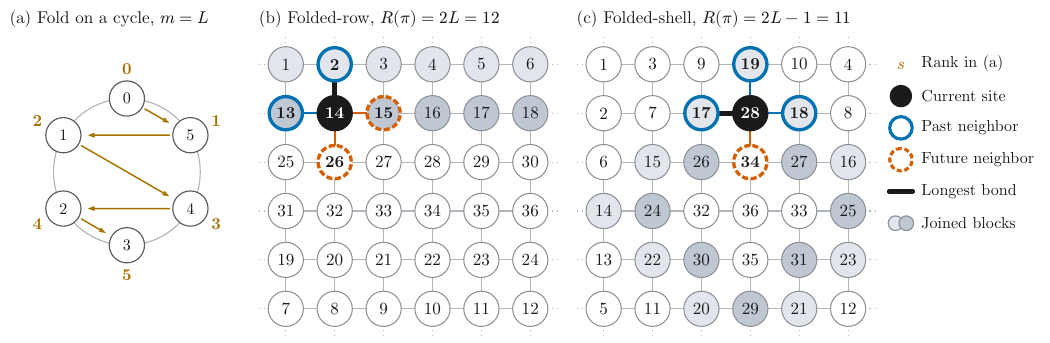}
\caption{The two folded orders on the $L=6$ periodic lattice. (a) Fold of a cycle with six elements. Numbers inside the circles are cycle elements, and numbers outside are visiting ranks. Panel (a) numbers both elements and ranks from zero. (b) Folded-row and (c) folded-shell generation ranks. Gray fill marks the two generation blocks joined by the longest bond (the lighter one generated first), which are two rows in (b) and the two shells at distance 3 and 4 from the base site in (c). Dotted lines indicate the periodic boundaries.}
\label{fig:folded-orders}
\end{figure*}

Since $R_{\mathcal B}(\pi)$ is set by the bond set and the generation order, changing either one can change the threshold. Throughout this subsection, we consider an $L\times L$ square lattice with $L\ge3$ and nearest-neighbor bonds only. Raster order starts from the first row and visits each row from left to right~\cite{wu2019,pixelcnn2016}. With open boundaries, the vertical bonds have the longest span, $L$. With boundaries periodic in both directions (periodic boundaries below), bonds joining the first and last rows are added, and their span $L(L-1)$ becomes the threshold. For the same bulk interactions, the wrap-around bonds alone raise the threshold at $L=16$ from 16 to 240.

Changing only the order, with the target unchanged, also changes the threshold. With periodic boundaries the rows form a cycle. Raster order cuts this cycle at one place and lays it out in a line, so the bonds at the cut end up at the two ends of the chain. Label the elements of a cycle of length $m$ by $1,\dots,m$ and visit them alternately on the two sides of element 1, in the order $1,m,2,m-1,\dots$ as in Fig.~\ref{fig:conditioning}(c). Elements adjacent on the cycle then lie within two positions of each other~\cite{linlin2011}. We call this visiting order a fold [Fig.~\ref{fig:folded-orders}(a)]. The folded-row order reads each row from left to right as in raster order and applies the fold only to the order in which the rows are visited [Fig.~\ref{fig:folded-orders}(b)]. The threshold of folded-row order is $2L$~\cite{paterson1991}.

No order goes below $2L-1$ on the periodic lattice~\cite{linlin2011,litaoshen1981}. In any order, the effective past contains at least $2L-1$ spins at some step~\cite{paterson1991}, and the window must cover them all. With open boundaries the corresponding minimum is $L$, which raster order already attains~\cite{chinn1982,chvatalova1975}.

Orders that attain $2L-1$ are already known. A spiral order that fills the distance shells in turn attains it for every $L$~\cite{paterson1991}, and the Karakhanyan-Riordan isoperimetric order attains it for even $L$~\cite{riordan1998,bezrukov2009,otachi2011}. The folded-shell order uses the same distance shells but applies the fold within each shell [Fig.~\ref{fig:folded-orders}(c)]. It groups the sites at equal lattice distance from a base site into distance shells, generates the shells from the nearest outward, and folds each shell. It attains $2L-1$ for every $L\ge3$ with the same fold as folded-row (Appendixes~\ref{app:D3} and~\ref{app:D4}). Each shell occupies a contiguous stretch of the generation chain, and almost every bond joins two consecutive shells, so its span is the size of the earlier shell plus the offset between the places of its two endpoints within their shells. The largest shell, reached when the diamond around the base site meets the periodic boundary, holds $2L-2$ sites, and on it the offset is at most 1. This gives the span $2L-1$ of the bond joining ranks 17 and 28 in Fig.~\ref{fig:folded-orders}(c).

The size of the effective past alone does not determine the required reach. A contiguous window must extend back to the earliest spin in the effective past. For example, on the $L=16$ periodic lattice, the maximum size of the effective past is 32 spins for both raster and folded-row orders, yet their required reaches are 240 and 32, respectively. Folded-shell order reduces both quantities to 31. Minimizing the maximum size of the effective past over all generation orders gives the pathwidth of the interaction graph~\cite{kinnersley1992}, while minimizing the required reach gives its bandwidth. On the periodic square lattice, both minima equal $2L-1$~\cite{ellis2008,paterson1991}, and the folded-shell order attains them simultaneously.

Visiting spatially close sites in succession does not by itself lower the threshold. Snake order traverses the first row from left to right and reverses direction on each successive row~\cite{teoh2024,cataldi2021}, and Hilbert order follows a recursive space-filling curve~\cite{cataldi2021}. Both keep successively generated sites close on the lattice. Yet on the $L=16$ periodic lattice both have threshold 255, larger than the 240 of raster order. With open boundaries the Hilbert threshold is 213, against 16 for raster.

Diagonal order visits the antidiagonals in order of increasing $i+j$, where $i$ and $j$ are the row and column indices. Within each antidiagonal, it proceeds in order of increasing $i$. With periodic boundaries, both snake and diagonal orders place the endpoints of bonds joining the first and last rows far apart along the generation chain. The locations and number of the longest bonds differ between the two orders.

\begin{table}[t]
\caption{Threshold $R(\pi)$ on the full bond set of the $L=16$ square lattice, before any spin is fixed, by generation order and boundary condition. All values are computed directly from the definitions. In the two folded orders, removing the wrap-around bonds leaves interior bonds of the same span, so the threshold does not decrease with open boundaries. Values and definitions for other orders are given in Appendixes~\ref{app:D5} and~\ref{app:D6}.}
\label{tab:order-bandwidths}
\small
\renewcommand{\arraystretch}{1.0}
\begin{ruledtabular}
\begin{tabular}{lcc}
Generation order & Periodic & Open \\
\colrule
raster & 240 & 16 \\
snake & 255 & 31 \\
diagonal & 191 & 16 \\
Hilbert & 255 & 213 \\
folded-row & 32 & 32 \\
folded-shell & 31 & 31 \\
\end{tabular}
\end{ruledtabular}
\end{table}

Even for the same target and the same reach, the order decides representability. On the $L=16$ periodic lattice, $r=31$ permits exact representation under folded-shell order and excludes it under folded-row order. The experiments in Sec.~\ref{sec:trained} fix the first generated spin. Bonds to that site then become single-spin terms. With periodic boundaries, fixing the first spin lowers the thresholds of snake and Hilbert to 253 and 249, respectively, and the other values in Table~\ref{tab:order-bandwidths} remain unchanged (Appendix~\ref{app:D6}). Section~\ref{sec:trained} examines whether the difference between the two folded orders appears in trained samplers.

\section{Learned distributions and~hidden~bias}
\label{sec:trained}

How does the threshold affect trained samplers? We call a model with $r=R$ a threshold model.

In the threshold pairs we examined, the effective sample size (ESS) separates across the threshold. When only one or two bonds are missing, the standard observables can fall within the range of the models at or above the threshold, yet those bonds have vanished from the learned Hamiltonian. This loss can be detected without reference samples.

\subsection{Threshold controls}
\label{sec:trained-A}
\label{sec:methods}

We designed the training experiments to control the reach while keeping the network architecture fixed across generation orders, boundary conditions, and lattice sizes. The architecture excludes access to spins beyond the prescribed reach and allows unit changes in reach for a single layer. We therefore build a local-attention transformer~\cite{vaswani2017,beltagy2020,jiang2023} sampler whose reach is set by the width of a causal mask, and call it LatticeGPT. We place the sites on a chain in generation order and feed the preceding spin at the current input position. A single layer with a causal mask of width $w$ then reads the preceding $w$ spins. Each additional layer extends the receptive field by $w-1$ positions, as in the receptive-field calculation for convolutional networks~\cite{araujo2019}. The reach of $\ell$ layers is
\begin{equation}
r=\ell(w-1)+1,
\label{eq:reach}
\end{equation}
and a single layer has $r=w$. Any model that restricts its reach in this way permits the same test, whether or not it uses attention. Appendix~\ref{app:E6} repeats the threshold pairs with a multilayer perceptron that takes the spins in the window directly as input, and gives the architecture details.

The sampler is trained without target samples, from the Hamiltonian and its own samples alone, by jointly lowering the variational free energy at several temperatures~\cite{wu2019,lizhangpan2026,jordan1999}. The sampler learns the target with the first generated site fixed. The threshold $R$ in this section is therefore the value on the bond set after this fixing, described at the end of Sec.~\ref{sec:theory-C} (Appendix~\ref{app:nondeg}). We summarize the difference between the learned distribution $q_\theta(\cdot\mid\beta)$ (with model parameters $\theta$) and the target at inverse temperature $\beta$ by the effective sample size (ESS) of the importance weights~\cite{nicoli2020,bialas2025_3d,abbott2023}. For samples $\boldsymbol\sigma^{(i)}$, $i=1,\dots,n$, generated by the model,
\begin{equation}
\omega_i=\frac{e^{-\beta H(\boldsymbol\sigma^{(i)})}}{q_\theta(\boldsymbol\sigma^{(i)}\mid\beta)},\qquad
\mathrm{ESS}=\frac{\bigl(\sum_{i}\omega_i\bigr)^2}{n\sum_{i}\omega_i^2}.
\label{eq:ess}
\end{equation}

If the model equals the target, the weights are constant and ESS $=1$. The partition function cancels in the ratio of weights, so the ESS needs no reference values~\cite{elvira2022}. Appendixes~\ref{app:E1}, \ref{app:E2}, \ref{app:E3}, and~\ref{app:F2} give the details of training and evaluation.

Unless otherwise stated, we evaluate the two-dimensional Ising and three-state Potts models at their infinite-system critical temperatures, $T=2/\ln(1+\sqrt2)$ and $T=1/\ln(1+\sqrt3)$, respectively, and the 12-state clock model at $T=0.89$.

\begin{figure}[t]
\centering
\includegraphics[width=\columnwidth]{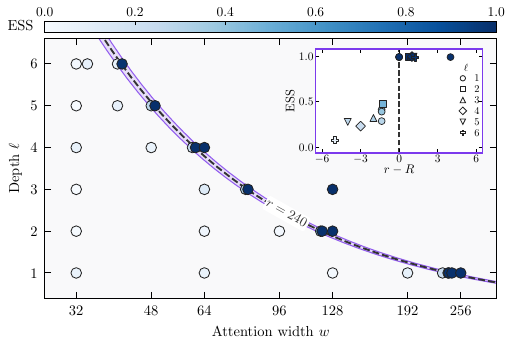}
\caption{ESS of periodic $L=16$ Ising models in raster order versus depth $\ell$ and attention width $w$. Each point is the mean of one to three models trained at the same $(\ell,w)$. The dashed curve is $r=\ell(w-1)+1=R$, with $r<R$ below it. The inset shows models with $\lvert r-R\rvert\le6$ (shaded band) against $r-R$. Marker shape indicates depth. Points at the same $r-R$ are offset horizontally by depth for visibility.}
\label{fig:ising-depth-window}
\end{figure}

We first fix the target and the generation order and vary the reach through the depth and the attention width. Figure~\ref{fig:ising-depth-window} shows the ESS of 43 separately trained models (Appendix~\ref{app:E5}) on the periodic $L=16$ Ising lattice in raster order ($R=240$) with depth $1\le\ell\le6$ and various attention widths $w$. Across the depths tested, the sharp change in the ESS follows the dashed curve $r=\ell(w-1)+1=R$. Below this curve ($r<R$) no model can represent the target exactly, whereas for $r\ge R$ exact representation is possible. As demonstrated in the inset, increasing the attention width of a single layer by one step, from 239 to 240, raises the mean ESS from 0.37 to 0.99.

\begin{figure}[t]
\centering
\includegraphics[width=\columnwidth]{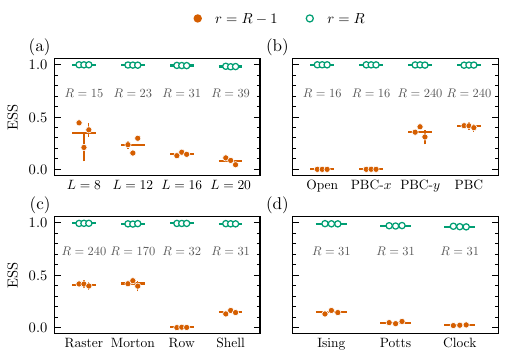}
\caption{ESS of single-layer models at $r=R-1$ (filled orange circles) and $r=R$ (open green circles). Each category shows its threshold $R$. (a) ESS as a function of lattice size (periodic boundaries, folded-shell order). (b) ESS for different boundary conditions ($L=16$, raster order). Periodic boundary conditions apply along both axes (PBC), only along the raster direction (PBC-$x$), or only along the other axis (PBC-$y$). (c) ESS for different generation orders (periodic, $L=16$). Morton order is given in Appendix~\ref{app:D6}, Row is folded-row, and Shell is folded-shell. (d) ESS for different spin models (periodic, $L=16$, folded-shell order). Panels (a) to (c) show Ising models. Points denote models, vertical bars $\pm1$ standard error, and horizontal bars three-seed means. For the 12-state clock model in (d), one of two runs was selected for each base seed (Appendix~\ref{app:E3}).}
\label{fig:threshold-pairs}
\end{figure}

The separation in Fig.~\ref{fig:ising-depth-window} is seen for a single setting with threshold 240. As shown in Sec.~\ref{sec:theory-C}, the threshold changes with lattice size, boundary condition, and generation order. Figure~\ref{fig:threshold-pairs} shows, for 12 threshold pairs that vary these three factors and the spin model, single-layer models at $r=R-1$ and $r=R$, one for each of three base seeds per reach. In these pairs, shortening the reach by one step below the threshold leaves at least 12 bonds of span longer than $r$ outside the reach. In every pair the ESS separates sharply across that pair's threshold. Among the models shown, all $r=R-1$ models have ESS at most 0.45, and all $r=R$ models at least 0.96.

Changing the lattice size moves the threshold along $R=2L-1$, from 15 to 39 [Fig.~\ref{fig:threshold-pairs}(a)]. In this size sweep, the ESS separation grows as more bonds fall beyond reach. The number of such bonds increases with $L$ as 12, 20, 28, and 36, and the mean ESS below the threshold falls from 0.34 to 0.08. The mean ESS of the threshold models stays at 0.98 or above.

Boundary conditions set the threshold through span, not through the number of bonds [Fig.~\ref{fig:threshold-pairs}(b)]. In raster order, a boundary periodic only along the row direction $x$ and one periodic only along the column direction $y$ add the same number of bonds. Wrap-around bonds along $x$ have span $L-1$ and leave the open-boundary $R=16$ unchanged, whereas wrap-around bonds along $y$ have span $L(L-1)$ and raise $R$ to 240. Under all four boundaries the ESS separates at the respective threshold.

Changing the generation order changes the threshold of the same target from 240 to 31 [Fig.~\ref{fig:threshold-pairs}(c)]. Under each of the four orders, the ESS separates across the corresponding threshold. The contrast at the end of Sec.~\ref{sec:theory-C} appears here as well. The same reach $r=31$ is one step below the threshold under folded-row, with ESS at most 0.004, and at the threshold under folded-shell, with ESS of 0.99 or above.

This result is not limited to the Ising model [Fig.~\ref{fig:threshold-pairs}(d)]. For the same folded-shell threshold pair, the ESS of the three-state Potts model is 0.04 to 0.06 below the threshold and 0.97 at it. For the selected 12-state clock models, the ESS is 0.02 to 0.03 below the threshold and 0.96 to 0.97 at it.

\subsection{Hidden bias and the learned Hamiltonian}
\label{sec:trained-B}

\begin{figure*}[t]
\centering
\includegraphics[width=\textwidth]{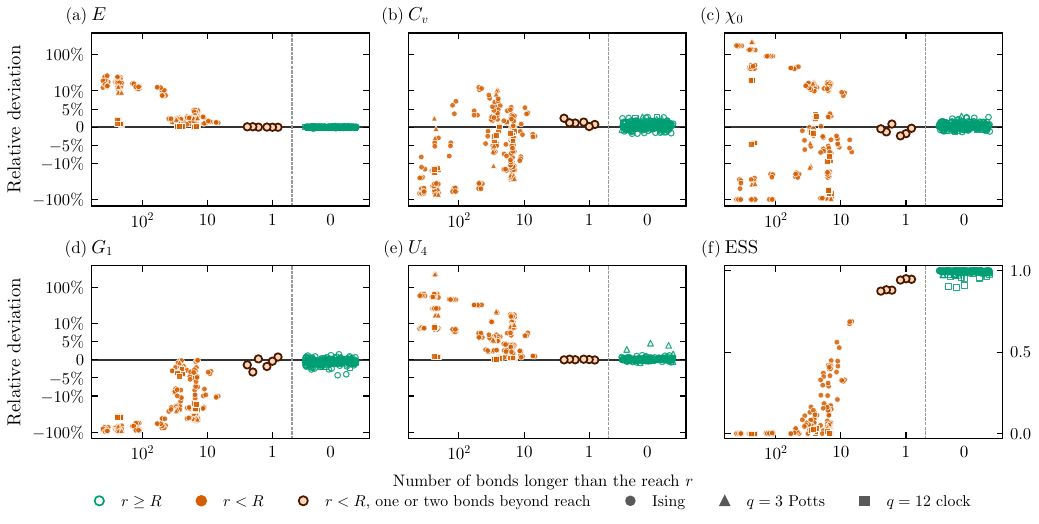}
\caption{Observables and ESS of 426 two-dimensional Ising, Potts, and clock models. Panels (a) to (e) show relative deviations from the reference values of, in order, the mean energy $E$, specific heat $C_v$, magnetization fluctuation $\chi_0$, Fourier power $G_1$, and Binder cumulant $U_4$. Because $E$ is negative, a positive deviation means a lower energy. Panel (f) shows the ESS. The horizontal axis counts bonds of span greater than $r$. Open green markers denote $r\ge R$ and filled orange markers $r<R$. Positive bond counts decrease from left to right on a logarithmic scale, with zero shown separately. The vertical axes in (a) to (e) are linear for absolute deviations up to 10\% and logarithmic beyond. Dark edges mark the six models with one or two bonds beyond reach. Marker shape indicates the spin model.}
\label{fig:observables-by-regime}
\end{figure*}

All threshold pairs in Sec.~\ref{sec:trained-A} lose at least 12 bonds below the threshold, and in the size controls the ESS is lower when more bonds are missing. Conversely, when few bonds are missing, a model below the threshold can come close to the target, and its bias may stay hidden from the usual checks. To test whether the ESS and the standard observables still identify such models when only one or two bonds are missing, we use 426 two-dimensional models trained with single-layer LatticeGPT. Of these, 204 are at or above the threshold and 222 below it. Each of the three base seeds contributes one model to each of 142 settings of Ising ($L=8$ to 20), Potts, and clock ($L=16$) (Appendix~\ref{app:E4}).

The five observables are the mean energy $E$, the specific heat $C_v$, the magnetization fluctuation $\chi_0$, the Fourier power $G_1$ at the smallest nonzero wave number, and the Binder cumulant $U_4$. We compute them from samples generated by each model trained on the fixed-spin target, without reweighting or Metropolis correction. Appendixes~\ref{app:F1} and~\ref{app:F2} give their definitions and reference values.

Figure~\ref{fig:observables-by-regime} shows the deviation of each observable from its reference value, with models below the threshold arranged by the number of bonds of span longer than $r$. Models at or above the threshold follow the reference values in all five observables, within 0.5\% for the energy and 5\% for the others. The deviations below the threshold are mostly much larger. In 218 of the 222 models below the threshold, the energy is lower, the Binder cumulant larger, and $G_1$ smaller than the reference values. In these models, neighboring spins are more strongly aligned than in the reference, and fluctuations at the wavelength of the lattice size are weaker. All four exceptions occur in models with only one or two missing bonds.

Across the 426 models, no single ESS cutoff separates the models on the two sides of the threshold for all three spin systems. The ESS of Ising models below the threshold reaches 0.949, whereas that of clock models at or above the threshold drops to 0.897.

On the periodic $L=16$ Ising lattice, the snake and diagonal orders (Appendix~\ref{app:D6}) lose one and two bonds, respectively, one step below the threshold. All three models trained with each order have an ESS of at least 0.87. For both models trained with seed 125, the deviation in each of the five observables lies within the corresponding range of the 51 models at or above the threshold on the same target (Appendix~\ref{app:E6}). The energy and Binder cumulant, in particular, differ from their reference values by less than 0.05\%. We use the term \emph{hidden bias} for an error in the interaction structure that goes unnoticed in standard observables.

To see how this bias arises in the two models trained with seed 125, we compare their learned dimensionless Hamiltonians $\mathcal H_q=-\ln q+\mathrm{const}$ with the target Hamiltonian. This comparison is possible because the log probability $\ln q$ of an autoregressive sampler can be computed exactly.

To read the interactions in $\mathcal H_q$ that involve both spins $x$ and $y$, we fix the rest of the configuration $\boldsymbol\eta$. We then take the mixed difference (Appendix~\ref{app:threshold}, Eq.~\eqref{eq:B2}) over two state pairs $(a,b)$ and $(a',b')$ of the two spins. With $q(a,b,\boldsymbol\eta)$ denoting the probability of the configuration with $\sigma_x=a$, $\sigma_y=b$, and the rest $\boldsymbol\eta$, the mixed difference of the learned distribution is
\begin{equation}
\begin{aligned}
&\Delta_{xy}\ln q(a,b;a',b'\mid\boldsymbol\eta)\\
&\quad=\ln q(a,b,\boldsymbol\eta)+\ln q(a',b',\boldsymbol\eta)\\
&\qquad-\ln q(a,b',\boldsymbol\eta)-\ln q(a',b,\boldsymbol\eta).
\end{aligned}
\label{eq:mixed-q}
\end{equation}

This mixed difference is the discrete analogue of an off-diagonal entry of the Hessian of $\ln q$~\cite{zheng2023}. The normalization constant and all terms that do not involve both $x$ and $y$ cancel, including the effective local fields induced by the background $\boldsymbol\eta$. The remaining terms measure the conditional interaction between the two spins, including contributions from many-body interactions. In a model of reach $r$, $\Delta_{xy}\ln q$ of a pair with span longer than $r$ is exactly zero for every $\boldsymbol\eta$ and every pair of states.

For Ising spins ($\sigma=\pm1$), we evaluate Eq.~\eqref{eq:mixed-q} at $(a,b)=(+1,+1)$ and $(a',b')=(-1,-1)$ and divide by $4$ so that the result can be compared directly with coupling constants,
\begin{equation}
C_{xy}(\boldsymbol\eta)=\frac14\,\Delta_{xy}\ln q(+,+;-,-\mid\boldsymbol\eta).
\label{eq:conditional-interaction}
\end{equation}

We call $C_{xy}(\boldsymbol\eta)$ the conditional interaction because it is the interaction between $x$ and $y$ in $\mathcal H_q$ at fixed background $\boldsymbol\eta$. Applied to an Ising target with pair interactions only, all other terms cancel and the same definition gives the coupling constant $K_{xy}$, independent of $\boldsymbol\eta$. Among pairs of free spins, the target has $K_{xy}=K=\beta_cJ$ for nearest neighbors and $K_{xy}=0$ for all other pairs.

\begin{figure}[!t]
\centering
\includegraphics[width=.96\columnwidth]{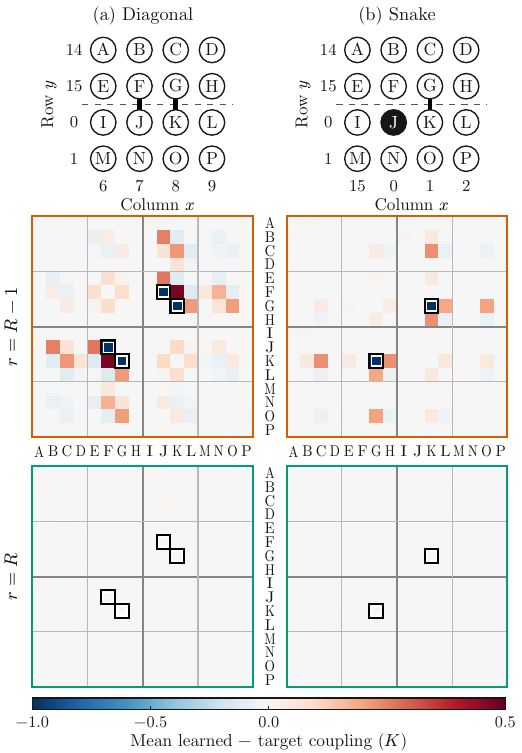}
\caption{Mean conditional interaction minus target, $\langle C_{xy}(\boldsymbol\eta)\rangle_q-K_{xy}$ (in units of $K$), for the 16 sites around the seam. (a) Diagonal and (b) snake order, periodic $L=16$ Ising models (training seed 125). The site maps above the matrices show the seam (dashed) and the fixed spin (black circle). Thick bonds and black-edged cells mark bonds of span $R$. Thick gray lines mark the seam in the matrices. The diagonal and pairs involving the fixed spin carry no coupling and are left white. Means are over 2,048 configurations drawn from each model.}
\label{fig:learned-couplings}
\end{figure}

In the $r=R-1$ models of Fig.~\ref{fig:learned-couplings}, the conditional interactions of the target bonds of span $R$ become zero. There are two such bonds for diagonal and one for snake. Nearby non-target pairs develop nonzero conditional interactions. The region analyzed is the $4\times4$ block around the seam where the last and first rows meet across the periodic boundary. The mean conditional interactions of non-target pairs reach $0.48K$ for diagonal and $0.23K$ for snake. In the $r=R$ models, by contrast, the mean conditional interaction and the target value differ by at most $0.01K$ for every pair of free spins in the same block.

In the two $r=R-1$ models of Fig.~\ref{fig:learned-couplings}, $C_{xy}$ varies with the rest of the configuration $\boldsymbol\eta$. Over the 2,048 configurations, its standard deviation reaches $0.156K$ for diagonal and $0.105K$ for snake, more than three times the largest value observed in the $r=R$ models of the same order, about $0.031K$ and $0.030K$. Such dependence does not occur in an Ising distribution with pair interactions only, so the learned Hamiltonian also contains many-body terms involving $x$ and $y$ together with other spins.

\begin{figure}[!t]
\centering
\includegraphics[width=\columnwidth]{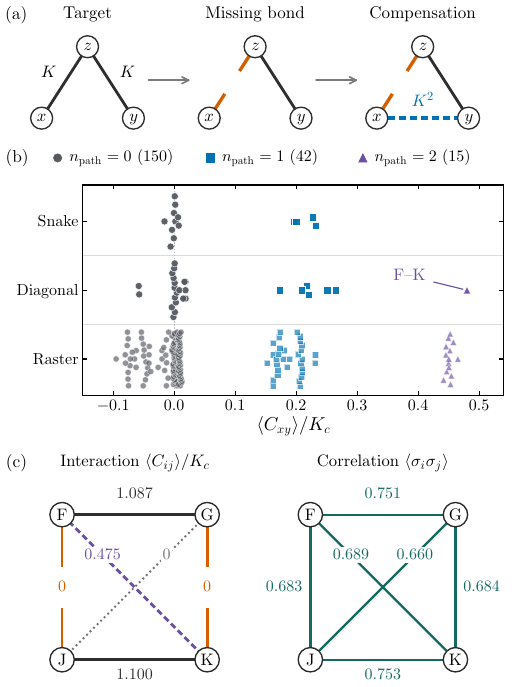}
\caption{Compensation for missing interactions. (a) When $xz$ lies beyond reach (broken orange line) while $yz$ and $xy$ remain within reach, an interaction of strength $K^2$ is induced between $x$ and $y$ (dashed blue line) to leading order at high temperature. (b) Mean conditional interactions at criticality for the $16\times16$ Ising models at $r=R-1$. Interactions in (b) and (c) are given in units of the target nearest-neighbor coupling $K_c$. Each point shows the three-seed average for a pair within reach at lattice distance two with at least one endpoint on a missing bond. The number of two-step paths with exactly one missing bond is $n_{\mathrm{path}}$. Parentheses give pair counts across orders. (c) F, G, J, and K label the four lattice sites of a plaquette in Fig.~\ref{fig:learned-couplings}(a). \mbox{F--K} and \mbox{G--J} denote the two diagonal spin pairs. Mean conditional interactions (left, 2,048 backgrounds) and correlations (right, 524,288 samples) are shown for diagonal order and seed 125. Of the two diagonals, only \mbox{F--K} (dashed purple) carries a conditional interaction, yet its correlation is similar to that of \mbox{G--J} (dotted gray).}
\label{fig:critical-pairs}
\end{figure}

In the three-state Potts and 12-state clock models trained with folded-shell order, conditional interactions absent from the target also appear near the missing bonds. In both systems, the conditional interactions vary more with the background at $r=R-1$ than at $r=R$ even when evaluated on the same backgrounds (Appendix~\ref{app:F3}).

\subsection{Compensation for missing interactions}
\label{sec:trained-C}

A sampler that cannot represent a bond need not reproduce the correlations of a system in which that bond has been removed. By the Griffiths inequalities, removing a bond from a ferromagnetic Ising Hamiltonian cannot increase the correlation between its endpoints~\cite{griffiths1967a,griffiths1967b}. On the periodic $16\times16$ Ising lattice at criticality, the nearest-neighbor correlation is $0.727$. Removing the longest bonds from the target Hamiltonian reduces the mean correlation across them to $0.447$ in snake order and $0.362$ in diagonal order. Yet the models trained one step below the threshold retain a mean correlation of about $0.68$ in both orders for all three seeds (Appendix~\ref{app:F1}).

Although the window restricts which interactions the model can represent, the variational free energy still favors alignment across every ferromagnetic bond in the target. Suppose that $xz$ lies beyond reach, while $yz$ and $xy$ lie within reach [Fig.~\ref{fig:critical-pairs}(a)]. Since the retained bond $yz$ favors alignment of $y$ and $z$, aligning $x$ with $y$ also helps align $x$ with $z$. In the high-temperature expansion of the variational optimum, the missing and retained bond terms enter together at second order. Their product is $K^2(\sigma_x\sigma_z)(\sigma_z\sigma_y)=K^2\sigma_x\sigma_y$, with $K=\beta J$.

Each such path contributes $K^2$ to the induced interaction at leading order. Consider a finite bipartite Ising lattice with uniform nearest-neighbor interactions and no external field before pinning. For two free spins $x,y$ on the same sublattice within reach of one another, let $n_{\mathrm{path}}$ denote the number of two-step paths between them with exactly one bond beyond reach. Let $q_r^\star$ minimize the reverse Kullback-Leibler (KL) divergence over all distributions of reach $r$. We find that, as $K\to0$ (Appendix~\ref{app:compensation}),
\begin{equation}
\langle C_{xy}\rangle_{q_r^\star}=n_{\mathrm{path}}K^2+O(K^4).
\label{eq:path}
\end{equation}
Odd powers vanish because reversing the spins on the sublattice opposite the pinned spin maps $K$ to $-K$ while leaving the mean conditional interaction between spins on the same sublattice unchanged.

To test the leading-order prediction of Eq.~\eqref{eq:path}, we divided the induced interactions in the trained models by $K^2$. At $K=0.1$ in diagonal order, the mean values of $C_{xy}/K^2$ for zero, one, and two paths are $0.008$, $1.066$, and $2.160$, close to the predicted limiting values of $0$, $1$, and $2$, respectively. Even at criticality, the induced interactions remain separated by path count in snake, diagonal, and raster orders [Fig.~\ref{fig:critical-pairs}(b)]. In diagonal order, the only pair within reach with two such paths is \mbox{F--K}, the diagonal of the plaquette shown in Fig.~\ref{fig:critical-pairs}(c).

The induced interaction along \mbox{F--K} can partially compensate for both missing bonds at once. By favoring alignment of F and K, it promotes alignment across \mbox{F--J} through the retained bond \mbox{K--J} and across \mbox{G--K} through the retained bond \mbox{F--G}. The other diagonal, \mbox{G--J}, has the same two-path geometry as \mbox{F--K}. However, the spans of \mbox{F--K} and \mbox{G--J} are 183 and 199, respectively, so only \mbox{F--K} lies within the reach $r=190$. Despite this difference, the two diagonals exhibit similar correlations [Fig.~\ref{fig:critical-pairs}(c)].

To quantify the contribution of \mbox{F--K}, we reweighted the trained distribution to remove all terms involving both F and K, including many-body terms. The correlations across \mbox{F--J} and \mbox{G--K} each decreased by about $0.07$ for all three seeds (Appendix~\ref{app:F6}). The induced interaction therefore helps sustain correlations across both missing bonds. This compensation provides a possible mechanism for the hidden bias observed in Sec.~\ref{sec:trained-B}. Since correlations can persist across missing bonds, we need a direct test of the interaction itself.

\subsection{Target-bond presence test}
\label{sec:trained-D}
\label{sec:results-geometry}

We test whether the learned distribution retains a detectable conditional interaction between the endpoints of each target bond. Applying Eq.~\eqref{eq:mixed-q} to both distributions with the same state configurations gives one decision rule for the Potts and clock models as well as for Ising. We call this the target-bond presence test.

We draw 16 configurations from each model and use the same configurations for all target bonds between free variables. For each bond $\{x,y\}$, we vary only the states of $x$ and $y$ and evaluate the mixed differences $\Delta_{xy}\ln q$ and $\Delta_{xy}\ln p$ on the same configurations and states [Eq.~\eqref{eq:mixed-q}]. Appendix~\ref{app:F4} describes the choice of states for Potts and clock models. The partition function cancels in the mixed difference, so $\Delta_{xy}\ln p$ is set by the target Hamiltonian alone. We compare the two quantities by their maxima over the 16 configurations and define the learned-to-target interaction ratio
\begin{equation}
\rho_{xy}=\frac{\max\lvert\Delta_{xy}\ln q\rvert}{\max\lvert\Delta_{xy}\ln p\rvert}.
\label{eq:rho}
\end{equation}

For Ising, $\lvert\Delta_{xy}\ln p\rvert=4K$, so $\rho_{xy}=\max_{\boldsymbol\eta}\lvert C_{xy}(\boldsymbol\eta)\rvert/K$. For bonds of span longer than $r$, $\rho_{xy}=0$ in theory, but finite-precision computation leaves a small residual. We classify a bond with $\rho_{xy}\le10^{-3}$ as numerically vanished and judge a model to fail the test if it has any such bond.

No reference samples from the target distribution are required.

\begin{figure}[t]
\centering
\includegraphics[width=\columnwidth]{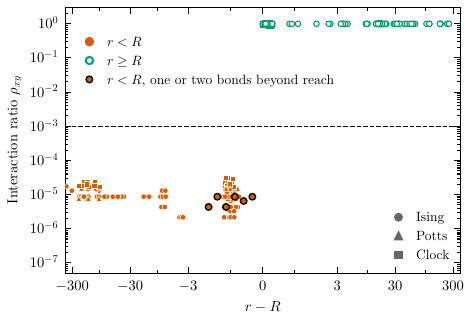}
\caption{Target-bond presence test on 426 two-dimensional Ising, Potts, and clock models. Filled markers ($r<R$) show the largest $\rho_{xy}$ over bonds of span longer than $r$. Open markers ($r\ge R$) show the smallest $\rho_{xy}$ over target bonds. The dashed line marks the criterion $10^{-3}$. Black edges mark the six models highlighted in Fig.~\ref{fig:observables-by-regime}. Points at the same $r-R$ are spread horizontally for visibility.}
\label{fig:bond-presence-population}
\end{figure}

In Fig.~\ref{fig:bond-presence-population}, for the 204 models at or above the threshold, even the smallest $\rho_{xy}$ over target bonds is at least 0.87. For the 222 models below the threshold, even the largest $\rho_{xy}$ over bonds of span longer than $r$ is of order $10^{-5}$. The criterion $10^{-3}$ lies in the wide gap between the two groups. In all six models highlighted in Fig.~\ref{fig:observables-by-regime}, $\rho_{xy}$ is below $10^{-5}$ for every bond of span longer than $r$.

Conditional interactions vanish by construction for bonds of span longer than $r$, but there is no guarantee that training will retain bonds of span at most $r$. Yet at the primary evaluation temperature of each system, every target bond of span at most $r$ had $\rho_{xy}\ge0.71$ across all 426 models, including those below the threshold. Thus the bonds classified as numerically vanished were exactly those of span longer than $r$. The two sets of bonds also coincided when we evaluated 24 of these models at other temperatures in the training range (Appendix~\ref{app:F4}).

\FloatBarrier
\section{Computational cost and three-dimensional sampling}
\label{sec:results}

Choosing an order with a smaller threshold lets us shorten the reach without changing the target or ruling out exact representation. We study how this choice affects generation cost in two dimensions and sampling in three dimensions. All models in this section have a single layer, so the reach equals the attention width (Sec.~\ref{sec:trained-A}).

\subsection{Reach and generation cost}
\label{sec:results-cost}

With the hidden dimension and the number of heads fixed and the keys and values of earlier sites reused, a single-layer model generates one site with $O(r)$ operations. A threshold model therefore generates $N$ sites with $O(NR)$ operations. On the periodic $L\times L$ lattice the threshold is $L(L-1)$ for raster and $2L-1$ for folded-shell, so the operation count falls from $O(N^2)$ for raster to $O(N^{3/2})$ for folded-shell.

\begin{figure}[t]
\centering
\includegraphics[width=\columnwidth]{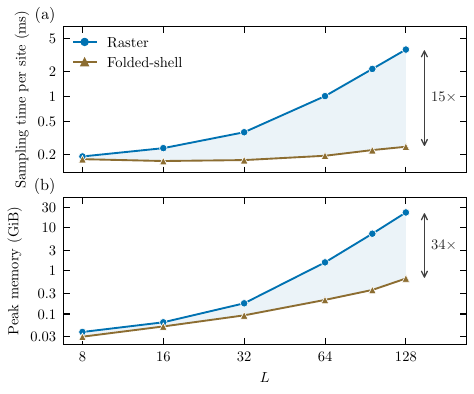}
\caption{Sampling cost of untrained single-layer threshold models ($r=R$) for the two-dimensional Ising model on periodic square lattices. (a) Time per site to generate 1,024 samples in single precision (FP32). (b) Peak allocated memory during sampling. Arrows give the ratio of raster to folded-shell at $L=128$. All measurements were made on one NVIDIA GeForce RTX 5090.}
\label{fig:sampling-cost}
\end{figure}

The measured sampling cost follows the same trend. Since the operation count for forward generation depends on the tensor shapes and attention width rather than the learned weights, we benchmarked freshly initialized threshold models up to $L=128$. Among threshold models at $L=128$, folded-shell reduces the sampling time by a factor of 15 and the peak allocated memory during sampling by a factor of 34 relative to raster (Fig.~\ref{fig:sampling-cost}). The sampling time per site grows with the reach for raster and stays nearly constant for folded-shell. One training epoch at $L=32$ is also shorter by a factor of 2.5 for folded-shell than for raster (measurement details in Appendix~\ref{app:F5}).

\subsection{Three-dimensional sampling}
\label{sec:results-3d}

In three dimensions, the Ising universality class describes the static critical behavior of pure uniaxial ferromagnets with short-range interactions and of simple fluids near their liquid-gas critical point~\cite{pelissetto2002}. The conjectured critical end point of quantum chromodynamics at nonzero baryon density is expected to belong to the same static universality class~\cite{halasz1998,stephanov1998}. This connection has motivated studies of higher-order cumulants and factorial cumulants in the three-dimensional Ising universality class as potential signatures of critical behavior in relativistic heavy-ion collisions~\cite{Pan:2013mja,Pan:2021svt}.

The critical temperature and correlation length exponent of the three-dimensional Ising model have been estimated by applying finite-size scaling to the output of a convolutional classifier trained on Monte Carlo configurations~\cite{Li:2021yet}. We ask whether the Binder cumulant and susceptibility obtained by reweighting configurations generated by an autoregressive sampler exhibit the expected finite-size scaling. In an earlier comparison of four autoregressive samplers of the three-dimensional Ising model near criticality ($\beta=0.22$), lattices larger than $8^3$ were reported to be out of reach because the ESS after training was small~\cite{bialas2025_3d}.

For the raster order on the periodic $L^3$ lattice, the threshold $L^2(L-1)$ grows in proportion to $N=L^3$ at large $L$, so the operation count $O(NR)$ of a threshold model becomes $O(N^2)$. On cubic lattices with even side length, the Karakhanyan-Riordan order attains the minimum threshold $O(L^2)=O(N^{2/3})$ and lowers the operation count to $O(N^{5/3})$ (the order is defined in Appendix~\ref{app:D5}). The threshold falls from 448 to 96 at $L=8$ and from 1,584 to 217 at $L=12$, and fixing the first site leaves both values unchanged.

\begin{figure}[t]
\centering
\includegraphics[width=\columnwidth]{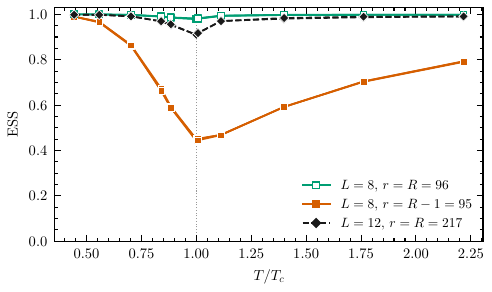}
\caption{ESS of single-layer models with the Karakhanyan-Riordan order and the first spin fixed for the Ising model on periodic cubic lattices. Each ESS uses 65,536 independent samples at one of 11 training-range points ($0.1\le\beta\le0.5$). Squares show three seeds at $L=8$ for $r=R-1$ (filled orange) and $r=R$ (open green). Black diamonds show two seeds at $L=12$, $r=R$. The vertical dotted line marks $T=T_c$. The lowest temperature shown corresponds to $\beta=0.5$.}
\label{fig:ising3d-ess}
\end{figure}

We trained threshold models of the Karakhanyan-Riordan order ($r=R=217$) on the $12^3$ target with the first spin fixed. Their ESS is at least 0.9 at all 11 evaluation inverse temperatures in the training range $0.1\le\beta\le0.5$ (Fig.~\ref{fig:ising3d-ess}, two seeds). For both seeds, the ESS is lowest at the bulk critical inverse temperature $\beta_c\approx0.2217$~\cite{ferrenberg2018}. There the ESS and the estimated reverse KL divergence are 0.910 and 0.045 for seed 125 and 0.909 and 0.046 for seed 137. In a separate benchmark at $L=12$, training at the representation threshold was 3.2 times faster per epoch in Karakhanyan-Riordan order than in raster order ($r=R=1{,}584$). Appendix~\ref{app:E7} gives the training settings and further evaluations, and Appendix~\ref{app:F5} gives the measurement details.

Reducing the reach by one below the threshold lowers the ESS in three dimensions as well. For the $L=8$ target with the first spin fixed, the ESS of the $r=R-1$ models falls to between 0.44 and 0.45 near the critical point but recovers to about 0.99 at $\beta=0.5$. The $r=R$ models stay at or above 0.978 at all 11 inverse temperatures evaluated in the training range (Fig.~\ref{fig:ising3d-ess}). We applied the target-bond presence test at $\beta_c$ to the 12 models of the threshold pairs at $L=4$ ($R=23$) and $L=8$ with the first spin fixed (three seeds per setting). In each model, the bonds classified as vanished were exactly the target bonds of span longer than the reach $r$ (Appendix~\ref{app:F4}).

\begin{figure}[t]
\centering
\includegraphics[width=\columnwidth]{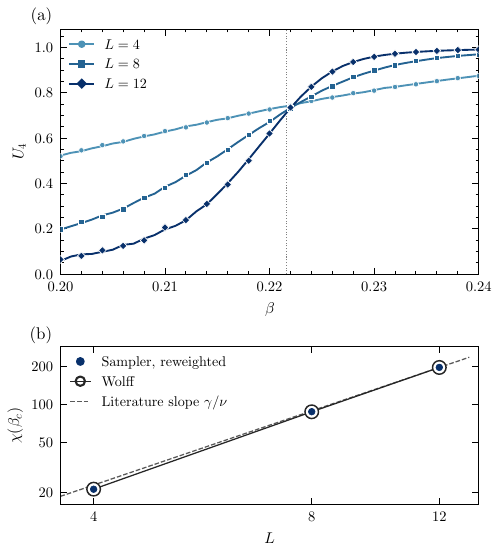}
\caption{Finite-size scaling of the three-dimensional Ising model from the threshold models (Karakhanyan-Riordan order, first spin fixed). (a) Binder cumulant $U_4$ versus $\beta$ for $L=4$, 8, and 12. Markers show importance-weighted model averages at every second grid point and solid lines show Wolff Monte Carlo results. The dotted line marks the literature value of $\beta_c$~\cite{ferrenberg2018}. (b) Susceptibility $\chi$ versus $L$ for the sampler (filled circles) and Wolff (open circles), both reweighted to $\beta_c$ (Appendix~\ref{app:F2}). The dashed line has the literature slope $\gamma/\nu$~\cite{hasenbusch2010}. Error bars in (b) show one bootstrap standard error and are smaller than the markers.}
\label{fig:fss-ising3d}
\end{figure}

Precise estimates of the three-dimensional Ising exponents $\nu$ and $\eta$ come from Monte Carlo simulations~\cite{hasenbusch2010,ferrenberg2018} and from scaling dimensions obtained with the numerical conformal bootstrap~\cite{kos2016}. As a proof of concept, we extract effective critical exponents by finite-size scaling of importance-weighted samples from models trained at the representation threshold (Fig.~\ref{fig:fss-ising3d}). We compare these estimates with those obtained at the same lattice sizes using the Wolff cluster algorithm, whose collective updates alleviate critical slowing down near the Ising transition~\cite{wolff1989}.

In the infinite system the correlation length diverges at $\beta_c$ with exponent $\nu$ and the susceptibility with exponent $\gamma$. On a lattice of linear size $L$, the correlation length is cut off at $L$. The reduced susceptibility of the full zero-field system, $\chi=N\langle m^2\rangle$, with $m=N^{-1}\sum_x\sigma_x$ the magnetization per spin, grows at $\beta_c$ as $L^{\gamma/\nu}$, where $\gamma/\nu=2-\eta$~\cite{pelissetto2002}. Since $m^2$ is invariant under global spin reversal, its expectation is unchanged by fixing the first spin. The Binder cumulant $U_4=3/2-\langle m^4\rangle/(2\langle m^2\rangle^2)$, the $D=1$ case of Eq.~\eqref{eq:F1}, measures the shape of the distribution of $m$ and rises from 0 for Gaussian fluctuations in the disordered phase toward 1 in the ordered phase. Near criticality, the dimensionless Binder cumulant depends on $\beta$ and $L$ through the scaling variable $(\beta-\beta_c)L^{1/\nu}$, up to corrections to scaling. The curves for different sizes therefore cross near $\beta_c$, and their slope there, $\partial_\beta U_4(\beta_c)$, grows as $L^{1/\nu}$.

A single threshold model at each lattice size can sample at different temperatures without retraining because it takes $\beta$ as an input. Each trained model supplied 65,536 samples at each of 41 inverse temperatures in $0.20\le\beta\le0.24$, and we averaged the estimates over three models at $L=4$ and 8 and two at $L=12$.

All quantities at criticality are evaluated at the literature value $\beta_c=0.2216546$~\cite{ferrenberg2018}, not at the finite-size crossings, by reweighting the samples at the five grid points nearest $\beta_c$ (Appendix~\ref{app:F2}). At $\beta_c$ the sampler values of $U_4$, $\chi$, and $\partial_\beta U_4$ agree with the Wolff values within 1.3 combined standard errors at every size. Without importance weights, the $L=12$ samples overestimate $\chi$ relative to Wolff by 1.4 to 2.1\% at these five grid points, so the weights are needed at this size. The sampler curves of successive sizes cross at 0.2226 for $L=4,8$ and 0.2219 for $L=8,12$, approaching $\beta_c$, and the Wolff curves cross at 0.2227 and 0.2219 [Fig.~\ref{fig:fss-ising3d}(a)].

The effective $\gamma/\nu$, the slope of $\ln\chi(\beta_c)$ against $\ln L$ between neighboring sizes, decreases from 2.052(3) to 2.004(5) toward the literature value 1.964~\cite{hasenbusch2010} [Fig.~\ref{fig:fss-ising3d}(b)]. The effective $1/\nu$, the same slope for $\ln\partial_\beta U_4(\beta_c)$ (not shown), is 1.639(9) and 1.633(14). It shows no significant change between the two size pairs and stays about 0.05 above the literature value 1.587~\cite{hasenbusch2010}, so these sizes do not resolve its approach. All four effective exponent estimates agree with their Wolff counterparts within 1.5 combined standard errors. Larger lattices are needed to resolve the corrections to scaling.

\section{Conclusions and Outlook}
\label{sec:discussion}

The longest bond span $R(\pi)$ in generation order $\pi$ sets a \emph{geometric memory threshold} for autoregressive sampling. For finite-state systems with only finite on-site terms and finite irreducible pair interactions, conditioning on the $r$ most recent spins permits exact representation of the Boltzmann distribution if and only if $r\ge R(\pi)$. For a fixed graph and order, the threshold is the same at every finite positive temperature, regardless of correlation length. Below it, every bond spanning more than $r$ steps loses its direct coupling, yet standard observables can miss this structural error. We call this phenomenon \emph{hidden bias}.

On the periodic $16\times16$ Ising lattice, one step below threshold, snake order loses one bond and diagonal order loses two. In two of six trained models (ESS 0.88 and 0.95), deviations in all five standard observables fell within the respective ranges of models at or above threshold on the same target. Both models developed new pair and many-body interactions near the missing bonds.

Such interactions can compensate for missing couplings. In the Ising model, the geometry of the missing bonds determines which interactions arise at second order in the high-temperature variational optimum. At criticality, reweighting trained models to remove all terms coupling one induced pair reduced correlations across two missing bonds by about $0.07$ each.

Mixed differences of the model log probability test for direct couplings without reference samples or knowledge of the order or reach. Across 426 two-dimensional and 12 three-dimensional LatticeGPT models, this test identified exactly the bonds spanning more than $r$ steps as missing.

On periodic square lattices, folded-shell order lowers the raster threshold $L(L-1)$ to the minimum $2L-1$. For untrained single-layer models at $L=128$ and each order's threshold, switching from raster to folded-shell reduced sampling time by a factor of 15 and peak allocated memory by a factor of 34.

On the periodic $12^3$ Ising lattice, Karakhanyan-Riordan order lowered the raster threshold from 1,584 to 217. Single-layer models trained at this reach attained ESS $\ge 0.9$ at all 11 temperatures spanning the critical region. Effective critical exponents from importance-weighted samples at $L=4,8,12$ agreed with Wolff estimates at the same sizes.

The theorem allows random couplings of either sign. On diluted or irregular graphs, reducing the bandwidth lowers the required reach. The many-body extension (Appendix~\ref{app:threshold}) explains why a pure four-spin Ising plaquette requires reach three in any order despite vanishing two-point correlations. The same interaction couples four links in $\mathbb Z_2$ lattice gauge theory.

Conditional independence also constrains autoregressive neural quantum states~\cite{yang2024nqs}. For Rokhsar-Kivelson-type states~\cite{castelnovo2005rk,verstraete2006peps}, the interaction geometry of the finite-energy classical Hamiltonian $H_{\mathrm{cl}}$ in the chosen order fixes the minimum reach for exact sampling of the Born probabilities
\begin{equation}
|\langle\boldsymbol\sigma|\Psi_{\mathrm{RK}}\rangle|^2
=\frac{e^{-\beta H_{\mathrm{cl}}(\boldsymbol\sigma)}}{Z}.
\end{equation}

In nearest-neighbor lattice $\phi^4$ theory, the mass and quartic terms are local to each site~\cite{albergo2019,deldebbio2021,bryutkin2025}. For $p\propto e^{-S}$ and $x\ne y$, the mixed derivative
\begin{equation}
\frac{\partial^2\ln p}{\partial\phi_x\,\partial\phi_y}
=-\frac{\partial^2 S}{\partial\phi_x\,\partial\phi_y}
\end{equation}
is nonzero precisely for nearest neighbors. Beyond reach $r$, no factor contains both fields, so mixed log-density differences vanish, requiring $r\ge R(\pi)$ for exact representation. Conversely, replacing sums over future spins by integrals over future fields preserves the screening argument of Appendix~\ref{app:frontier}~\cite{dinesh2023}. The threshold is independent of mass and quartic coupling whenever the density is normalizable. The same derivative probes interactions in smooth positive learned densities~\cite{spantini2018,baptista2024}.

What reach suffices at finite accuracy? For a fixed order, the minimum reach needed to keep the reverse KL divergence below a positive tolerance may depend on temperature and missing-bond strengths. How this reach depends on the decay of correlations near criticality remains open.

\section*{ACKNOWLEDGMENTS}
We thank Wei-Jie Fu, Xiaofeng Luo, Misaki Ozawa, Jan Pawlowski, Xiangying Shen, Lei Wang, and Kai Zhou for helpful discussions, and the participants of the ECT* workshop ``Bridging Machine Learning and Statistical Field Theory through Generative and Diffusion Processes'' (Trento, September 7 to 11, 2026) for stimulating discussions.
This work is partially supported by the National Natural Science Foundation of China under Grants No.~12325507, No.~12688101, No.~12547102, and No.~12147101, and the National Key Research and Development Program of China under Grant No.~2022YFA1604900 (\mbox{T.K.-M.} and G.M.).
L.W. is supported by the RIKEN-TRIP initiative (RIKEN-Quantum), the JSPS KAKENHI Grant No.~25H01560, and the JST-BOOST Grant No.~JPMJBY24H9.
\mbox{T.K.-M.} acknowledges the APS Division of Computational Physics (APS DCOMP) for a Travel/Registration Award to attend CCP2026.
\section*{Data Availability}
The training and evaluation code implementing LatticeGPT, the generation orders, and the target-bond presence test, together with the trained model weights, the generated samples, and the scripts that reproduce every figure and table, will be made publicly available upon publication. The Supplemental Material~\cite{supplement} provides a link to our Lean~4 formalization of the representation-threshold theorem and the optimality proof for the folded-shell order. The reference Markov chain Monte Carlo (MCMC) ensembles and the per-model measurement data are available from the authors upon reasonable request.
\appendix

\makeatletter\renewcommand{\p@subsection}{\thesection.}\makeatother
\theoremstyle{apsstatement}
\newtheorem{appdprop}[appthm]{Proposition}

\FloatBarrier
\section{The effective past and screening}
\label{app:frontier}

For a target of the form~\eqref{eq:target}, the sequential conditional of the current spin depends only on the spins in the effective past. These past spins lie within $R(\pi)$ steps of the current position along the generation chain.

We keep the notation of Sec.~\ref{sec:theory}. Positions on the generation chain are numbered $1,\dots,N$, the site at position $t$ is $x_t=\pi^{-1}(t)$, and its spin is $\sigma_{x_t}$. For a set $I$ of positions we write $\boldsymbol\sigma_{x_I}=(\sigma_{x_i})_{i\in I}$, and abbreviate $\boldsymbol\sigma_{<t}=\boldsymbol\sigma_{x_{\{1,\dots,t-1\}}}$ and $\boldsymbol\sigma_{>t}=\boldsymbol\sigma_{x_{\{t+1,\dots,N\}}}$. The finite set of values of each spin is $\Sigma$. Two conditionals are equal when, for every conditioning configuration, they give the same probability to each value of the current spin. Since $\mathcal H$ is finite on every configuration, every configuration has positive probability, and all these conditionals are defined.

At step $t$, the spins in the effective past defined in Sec.~\ref{sec:theory-B} occupy the following positions on the generation chain:
\begin{equation}
P_t=\bigl\{i<t:\ \{x_i,x_j\}\in\mathcal B\ \text{for some}\ j\ge t\bigr\} .
\label{eq:A1}
\end{equation}

We write $\boldsymbol\sigma_{P_t}=\boldsymbol\sigma_{x_{P_t}}$. At $t=1$ the set $P_t$ is empty.

\paragraph*{Screening by the effective past.}
At step $t$, conditioning on the spins at any set $S$ of past positions covering the effective past ($P_t\subseteq S\subseteq\{1,\dots,t-1\}$) gives the current spin the same distribution as conditioning on the whole past. That is, $p(\sigma_{x_t}=\cdot\mid\boldsymbol\sigma_{<t})=p(\sigma_{x_t}=\cdot\mid\boldsymbol\sigma_{x_S})$ for every past configuration. On the bond graph the effective past separates the rest of the past from the current and future sites, and this screening is the global Markov property~\cite{lauritzen1996} applied to that separation.

To show it, split the terms of $\mathcal H$ into two groups. Let $\mathcal H_{<t}$ be the sum of the terms all of whose sites lie at positions before $t$, and $\mathcal H_{\ge t}$ the sum of the remaining terms, each of which contains at least one site at a position $t$ or later. The function $\mathcal H_{<t}$ depends on $\boldsymbol\sigma_{<t}$ alone. A past site appears in $\mathcal H_{\ge t}$ only if a bond term links it to a current or future site, so the only past spins in $\mathcal H_{\ge t}$ are those in the effective past. Hence
\begin{equation}
\mathcal H(\boldsymbol\sigma)=\mathcal H_{<t}(\boldsymbol\sigma_{<t})+\mathcal H_{\ge t}(\boldsymbol\sigma_{P_t},\sigma_{x_t},\boldsymbol\sigma_{>t}) ,
\label{eq:A2}
\end{equation}
and for a value $a\in\Sigma$
\begin{equation}
p(\sigma_{x_t}=a\mid\boldsymbol\sigma_{<t})
=\frac{\sum_{\boldsymbol\sigma_{>t}}e^{-\mathcal H_{\ge t}(\boldsymbol\sigma_{P_t},a,\boldsymbol\sigma_{>t})}}{\sum_{c\in\Sigma}\sum_{\boldsymbol\sigma_{>t}}e^{-\mathcal H_{\ge t}(\boldsymbol\sigma_{P_t},c,\boldsymbol\sigma_{>t})}} ,
\label{eq:A3}
\end{equation}
because writing the conditional as sums of the joint distribution cancels the factor $e^{-\mathcal H_{<t}}/Z$, which depends only on the past, between numerator and denominator. Summing over the future can produce effective interactions between the current spin and spins in the effective past, but the only past variables left on the right-hand side are $\boldsymbol\sigma_{P_t}$. The conditional therefore does not depend on the past spins $\boldsymbol\sigma_{x_{\bar S}}$ outside $S$, with $\bar S=\{1,\dots,t-1\}\setminus S$, and
\begin{equation}
\begin{aligned}
&p(\sigma_{x_t}=a\mid\boldsymbol\sigma_{x_S})\\
&\quad=\sum_{\boldsymbol\sigma_{x_{\bar S}}}p(\sigma_{x_t}=a\mid\boldsymbol\sigma_{<t})\,p(\boldsymbol\sigma_{x_{\bar S}}\mid\boldsymbol\sigma_{x_S})\\
&\quad=p(\sigma_{x_t}=a\mid\boldsymbol\sigma_{<t}) .
\end{aligned}
\label{eq:A4}
\end{equation}

The first factor does not depend on $\boldsymbol\sigma_{x_{\bar S}}$, so it comes out of the sum, and the remaining sum equals one.

\paragraph*{Position of the effective past.}
If $i\in P_t$, there is $j\ge t$ with $\{x_i,x_j\}\in\mathcal B$, so
\begin{equation}
t-i\le j-i\le R(\pi) .
\label{eq:A5}
\end{equation}

The entire effective past therefore lies within $R(\pi)$ steps of the current position. If there are no bonds, we set $R(\pi)=0$, and the effective past is then empty at every step. If $\mathcal B\ne\varnothing$, the bound is attained. Let $i_\ast<j_\ast$ be the positions of the endpoints of a longest bond. For $t=j_\ast$, we have $i_\ast\in P_t$ and $t-i_\ast=R(\pi)$. Hence $R(\pi)$ is the smallest reach for which the window contains the effective past at every step. To cover a nonempty effective past, a contiguous window must reach its earliest spin. What matters is the distance to that spin, not the number of spins $\lvert P_t\rvert$.

\FloatBarrier
\section{Proof of the representation-threshold theorem}
\label{app:threshold}

We write the window at step $t$ as the set of chain positions $W_t(r)=\{i\in\{1,\dots,t-1\}:\ t-i\le r\}$. The window is fixed by $r$ and $t$ alone, but the corresponding site set $x_{W_t(r)}$ depends on the order. The set of distributions that can be written as a product of normalized conditionals $q_t(\sigma_{x_t}\mid\boldsymbol\sigma_{x_{W_t(r)}})$ with reach $r$ is
\begin{equation}
\mathcal Q_r(\pi)=\Bigl\{\,q:\ q(\boldsymbol\sigma)=\prod_{t=1}^{N}q_t(\sigma_{x_t}\mid\boldsymbol\sigma_{x_{W_t(r)}})\Bigr\} .
\label{eq:B1}
\end{equation}

The statement of the representation-threshold theorem that the target can be represented exactly as a product of conditionals with reach $r$ means $p\in\mathcal Q_r(\pi)$.

\paragraph*{Uniqueness of the conditionals.}
If a product of normalized conditionals equals $p$, each $q_t$ equals the corresponding sequential conditional of $p$. Summing over the future spins from the last step backward, each factor sums to one, so $\prod_{s\le t}q_s=p(\sigma_{x_1},\dots,\sigma_{x_t})$, and dividing by the same expression up to $t-1$ gives $q_t=p(\sigma_{x_t}\mid\boldsymbol\sigma_{<t})$. Conversely, if the sequential conditionals of the target depend at each step only on the spins in the window, their product is $p$ by Eq.~\eqref{eq:factorization}. Hence $p\in\mathcal Q_r(\pi)$ is equivalent to the statement that, at every step, the sequential conditional of the target is determined by the spins in the window alone.

\paragraph*{Sufficiency.}
If $r\ge R(\pi)$, then $P_t\subseteq W_t(r)$ for every $t$ by Eq.~\eqref{eq:A5}. Substituting $S=W_t(r)$ into Eq.~\eqref{eq:A4} gives $p(\sigma_{x_t}\mid\boldsymbol\sigma_{<t})=p(\sigma_{x_t}\mid\boldsymbol\sigma_{x_{W_t(r)}})$. Taking this conditional as $q_t$, Eq.~\eqref{eq:factorization} gives $p\in\mathcal Q_r(\pi)$.

\paragraph*{Necessity.}
For a function $f$ of the spins at sites $x$ and $y$, with all other spins fixed, define the mixed difference
\begin{equation}
\begin{aligned}
\Delta_{xy}f(a,b;a',b')&=f(a,b)+f(a',b')\\
&\quad-f(a,b')-f(a',b).
\end{aligned}
\label{eq:B2}
\end{equation}

Let $r<R(\pi)$, and choose a bond $\{x_i,x_j\}\in\mathcal B$ whose chain positions satisfy $i<j$ and $j-i>r$. A longest bond is such a bond. If $p\in\mathcal Q_r(\pi)$, we can write
\begin{equation}
\ln p(\boldsymbol\sigma)=\sum_{t=1}^{N}\ln q_t(\sigma_{x_t}\mid\boldsymbol\sigma_{x_{W_t(r)}}) .
\label{eq:B3}
\end{equation}

Since $p$ is positive on every configuration, each factor is positive on every input, and its logarithm is defined. Each term depends on the positions $t$ and $W_t(r)$, which differ by at most $r$, so no term contains both $\sigma_{x_i}$ and $\sigma_{x_j}$. Hence, with the remaining configuration $\boldsymbol\eta$ fixed, $\Delta_{x_ix_j}\ln p(a,b;a',b')=0$ for all $a,a',b,b'\in\Sigma$. On the other hand, the only term of Eq.~\eqref{eq:target} that contains both spins is the bond term $U_{x_ix_j}$, so the same mixed difference equals $-\Delta_{x_ix_j}U_{x_ix_j}(a,b;a',b')$. If the bond term is not a sum of two single-spin terms, this value is nonzero for some combination of values (Appendix~\ref{app:nondeg}), which is a contradiction. Hence $p\notin\mathcal Q_r(\pi)$ for $r<R(\pi)$.

With all other spins fixed, the direct interaction remains, so any bond of span greater than $r$ rules out exact representation. Terms that touch a fixed spin become single-spin terms and cancel in the mixed difference. The proof therefore applies unchanged to a target with the first site fixed, using the renumbered positions of Appendix~\ref{app:nondeg}. The necessity argument of Sec.~\ref{sec:theory-B} reaches the same conclusion for a longest bond through the sequential conditionals.

\begin{remark}[Cancellation of a direct bond by summing over the future]
The proof above uses the joint distribution with all other spins fixed. A sequential conditional sums over the future spins and therefore differs from it. When the effective coupling produced by this sum cancels the direct bond, the sequential conditional of the later endpoint can lose its dependence on the earlier endpoint.

Consider zero-field Ising spins on a four-site ring with bonds $\{u,v\}$, $\{v,w_2\}$, $\{w_2,w_1\}$, and $\{w_1,u\}$, generated in the order $u,v,w_1,w_2$. Give the three bonds on the path $u,w_1,w_2,v$ the dimensionless coupling 1. At step 2, summing over the future spins $\sigma_{w_1}$ and $\sigma_{w_2}$ produces an effective coupling $K_{\mathrm{eff}}=\operatorname{atanh}[(\tanh1)^3]$ between $\sigma_u$ and $\sigma_v$. Setting the coupling of the direct bond $\{u,v\}$ to $-K_{\mathrm{eff}}$ makes the two couplings cancel exactly, and $p(\sigma_v=+1\mid\sigma_u=+1)=p(\sigma_v=+1\mid\sigma_u=-1)=1/2$. With all other spins fixed, however, the direct bond is the only term containing both $\sigma_u$ and $\sigma_v$, so the mixed difference is nonzero, with magnitude $4K_{\mathrm{eff}}$.

\end{remark}

\begin{appcor}[Positive KL lower bound for a given target]
\label{cor:positive-gap}
Let $p$, $\pi$, and $r$ satisfy the hypotheses of the representation-threshold theorem, with $r<R(\pi)$. Then $D_{\mathrm{KL}}(q\,\|\,p)$ attains a minimum over $q\in\mathcal Q_r(\pi)$, and this minimum is positive. No model with reach $r$ can bring its KL divergence from the target below this positive value.
\end{appcor}

\begin{proof}
The set of all conditionals with reach $r$ is a finite product of probability simplices and is therefore compact, and the map that multiplies the conditionals is continuous, so its image $\mathcal Q_r(\pi)$ is compact as well. Since $p>0$, $D_{\mathrm{KL}}(q\,\|\,p)$ is continuous on this set and attains a minimum there. The divergence vanishes only at $q=p$, but the representation-threshold theorem gives $p\notin\mathcal Q_r(\pi)$, so the minimum is positive.
\end{proof}

\begin{appprop}[Many-body interactions]
\label{prop:many-body}
Let $p>0$ on every configuration of a finite spin system. Form a graph $G_p$ by joining sites $x,y$ if $\Delta_{xy}\ln p$ is nonzero for some choice of spin values and some fixed configuration of the remaining spins. Let $R_{G_p}(\pi)$ be the longest edge span in order $\pi$, or zero if there are no edges. For any order $\pi$ and integer $r\ge0$, $p\in\mathcal Q_r(\pi)$ if and only if $r\ge R_{G_p}(\pi)$.
\end{appprop}

\begin{proof}
Suppose $p\in\mathcal Q_r(\pi)$. Since $p>0$ on every configuration, each factor in Eq.~\eqref{eq:B1} is positive on every input. Taking the logarithm of the product gives Eq.~\eqref{eq:B3}. No term contains two spins more than $r$ steps apart, so for every such pair $\Delta_{xy}\ln p=0$ for all choices of their values and every configuration of the remaining spins. Hence $r\ge R_{G_p}(\pi)$.

Conversely, suppose $r\ge R_{G_p}(\pi)$. With the other spins fixed, $\Delta_{xy}\ln p$ in Eq.~\eqref{eq:B2} is the log of a conditional odds ratio. For nonadjacent sites in $G_p$, this difference vanishes for all choices of values in every configuration of the remaining spins. The rows of each conditional probability table are therefore proportional, so the two spins are conditionally independent given all the others. Thus $p$ satisfies the pairwise Markov property on $G_p$ and, by positivity, the global Markov property~\cite{lauritzen1996,besag1974}.

At each step, an edge from a spin before the window to the current or a future spin would span at least $r+1$ steps. No such edge exists, so the window separates these two sets. Given the spins in the window, the current and future spins are therefore jointly independent of the spins before the window. Summing over the future leaves a sequential conditional for the current spin that depends only on the spins in the window. The product of these conditionals gives $p$, so $p\in\mathcal Q_r(\pi)$.
\end{proof}

\paragraph*{Pair interactions.}
For the target~\eqref{eq:target}, only $-U_{xy}$ can contribute to $\Delta_{xy}\ln p$. The edges of $G_p$ are therefore precisely the irreducible bonds. Under the assumptions of the representation-threshold theorem, $R_{G_p}(\pi)=R(\pi)$, and the proposition reduces to the theorem in the main text.

\paragraph*{Four-spin example.}
Consider four Ising spins on a square plaquette with $\mathcal H=-K\sigma_1\sigma_2\sigma_3\sigma_4$ and $K\ne0$. Summing the Boltzmann weight over any one spin gives $2\cosh K$, so the other three spins have a uniform joint distribution. Thus all two-point correlations vanish, $\langle\sigma_i\sigma_j\rangle=0$ for distinct sites, and the first three sequential conditionals are uniform. Yet in the order $1,2,3,4$, the last conditional
\begin{equation}
p(\sigma_4\mid\sigma_1,\sigma_2,\sigma_3)
=\frac{\exp(K\sigma_1\sigma_2\sigma_3\sigma_4)}{2\cosh K}
\label{eq:B4}
\end{equation}
depends on all three preceding spins. Indeed, fixing $\sigma_2,\sigma_3$ gives $\Delta_{14}\ln p(+,+;-,-)=4K\sigma_2\sigma_3$. The same argument applies to every pair, so $G_p$ is complete. In every order an edge joins the first spin to the last, giving a minimum reach of three.

\FloatBarrier
\section{Irreducible bonds and first-site pinning}
\label{app:nondeg}

We call a bond irreducible if it satisfies the second assumption of the representation-threshold theorem, that is, if its bond term $U_{xy}(a,b)$ cannot be written as a sum of single-spin terms $\varphi_x(a)+\varphi_y(b)$.

\paragraph*{Criterion by the mixed difference.}
A bond is irreducible if and only if $\Delta_{xy}U_{xy}$ of Eq.~\eqref{eq:B2} is nonzero for some combination of values. For a sum of single-spin terms, each value of $\varphi_x$ and of $\varphi_y$ is added once and subtracted once, so the mixed difference vanishes for all values. Conversely, if $\Delta_{xy}U_{xy}$ vanishes for all values, choosing reference values $a_0,b_0$ gives $U_{xy}(a,b)=U_{xy}(a,b_0)+U_{xy}(a_0,b)-U_{xy}(a_0,b_0)$, which is a sum of single-spin terms. If all other spins are fixed and the mixed difference of $\ln p$ is taken, all single-spin terms cancel and only $\Delta_{xy}\ln p=-\Delta_{xy}U_{xy}$ remains. The condition therefore also states that the two spins remain dependent when all other spins are fixed~\cite{besag1974}.

\paragraph*{Ising, Potts, and clock bonds.}
For an Ising bond $U_{xy}=-K_{xy}\sigma_x\sigma_y$, $\Delta_{xy}U_{xy}(+,+;-,-)=-4K_{xy}$. For a Potts bond $U_{xy}=-K_{xy}\delta_{\sigma_x\sigma_y}$, $\Delta_{xy}U_{xy}(1,1;2,2)=-2K_{xy}$ for two distinct states 1 and 2. For a clock bond $U_{xy}=-K_{xy}\cos(\theta_{\sigma_x}-\theta_{\sigma_y})$, it equals $-2K_{xy}(1-\cos\theta)$, where $\theta$ is the angle difference of the two states, and this is nonzero whenever $\theta$ is not a multiple of $2\pi$. All three bonds are therefore irreducible if $K_{xy}\ne0$.

\paragraph*{Absorbing reducible bonds and fixing the first site.}
For a target $p$, we write $\Lambda_p$ for the set of sites whose values are not fixed and $\mathcal B_p$ for the set of irreducible bonds between them. Without fixed sites, $\Lambda_p=\Lambda$. A reducible bond term $\varphi_x(\sigma_x)+\varphi_y(\sigma_y)$ can be moved into the on-site terms of its two endpoints without changing the Hamiltonian, so every such bond is absorbed into the on-site terms. The target then takes the form~\eqref{eq:target} on $\mathcal B_p$ with every bond irreducible, and the representation-threshold theorem gives as its threshold the value $R_{\mathcal B_p}(\pi)$ computed on $\mathcal B_p$.

Fixing the value of one site gives a conditional target on the remaining free sites, and that site is removed from $\Lambda_p$. Each bond joining the fixed site to a free site becomes an on-site term of the free site, and the bond terms between free sites are unchanged. The conditional target is therefore again of the form~\eqref{eq:target} with a finite Hamiltonian. When the representation-threshold theorem is applied, the free sites are renumbered $1,\dots,\lvert\Lambda_p\rvert$, keeping their relative generation order, and $R_{\mathcal B_p}(\pi)$ is computed with these positions. When the first generated site is fixed, the position of every free site decreases by one and no bond changes its span, so $R_{\mathcal B_p}(\pi)=\max_{\{x,y\}\in\mathcal B_p}\lvert\pi(x)-\pi(y)\rvert$. The orders of Table~\ref{tab:order-bandwidths} whose value changes under this fixing are listed at the end of Appendix~\ref{app:shell-pleated}.

\FloatBarrier
\section{Generation orders and thresholds}
\label{app:shell-pleated}

Unless stated otherwise, the lattice is the $L\times L$ square lattice with $L\ge3$ and periodic boundaries in both directions, and the bond set $\mathcal B$ consists of all nearest-neighbor bonds. The span of a bond $\{u,v\}$ is $\lvert\pi(u)-\pi(v)\rvert$.

\subsection{The fold and the bound for row-block orders}
\label{app:D1}

In a cycle of $m\ge3$ elements, label one element 1 and the others $2,\dots,m$ in one direction. The fold visits the elements in the order $a_1,\dots,a_m$ given for $s=1,\dots,m$ by
\begin{equation}
a_s=1+\Bigl[(-1)^{s-1}\bigl\lceil (s-1)/2\bigr\rceil \bmod m\Bigr].
\label{eq:pleat}
\end{equation}

The sequence runs through $1,m,2,m-1,\dots$ and thus widens alternately on the two sides of element 1. Two elements adjacent on the cycle therefore lie within two positions of each other in the visiting order~\cite{linlin2011}. Figures~\ref{fig:conditioning}(c) and~\ref{fig:folded-orders}(a) illustrate this fold. In Fig.~\ref{fig:folded-orders}(a), both the cycle elements and the visiting ranks are numbered from zero.

With sites written in row-column coordinates $(i,j)$, $0\le i,j\le L-1$, the rows, including the wrap-around bonds, form a cycle. Labeling row $i$ by $i+1$ and folding gives the row sequence $0,L-1,1,L-2,\dots$. The folded-row order $\pi_{\mathrm{fr}}$ visits the rows in this sequence and visits each row in the sequence $j=0,\dots,L-1$ [Fig.~\ref{fig:folded-orders}(b)]. Writing the block position of row $i$ as $\mu(i)=\min\{2i,\,2(L-i)-1\}$, we have $\pi_{\mathrm{fr}}(i,j)=\mu(i)L+j+1$. Bonds within a row have span at most $L-1$, and two neighboring rows satisfy $\lvert\mu(i)-\mu(i+1)\rvert\le2$, so vertical bonds have span at most $2L$, with $2L$ attained between rows 0 and 1. Hence $R(\pi_{\mathrm{fr}})=2L$. This row sequence and the value $2L$ appear in Theorem 4.1 of Paterson et al.~\cite{paterson1991}.

We call an order in which each row occupies $L$ consecutive positions of the generation chain a row-block order. The row blocks divide the chain into $L$ intervals of length $L$, so each row $i$ has a distinct block position $\mu(i)\in\{0,\dots,L-1\}$. The row cycle has $L$ pairs of neighboring rows, but only $L-1$ pairs of block positions are consecutive, so there is a pair of neighboring rows $i,i'$ with $g=\lvert\mu(i')-\mu(i)\rvert\ge2$. For the $L$ vertical bonds joining these two rows, the ranks within each row form a permutation of $\{0,\dots,L-1\}$ and cancel when summed over the columns, so the spans sum to $gL^2$. Their mean is $gL\ge2L$, so at least one bond has span at least $2L$. Every row-block order therefore satisfies $R(\pi)\ge2L$, and folded-row is optimal within this class.

\subsection{Lower bound on the threshold}
\label{app:D2}

The set $P_t$ (Appendix~\ref{app:frontier}) lists the positions of the spins in the effective past. By Eq.~\eqref{eq:A5} all of them lie within $R(\pi)$ steps of the current position. Since $\lvert P_t\rvert$ distinct positions must fit within $R(\pi)$ steps, every order satisfies
\begin{equation}
R(\pi)\ge\max_t\lvert P_t\rvert .
\label{eq:D2}
\end{equation}

This is the boundary lower bound on the bandwidth~\cite{harper1966} written on the generation chain. In the proof of their Theorem 3.1, Paterson et al. showed that, for every order of the periodic square lattice, the neighbors outside the set of already generated sites (the outer boundary) number at least $2L-1$ at some step~\cite{paterson1991}. Apply this to the given order read backward. The set already generated in the reversed order is the set of current and future sites of the original order, and the spins on its outer boundary form the effective past in the original order. In whatever order the sites are generated, there is therefore a step at which the effective past contains at least $2L-1$ spins, and every order has threshold at least $2L-1$. This lower bound is attained, so the minimum is $2L-1$~\cite{paterson1991,litaoshen1981,paterson1993}.

A self-contained proof of the same bound is given in Sec.~S2 of the Supplemental Material~\cite{supplement}.

\subsection{Folded-shell order}
\label{app:D3}

The folded-shell order takes an arbitrary base site as the first generated site and represents each site by its row and column displacement $(i,j)$ measured from the nearest periodic image of the base site (minimum-image convention). With the half-width $h=\lfloor L/2\rfloor$, each component is one of the $L$ integers $h-L+1,\dots,h$. For odd $L$ the range is the symmetric $-h,\dots,h$. For even $L$ the antipodal displacement of each component is taken as $+h$, so the range is $-h+1,\dots,h$.

The lattice distance to the base site is $d=\lvert i\rvert+\lvert j\rvert$. The folded-shell order $\pi_{\mathrm{fs}}$ lists the displacements in ascending lexicographic order of $(d,-i,-j)$. It visits the distance shells $S_d=\{(i,j):\lvert i\rvert+\lvert j\rvert=d\}$ in the sequence $d=0,1,\dots,2h$, within a shell visits rows of larger $i$ first, and within a row visits the site with $j>0$ first. Adding the coordinates of the base site to each displacement and reducing each component modulo $L$ gives a site of the periodic lattice. In Fig.~\ref{fig:folded-orders}(c), $i$ increases downward and $j$ to the right, and negative displacements appear on the opposite side of the lattice.

This rule folds each shell. The origin is visited first. For $d\ge1$, regard the diamond $\lvert i\rvert+\lvert j\rvert=d$ as a cycle of length $4d$ labeled 1 at $(d,0)$ and increasing toward $(d-1,-1)$, and fold it by Eq.~\eqref{eq:pleat}. For $1\le k\le2d-1$, the two points with labels $4d+1-k$ and $1+k$ lie in row $d-k$, and the point $4d+1-k$, visited first, has $j>0$. The two axis points $(d,0)$ and $(-d,0)$ occur once each, first and last, so the folded list visits the rows $d,d-1,\dots,-d$ in turn and, in a row with two points, passes the point with $j>0$ first. Deleting the points outside the coordinate range from this list gives the order above.

\begin{samepage}
\subsection{Threshold of the folded-shell order}
\label{app:D4}

\begin{appdprop}
\label{prop:shell-pleated}
On the full bond set of an $L\times L$ square lattice with periodic boundaries in both directions, the folded-shell order satisfies $R(\pi_{\mathrm{fs}})=2L-1$ for every integer $L\ge3$.
\end{appdprop}
\end{samepage}

The full proof is given in Sec.~S1 of the Supplemental Material~\cite{supplement}, and here we give its idea. We place the base site at the origin. Generating the shells in turn grows a diamond-shaped cluster outward from the origin. An ordinary bond joins two neighboring sites within the coordinate range, so it joins a site $u$ of $S_d$ to a site $v$ of $S_{d+1}$. A seam bond joins the two end values $h-L+1$ and $h$ of one component across the periodic boundary.

\paragraph*{Span as shell size plus offset.}
Each shell is a contiguous block of the generation chain. Write the place of a site for the number of sites of its shell visited before it. Between $u$ and $v$ lie the sites of $S_d$ after $u$ and the sites of $S_{d+1}$ up to and including $v$, so
\begin{equation}
\pi_{\mathrm{fs}}(v)-\pi_{\mathrm{fs}}(u)=\lvert S_d\rvert+\lambda ,
\label{eq:shell-span-decomposition}
\end{equation}
where the offset $\lambda$ is the place of $v$ minus the place of $u$. If $v$ held the same place in $S_{d+1}$ as $u$ holds in $S_d$, the span would be exactly $\lvert S_d\rvert$, the number of sites in the outermost layer of the cluster at that step. Supplemental Fig.~S1(b) shows this decomposition for the bond joining ranks 17 and 28 at $L=6$.

\begin{figure}[t]
\centering
\includegraphics[width=\columnwidth]{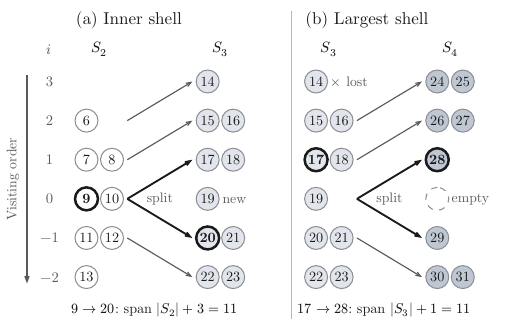}
\caption{Row shift of the folded-shell order at $L=6$ ($h=3$), before and at the largest shell. Rows are listed in visiting order, with $i$ decreasing from top to bottom, and the numbers are the ranks $\pi_{\mathrm{fs}}$. Each arrow points from a row of $S_d$ to the row of $S_{d+1}$ that inherits its number of sites. Arrows relate rows, not bonds. The bottom row has no row to move to in either panel. (a) From $S_2$ to $S_3$, row 0 splits into rows $\pm1$ and a new row 0 (rank 19) appears. (b) From $S_3$ to $S_4$, the edge row $i=3$ (rank 14) has no row to move to, row 0 still splits, and row 0 of $S_4$ is empty. Heavy outlines mark the two endpoints of the bond joining ranks 9 and 20 in (a) and of the bond joining ranks 17 and 28 in (b). Counting places from zero, the first goes from place 3 to place 6, so its span is $8+3=11$. The split of row 0 adds 2 and the new row 0 adds 1. The second goes from place 3 to place 4, so its span is $10+1=11$. The two sites of row 1, which rank 17 has not yet passed, add 2, and the lost edge row subtracts 1.}
\label{fig:shell-offset-rows}
\end{figure}

\paragraph*{Why the offset is small.}
To find the offset, we count the sites visited before each endpoint in its own shell. We visit rows in decreasing order of $i$, with at most two sites per row. In the next shell, each nonzero row inherits the occupancy of the row one step closer to row 0 in the old shell (Fig.~\ref{fig:shell-offset-rows}). When we subtract the counts, matching rows cancel if each precedes its respective endpoint.

Consider a bond from $u=(i,j)$ to $(i+1,j)$ with $i\ge0$. Of the rows before $u$, only row $h$ of $S_d$ has no row to move to. The last row also has no successor, but it follows both endpoints. The place therefore decreases by the occupancy of row $h$.

For a bond from $u=(i,j)$ to $(i-1,j)$ with $i\le0$, row 0 of $S_d$ is copied to rows $+1$ and $-1$, and a new row 0 appears in $S_{d+1}$. At $i=0$, only the copy at $+1$ precedes the destination row. At $i<0$, both copies precede it, but the original row 0 already precedes $u$. In either case the net gain before subtracting the occupancy of row $h$ is the sum of the occupancies of the old and new rows 0.

For a sideways bond with $i\ge0$, the gain is instead the occupancy of row $i$ plus at most one place within the row. This extra place is possible only when $u$ is alone in its row, so the gain is at most two. For $i<0$ the gain is no larger than for the move to $(i-1,j)$. Thus we take the larger of two and the combined occupancies of the two rows 0, then subtract the occupancy of row $h$ to bound the offset (Supplemental Material, Sec.~S1).

\paragraph*{Combining the two.}
Table~\ref{tab:shell-bounds} gives the resulting upper bounds on the span of ordinary bonds. Inner shells are small and leave room for an offset of a few sites. For $1\le d\le h-2$ the duplicated and the new row 0 hold two sites each and no row is lost, so the offset is at most 4, and for $d=0$ the single site of $S_0$ limits it to 3. At $d=h-1$ (for $h\ge2$) the next shell reaches the edge of the coordinate range. For even $L$ only $j=+h$ remains in row 0 of $S_h$, which gives at most $2+1=3$. For odd $L$ both $j=\pm h$ remain and the bound stays 4. At $d=h$, row 0 of $S_{h+1}$ is empty and the lost first row $i=h$ holds a single site, so the offset is at most $2-1=1$ for either parity. For $h<d<2h$, row 0 is empty and the lost first row holds two sites, so the offset is at most 0. These bounds apply to the signed offset, and a negative offset only shortens the span. The Supplemental Material derives the bounds for each bond direction. These upper bounds need not be attained in every shell.

\begin{table}[t]
\caption{Upper bounds on the signed offset and span of ordinary bonds from shell $S_d$ to $S_{d+1}$ in folded-shell order. The rows for $d=h-1$ apply only for $h\ge2$.}
\label{tab:shell-bounds}
\footnotesize
\begin{ruledtabular}
\begin{tabular}{lccc}
$d$ & Shell size $\lvert S_d\rvert$ & Offset bound & Span bound \\
\colrule
$0$ & $1$ & $3$ & $4$ \\
$1\le d\le h-2$ & $4d$ & $4$ & $4d+4\le2L-4$ \\
$h-1$ (odd $L$) & $4h-4$ & $4$ & $2L-2$ \\
$h-1$ (even $L$) & $4h-4$ & $3$ & $2L-1$ \\
$h$ & $2L-2$ & $1$ & $2L-1$ \\
$h<d<2h$ & $\le2L-2$ & $0$ & $2L-2$ \\
\end{tabular}
\end{ruledtabular}
\end{table}

The span reaches $2L-1$ only from the largest shell $S_h$, which holds $2L-2$ sites and whose first row $i=h$ holds a single site, so that its offset is at most 1, and, for even $L$, from $S_{h-1}$. Seam bonds also have span at most $2L-1$. The bond $\{(h,0),(h,-1)\}$ attains this value, because $(h,0)$ is the first site of $S_h$ and $(h,-1)$ the second site of $S_{h+1}$, so the offset is 1. Hence $R(\pi_{\mathrm{fs}})=2L-1$. Exhaustive computation from the definition for $3\le L\le128$ also gives $2L-1$, and the value is unchanged when the first site is fixed.

\subsection{Karakhanyan-Riordan order}
\label{app:D5}

The Karakhanyan-Riordan order $\pi_{\mathrm{KR}}$, defined for even $L$, uses the same minimum-image displacements $z=(z_1,z_2)=(i,j)$ and visits the shells in increasing $d$~\cite{riordan1998,bezrukov2009}, but within a shell it sorts the sites in descending lexicographic order of $(\mathbf 1_{\{z_2>0\}},\allowbreak\mathbf 1_{\{z_1>0\}},\allowbreak\lvert z_1\rvert,\allowbreak\lvert z_2\rvert)$~\cite{bezrukov2009}. This order is an isoperimetric order of periodic lattices of even size~\cite{riordan1998,bezrukov2009}, and by its isoperimetric property it attains the smallest possible threshold~\cite{otachi2011}. On the periodic square lattice this minimum is $2L-1$~\cite{litaoshen1981}, so $R(\pi_{\mathrm{KR}})=2L-1$ for every even $L\ge4$, and the values computed with our implementation at $L=4,8,12,16,20$ are also $2L-1$. Within the same shell, folded-shell visits the sites in lexicographic order of $(-i,-j)$, and the Karakhanyan-Riordan order visits them in descending lexicographic order by quadrant.

\paragraph*{Three-dimensional construction.}
In three dimensions, each site is represented by a displacement $z=(z_1,z_2,z_3)$ whose components take the values $-L/2+1,\dots,L/2$, and the shells are visited in increasing $\lVert z\rVert_1$. Within each shell, the sites are sorted in descending lexicographic order of $(\mathbf 1_{\{z_3>0\}},\allowbreak\mathbf 1_{\{z_2>0\}},\allowbreak\mathbf 1_{\{z_1>0\}},\allowbreak\lvert z_1\rvert,\allowbreak\lvert z_2\rvert,\allowbreak\lvert z_3\rvert)$~\cite{bezrukov2009}. The origin is the first site. For even $L=4,6,8,12$, the threshold of this order is 23, 54, 96, and 217, respectively, and it is unchanged when the first site is fixed.

\begin{figure}[t]
\centering
\includegraphics[width=\columnwidth]{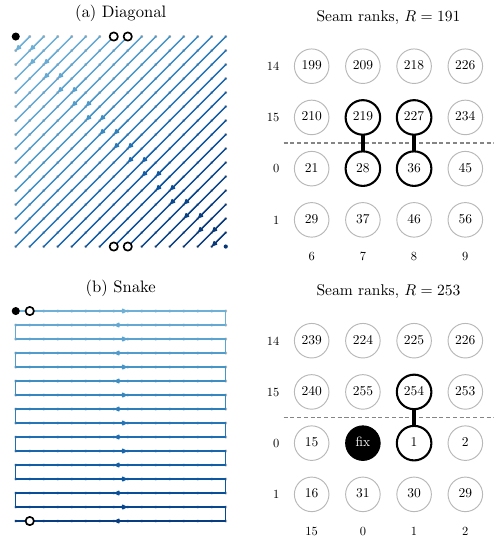}
\caption{(a) Diagonal and (b) snake orders on the periodic $16\times16$ lattice. On the left, arrows indicate the direction of traversal within each antidiagonal or row. Darker shades mark antidiagonals or rows visited later. The black circle marks the fixed spin and open circles mark the endpoints of the longest bonds. The right panels show the same $4\times4$ region as Fig.~\ref{fig:learned-couplings}. Numbers inside the circles give the generation positions of the free spins. Numbers outside the lattice are row and column indices. Dashed lines mark the periodic seam and thick lines the longest bonds.}
\label{fig:order-geometry}
\end{figure}

\subsection{Other generation orders}
\label{app:D6}

We give the visiting rules for the raster, snake, diagonal, and Hilbert orders of Sec.~\ref{sec:theory-C} and for the Morton order included in the two-dimensional analysis. We used the diagonal and Morton orders only for the $L=16$ Ising model. Sites have coordinates $(i,j)$ with $0\le i,j\le L-1$, and $(0,0)$ is the first site.

\begin{description}
\item[Raster~\cite{pixelcnn2016}] Rows $i=0,1,\dots,L-1$ in turn, each row in increasing $j$.
\item[Snake~\cite{teoh2024,cataldi2021}] Rows in the raster sequence, in increasing $j$ on even rows and in decreasing $j$ on odd rows.
\item[Hilbert~\cite{cataldi2021}] Hilbert curve for $L=2^n$. Within a $2\times2$ block the sequence is $(0,0),(0,1),(1,1),(1,0)$, and the blocks are arranged recursively by joining copies of the same rule with rotations and reflections. At $L=16$ the curve ends at $(0,L-1)$.
\item[Diagonal] Antidiagonals $i+j=0,1,\dots,2L-2$ in turn, each antidiagonal in increasing $i$.
\item[Morton~\cite{teoh2024}] For $L=2^n$, the bit-interleaved integer $\sum_{b=0}^{n-1}(2^{2b}j_b+2^{2b+1}i_b)$ built from the $b$th binary digits $i_b$, $j_b$ of $i$ and $j$. Within a $2\times2$ block the sequence is $(0,0),(0,1),(1,0),(1,1)$.
\end{description}

At $L=16$, the two orders not listed in Table~\ref{tab:order-bandwidths}, Morton and Karakhanyan-Riordan, have thresholds of 170 and 31 with periodic boundaries and 86 and 31 with open boundaries, respectively. Among these orders and those in Table~\ref{tab:order-bandwidths}, fixing the first site lowers only the periodic thresholds of snake and Hilbert, to 253 and 249, respectively.

Figure~\ref{fig:order-geometry} identifies the longest bonds along the seam in Fig.~\ref{fig:learned-couplings} after the first spin is fixed. In diagonal order, \mbox{F--J} and \mbox{G--K} have equal spans of $219-28=191$ and $227-36=191$, respectively. In snake order, \mbox{G--K} alone has the maximum span of $254-1=253$. Reducing the reach by one step below the respective thresholds therefore excludes two bonds along the seam in diagonal order and one in snake order.

\FloatBarrier
\section{Sampler architecture and training}
\label{app:training}

This appendix describes how the models of Secs.~\ref{sec:trained} and~\ref{sec:results} were trained. They are 426 two-dimensional single-layer LatticeGPT models, 14 three-dimensional single-layer models, 43 depth-control models, and 48 window-input multilayer perceptrons. We describe the target and objective, the model architecture, the optimization and settings, and the model populations in turn, and collect the three-dimensional training in the last subsection.

\subsection{Training target and objective}
\label{app:E1}

In all experiments, we fix the value of the first generated site and learn the conditional distribution of the remaining sites. Following earlier work~\cite{lizhangpan2026}, we fix the first Ising spin to $+1$. For the Potts and clock models, we analogously fix the first spin to state 0. Without an external field, the global spin flip of Ising and the global cyclic shift of states of Potts and clock leave the energy unchanged and carry the fixed value to every possible value, one transformation for each value. Applying to a sample of the conditional target one global transformation, chosen uniformly and independently of the sample, therefore yields a sample of the distribution before fixing without approximation. For Ising, this amounts to flipping all spins with probability $1/2$.

Below, $\boldsymbol\sigma$ denotes the configuration of the free variables excluding the fixed site, and $p_\beta(\boldsymbol\sigma)=e^{-\beta H(\boldsymbol\sigma)}/Z_\beta$ denotes its conditional target. Here $H$ is the Hamiltonian with the fixed value substituted, and for Ising $Z_\beta$ is half the partition function before fixing. The training criterion is the dimensionless variational free energy of the model $q_\theta(\cdot\mid\beta)$,
\begin{equation}
\mathcal L_\beta(\theta)=\mathbb E_{\boldsymbol\sigma\sim q_\theta(\cdot\mid\beta)}\bigl[\beta H(\boldsymbol\sigma)+\ln q_\theta(\boldsymbol\sigma\mid\beta)\bigr],
\label{eq:E1}
\end{equation}
which is estimated from model samples~\cite{wu2019}. The dimensionless free energy of the target is $-\ln Z_\beta$, and the difference between the two is the reverse KL divergence~\cite{wu2019,jordan1999},
\begin{equation}
\mathcal L_\beta(\theta)+\ln Z_\beta=D_{\mathrm{KL}}\bigl(q_\theta(\cdot\mid\beta)\,\|\,p_\beta\bigr)\ge0.
\label{eq:E2}
\end{equation}

A single temperature-conditioned model is trained jointly at several temperatures in the training interval $[\beta_{\min},\beta_{\max}]$~\cite{lizhangpan2026}. For an inverse-temperature sampling distribution $\rho$, the temperature-averaged loss is
\begin{equation}
\mathcal L_\rho(\theta)=\mathbb E_{\beta\sim\rho}\bigl[D_{\mathrm{KL}}\bigl(q_\theta(\cdot\mid\beta)\,\|\,p_\beta\bigr)\bigr] -\mathbb E_{\beta\sim\rho}\bigl[\ln Z_\beta\bigr].
\label{eq:E3}
\end{equation}

For fixed $\rho$, the last term does not depend on $\theta$, so lowering $\mathcal L_\rho$ is equivalent to lowering the average reverse KL divergence weighted by the same $\rho$. In the implementation, $\rho$ changes during training, and the zero-variance regularizer multiplies each temperature-specific gradient by a temperature-dependent factor, which changes the temperature weights of this average (Appendix~\ref{app:E3}).

\subsection{LatticeGPT architecture}
\label{app:E2}

\begin{figure*}[t]
\centering
\includegraphics[width=\textwidth]{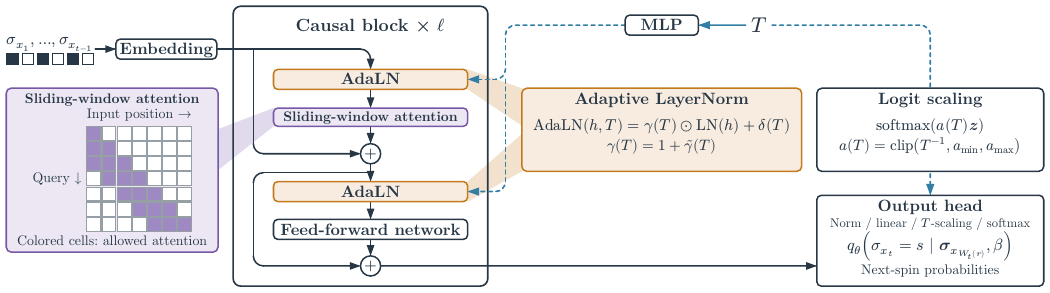}
\caption{LatticeGPT. Each of the $\ell$ blocks attends to a contiguous window of width $w$ ($w=3$ in the mask). Solid lines indicate hidden states, residual connections, and the temperature input to the multilayer perceptron (MLP). Dashed lines indicate temperature conditioning of the adaptive layer normalization (AdaLN) modules and the output.}
\label{fig:latticegpt}
\end{figure*}

LatticeGPT takes as input the spins arranged in the generation order $\pi$, shifted by one position, and applies a causal mask to the attention of each layer (Fig.~\ref{fig:latticegpt}). The hidden state at position $t$, where $\sigma_{x_t}$ is generated, therefore contains only spins generated earlier. Let $N$ be the number of sites, $\sigma_{x_t}$ the $t$th spin in the order, $\boldsymbol e$ the spin embedding, and $\boldsymbol p_t$ the positional embedding. The input hidden state is
\begin{equation}
\boldsymbol h_t^{(0)}=
\begin{cases}
\boldsymbol p_1, & t=1,\\
\boldsymbol e(\sigma_{x_{t-1}})+\boldsymbol p_t, & 2\le t\le N.
\end{cases}
\label{eq:E4}
\end{equation}

When the first spin is fixed, its value enters as the input at the second position, but the first position is neither sampled nor counted in the log probability. The model log probability is the sum of the conditional log probabilities of the free sites.

For Ising and Potts, the spin embedding is a learned vector for each state. For clock, state $s$ is represented by the point $(\cos(2\pi s/q),\sin(2\pi s/q))$ on the circle, which a learned linear map carries to the hidden dimension. Clock states with nearby angles thus receive nearby embeddings.

Causal attention of width $w$ lets the query at position $t$ read only key positions $j$ with $0\le t-j<w$. Because the input is shifted by one position, these positions carry at most $w$ immediately preceding spins, and this is the reach of a single layer. Near the start of the chain, only existing past positions are read.

Every layer adds a learned relative position bias to its attention logits. A query position $t$ is labeled by the site $x_t$ generated there, and a key position $j$ by the site $x_{j-1}$ of the spin it carries as input (the first position by $x_1$). The coordinate difference between the two sites along each lattice axis is folded to the shorter distance around the periodic boundary, and one scalar bias is assigned to each combination of folded displacement and head. This bias table is shared by all layers and is folded in the same way regardless of the boundary conditions. Because the bias depends only on positions and not on spin values, it does not enlarge the conditional dependence allowed by the mask.

Attention scores use a variant of query-key normalization~\cite{henry2020}. In each layer, the per-head query and key vectors are normalized by their root mean square over $d_h=32$ dimensions, and each is multiplied by learned elementwise gains. The query and key gains are separate from each other and shared by all heads of a layer. The dot product of the two vectors is multiplied by a learned per-head scale $e^{s_h}/d_h$, with $s_h$ initialized at $\tfrac12\ln d_h$, so that the initial scale equals the usual $1/\sqrt{d_h}$. The relative position bias is added separately to this dot-product term.

The temperature conditioning vector is obtained by passing the scalar $T$ through two linear maps with a Gaussian error linear unit (GELU) between them.
\begin{equation}
\boldsymbol c(T)=W_2\operatorname{GELU}(W_1T+\boldsymbol b_1)+\boldsymbol b_2.
\label{eq:E5}
\end{equation}

Each block has separate adaptive layer normalization (AdaLN) modules before the attention and before the feed-forward sublayer~\cite{Peebles_2023_ICCV}. Each AdaLN obtains the channelwise scale $\boldsymbol\gamma(T)$ and shift $\boldsymbol\delta(T)$ from the same $\boldsymbol c(T)$ through an independent linear map.
\begin{equation}
\begin{gathered}
\begin{pmatrix}\tilde{\boldsymbol\gamma}(T)\\\boldsymbol\delta(T)\end{pmatrix}
=W_{\mathrm{mod}}\boldsymbol c(T)+\boldsymbol b_{\mathrm{mod}},\\
\boldsymbol\gamma(T)=\boldsymbol 1+\tilde{\boldsymbol\gamma}(T),\\
\operatorname{AdaLN}(\boldsymbol h,T)
=\boldsymbol\gamma(T)\odot\operatorname{LN}(\boldsymbol h)+\boldsymbol\delta(T).
\end{gathered}
\label{eq:E6}
\end{equation}

Here $\operatorname{LN}$ is LayerNorm over channels and $\odot$ denotes elementwise multiplication. Because $W_{\mathrm{mod}}$ and $\boldsymbol b_{\mathrm{mod}}$ are initialized to zero, initially $\boldsymbol\gamma=\boldsymbol1$ and $\boldsymbol\delta=\boldsymbol0$. The attention output and the output of the feed-forward sublayer, which has a GELU between two linear maps, are each added residually to the input hidden state.

After the last block, a LayerNorm and a linear output layer are applied. Writing the resulting logits as $\boldsymbol z_t$ and the window of step $t$ as $W_t(r)$ (Appendix~\ref{app:threshold}), the probability of the next state $s\in\Sigma$ at $\beta=T^{-1}$ is
\begin{equation}
q_\theta(\sigma_{x_t}=s\mid\boldsymbol\sigma_{x_{W_t(r)}},\beta)
=\frac{\exp[a(T)z_{t,s}]}{\sum_{u\in\Sigma}\exp[a(T)z_{t,u}]}.
\label{eq:E7}
\end{equation}

The output scale $a(T)=\operatorname{clip}(T^{-1},a_{\min},a_{\max})$ equals $\beta$ between its two bounds, so that, as in the exponent of the Boltzmann factor $e^{-\beta E}$, the same logits give a sharper conditional distribution at lower temperature. The scale multiplies only the logits and is applied identically in evaluation and in sequential sampling, and AdaLN receives the unclipped $T$. Because the AdaLN modulation starts at zero, temperature enters the output at the start of training only through this scale.

\begin{table*}[t]
\caption{ESS of $L=16$ threshold pairs (minimum and maximum over three base seeds, or a single value when they agree to the digits shown). $n_{>r}$ is the number of bonds between free variables whose span exceeds $r$ at $r=R-1$. Both architectures use the same threshold pairs and base seeds. For the 12-state clock model, we trained WindowMLP once per base seed and selected one of two single-layer LatticeGPT runs per base seed (Appendix~\ref{app:E3}).}
\label{tab:windowmlp}
\footnotesize
\begin{ruledtabular}
\begin{tabular}{@{}lcccccc@{}}
Target, boundary, order & $R$ & $n_{>r}$ & WindowMLP $r=R-1$ & WindowMLP $r=R$ & LatticeGPT $r=R-1$ & LatticeGPT $r=R$ \\
\colrule
Ising, periodic, raster & 240 & 15 & 0.41 to 0.47 & 0.999 & 0.40 to 0.42 & 0.995 to 0.997 \\
Ising, open, raster & 16 & 239 & 0.0001 to 0.001 & 0.9999 & 0.0002 to 0.0004 & 0.999 \\
Ising, periodic, folded-row & 32 & 223 & 0.00007 to 0.0035 & 0.9996 & 0.00006 to 0.0037 & 0.995 to 0.996 \\
Ising, periodic, folded-shell & 31 & 28 & 0.12 to 0.21 & 0.997 & 0.13 to 0.16 & 0.991 to 0.993 \\
Potts, periodic, folded-shell & 31 & 28 & 0.056 to 0.094 & 0.988 & 0.038 to 0.059 & 0.971 to 0.975 \\
clock, periodic, folded-shell & 31 & 28 & 0.0017 to 0.026 & 0.962 to 0.964 & 0.019 to 0.026 & 0.963 to 0.968 \\
Ising, periodic, diagonal & 191 & 2 & 0.879 to 0.882 & 0.993 & 0.874 to 0.882 & 0.992 to 0.995 \\
Ising, periodic, snake & 253 & 1 & 0.945 to 0.953 & 0.997 to 0.998 & 0.941 to 0.949 & 0.9945 to 0.9955 \\
\end{tabular}
\end{ruledtabular}
\end{table*}

\subsection{Optimization and default settings}
\label{app:E3}

The gradient of Eq.~\eqref{eq:E1} is estimated with the score-function identity~\cite{williams1992}. At each inverse temperature, the baseline of a sample is the mean of $\ln q_\theta+\beta H$ over the other samples of the same local batch, so it does not change the expected gradient. A zero-variance regularizer, the sample variance of $\ln q_\theta+\beta H$ multiplied by $\alpha_{\mathrm{zv}}T^2$, is added to the loss. For a model that assigns positive probability to every configuration, the variance of this quantity under $q_\theta$ vanishes if and only if the model equals the target. The gradient of the regularizer, differentiated through $\ln q_\theta$ at fixed samples, multiplies the gradient at each temperature by $1+2\alpha_{\mathrm{zv}}T^2$, which lies between 1 and 3 for the values of $\alpha_{\mathrm{zv}}$ used.

Each update draws eight inverse temperatures and generates 512 samples at each. During the first 20 epochs, $\ln\beta$ is drawn uniformly from the training interval. Afterwards, the interval is divided into 64 bins of equal width in $\ln\beta$, and bins in which the sample variance of $\ln q_\theta+\beta H$ has been large are drawn more often. The training intervals are $0.1\le\beta\le2.0$ for Ising, $0.6\le\beta\le3.0$ for three-state Potts, $0.5\le\beta\le3.0$ for 12-state clock, and $0.1\le\beta\le0.5$ for three-dimensional Ising.

LatticeGPT has a hidden width of 192 and six attention heads. We train it for 1,000 epochs of 16 updates each, or 65,536 samples per epoch, using the SPlus optimizer~\cite{frans2025splus}, an initial learning rate of 0.4, and the ExpHyperbolicLR schedule~\cite{kim2024hyperboliclr}. Evaluation uses the weights at the end of training. For the 12-state clock model, we perform two training runs for each base seed $s$, using seeds $s$ and $s+10000$. We select the run with the lower mean validation loss over the final ten epochs. The validation loss is the variational free energy averaged over eight fixed inverse temperatures without the regularizer. The remaining settings will be provided with the code described in Data Availability.

The second run was selected in 14 of the 33 cases. With the first runs alone, the ESS was below 0.03 for all 21 models below the threshold and ranged from 0.54 to 0.98 for the 12 threshold models. Four of the latter had absolute relative deviations exceeding 5\% from the reference value for at least one of the five observables in Fig.~\ref{fig:observables-by-regime}.

\subsection{Two-dimensional model population}
\label{app:E4}

The two-dimensional analysis population of Secs.~\ref{sec:trained-B} and~\ref{sec:trained-D} consists of one model for each base seed $s\in\{125,137,2269\}$ in each of the 142 settings of single-layer models, 426 in total, of which 204 are at or above the threshold and 222 below it. A setting is a combination of target, lattice size, boundary conditions, generation order, and reach.

Two-dimensional Ising has 120 settings and 360 models, 180 at or above the threshold and 180 below it. Under open and periodic boundaries at $L=8,12,16,20$, the threshold pairs $r=R-1,R$ of the raster, folded-row, and folded-shell orders are compared, and some settings add reaches far from the threshold. At $L=16$, we also examined boundaries periodic only in $x$ (the row direction of raster) or only in $y$, and the snake, Karakhanyan-Riordan, diagonal, and Morton orders. The orders are defined in Sec.~\ref{sec:theory-C} and Appendix~\ref{app:shell-pleated}. Three-state Potts and 12-state clock use the same 11 settings at $L=16$, with 33 models each, 12 at or above the threshold and 21 below it. They compare $r=R-1,R$ for each of the folded-row and folded-shell orders under open and periodic boundaries, and three below-threshold settings with raster order under periodic boundaries, $r=32,64,128$, are added.

\subsection{Depth control}
\label{app:E5}

The depth control of Fig.~\ref{fig:ising-depth-window} consists of 43 Ising models trained separately from the analysis population, with 1 to 3 models in each of 33 combinations of the number of layers and the attention width. For depths $2\le\ell\le6$, no integer width gives $r=\ell(w-1)+1=240$ because 239 is prime, so at each depth we compared the two adjacent widths on either side of the threshold. Among the depths tested ($1\le\ell\le6$), only a single layer attains $r=R$. At these two widths, the ESS of the models below the threshold lies between 0.08 and 0.48, and that of the models above it is at least 0.98 in all cases.

These 43 models were trained before the architecture of Appendix~\ref{app:E2} and the settings of Appendix~\ref{app:E3} were fixed. They use the standard scaled dot product without query-key normalization, a relative position bias that labels a key position $j$ by the site $x_j$ generated there, an initial learning rate of 0.2, 32 bins for the adaptive sampling of $\ln\beta$, and training seeds 7, 42, and 117, and 23 of them fill each epoch with 32 updates of 256 samples at each inverse temperature. Their ESS values are therefore not directly comparable with those of the analysis population, but the single-layer change between $w=239$ and $w=240$ appears in both (0.37 and 0.99 here, 0.40 to 0.42 and at least 0.995 there).

\begin{table*}[t]
\caption{Ranges of relative deviations in the five observables. Minimum and maximum (in \%) of the relative deviation $100(X/X^{\mathrm{ref}}-1)$ over the models at or above the threshold in each comparison population. The two WindowMLP populations and the first LatticeGPT population are periodic $L=16$ Ising models, and the second LatticeGPT population is all 180 two-dimensional Ising models at or above the threshold in Fig.~\ref{fig:observables-by-regime}.}
\label{tab:comparison-ranges}
\footnotesize
\begin{ruledtabular}
\begin{tabular}{@{}lccccc@{}}
Comparison population & $E$ & $C_v$ & $\chi_0$ & $G_1$ & $U_4$ \\
\colrule
WindowMLP $r\ge R$, primary (15) & $[-0.128,0.080]$ & $[-1.261,1.746]$ & $[-0.926,2.385]$ & $[-2.713,1.144]$ & $[-0.112,0.159]$ \\
WindowMLP $r\ge R$, first nine & $[-0.092,0.080]$ & $[-1.261,1.074]$ & $[-0.926,2.385]$ & $[-1.650,0.640]$ & $[-0.032,0.088]$ \\
LatticeGPT Ising $r\ge R$, periodic $L=16$ (51) & $[-0.201,0.204]$ & $[-1.446,1.688]$ & $[-1.154,2.507]$ & $[-4.265,1.266]$ & $[-0.138,0.305]$ \\
LatticeGPT Ising $r\ge R$ (Fig.~\ref{fig:observables-by-regime}, 180) & $[-0.414,0.312]$ & $[-1.808,2.795]$ & $[-1.344,2.764]$ & $[-4.265,1.526]$ & $[-0.714,1.253]$ \\
\end{tabular}
\end{ruledtabular}
\end{table*}

\subsection{Window-input multilayer perceptron control}
\label{app:E6}

To check whether the threshold contrast and the seam interactions of Sec.~\ref{sec:trained} also appear in an implementation without attention, we trained a window-input multilayer perceptron (WindowMLP), whose reach is set directly at the input. The one-hot vectors of the $r$ immediately preceding spins in the window are concatenated and passed, together with a generation-rank embedding and the temperature input, to two hidden layers of width 512. The hidden layers read no further past, so the reach is $r$. The attention of LatticeGPT includes a learned bias that depends on the lattice displacement, whereas WindowMLP has no such bias. Training and evaluation are as for LatticeGPT, except that the clock models, unlike those of LatticeGPT, were trained once per seed (Appendix~\ref{app:E3}). The threshold pairs are the eight of Table~\ref{tab:windowmlp}, with three seeds each, 48 models in total. The last two pairs are the orders in which the hidden bias of Sec.~\ref{sec:trained-B} appeared.

The ESS separates at the same thresholds. In the first six pairs, the ESS of all 18 WindowMLP models below the threshold is below 0.5, and that of all 18 threshold models is above 0.96. In the diagonal and snake pairs, which miss only one or two bonds, the ESS is 0.88 to 0.95 below the threshold and at least 0.993 at the threshold. The presence-test verdicts of all 48 models also agree with those of LatticeGPT in the same settings.

Before the diagonal and snake WindowMLP models were trained, we fixed the primary and secondary comparison populations for the deviations in the five observables. The primary range is that of the 15 WindowMLP models at or above the threshold on the same target (periodic $L=16$ Ising), and one of the six diagonal and snake models below the threshold fell inside it (snake, seed 125). The secondary range is that of the 180 Ising LatticeGPT models at or above the threshold in Fig.~\ref{fig:observables-by-regime}, and five of the six fell inside it, including all the orders and seeds of the four LatticeGPT models inside the same range. Before any of the new runs had finished or been scored, we added a sensitivity analysis with the range of only the nine WindowMLP models at or above the threshold that were trained first, on the periodic $L=16$ Ising lattice with raster, folded-row, and folded-shell orders. None of the six fell inside this range, and snake seed 125, inside the primary range, falls outside it through its Binder cumulant. Table~\ref{tab:comparison-ranges} gives these three ranges alongside the range of the 51 LatticeGPT models used in Sec.~\ref{sec:trained}.

For non-target pairs in the seam block of the WindowMLP models below the threshold, the largest absolute value of the mean conditional interaction was about $0.48K$ for diagonal order and about $0.23K$ for snake order, similar to LatticeGPT. As in LatticeGPT, the conditional interactions varied with the configuration of the remaining spins. In the settings examined, an explicit lattice-displacement bias is therefore not necessary for these interactions to arise.

\subsection{Three-dimensional training}
\label{app:E7}

All three-dimensional models are single-layer models with the Karakhanyan-Riordan order and the first spin fixed on periodic cubic lattices, 14 in total. The threshold pairs are four settings at $L=4$ ($r=22,23$) and $L=8$ ($r=95,96$) with three seeds each, 12 models, and there are two threshold models on the $12^3$ lattice.

\paragraph*{Threshold pairs.}
Within the training interval $0.1\le\beta\le0.5$, the evaluation inverse temperatures number 8 at $L=4$ and 11 at $L=8$. Near the critical point, the ESS of the models below the threshold is 0.80 at $L=4$ and 0.44 to 0.45 at $L=8$, and at both sizes that of the threshold models is at least 0.978 at every evaluation inverse temperature. The reverse KL divergence estimate of the $L=8$ threshold models at $\beta_c\approx0.2217$ is 0.009 to 0.010. For the threshold models at both sizes, the difference between the mean energy and the reference was within 2.6 times the combined standard error $\sqrt{s_q^2+s_{\mathrm{ref}}^2}$ at every evaluation inverse temperature. Here $s_q$ is the standard error of the mean energy computed from model samples and $s_{\mathrm{ref}}$ that of the reference of Appendix~\ref{app:F1}. The presence-test results are in Appendix~\ref{app:F4}.

\paragraph*{$12^3$ training.}
Two threshold models with the first spin fixed ($r=R=217$) were trained over $0.1\le\beta\le0.5$ with training seeds 125 and 137. They were trained for 2,000 epochs, twice the number used for the other models, with the learning-rate schedule stretched to the same length, and their other settings are those of Appendix~\ref{app:E3}. Each model took about 18.9 hours on one NVIDIA GeForce RTX 5090. Evaluated with 65,536 independent samples at each of the 11 inverse temperatures in the training range, the models have their lowest ESS at $\beta_c$. There the ESS and the reverse KL divergence estimate are 0.910 and 0.045 for seed 125 and 0.909 and 0.046 for seed 137. These estimates use the $\ln Z_\beta$ obtained from the Swendsen-Wang reference of Appendix~\ref{app:F1}.

\FloatBarrier
\section{Reference calculations and measurements}
\label{app:measurement}

\subsection{Reference calculations}
\label{app:F1}

The target-bond presence test uses no reference samples. The references for the observables and the energy are described below.

\paragraph*{Two dimensions.}
The references for the observables of Fig.~\ref{fig:observables-by-regime} are computed from MCMC samples. Ising and Potts use Swendsen-Wang updates~\cite{swendsen1987}, while clock uses heat-bath updates with Metropolis-corrected overrelaxation. The same boundary conditions and first-site pinning as in the models are applied. Eight independent ensembles are started alternately from aligned and random initial states, and each ensemble stores 128 snapshots from 256 chains at intervals of 20 sweeps, 32,768 configurations per ensemble and 262,144 in total. Burn-in uses $4{,}000\lceil(L/16)^2\rceil$ sweeps, increased fourfold for Ising with a periodic direction. For clock, this count applies to heat-bath and overrelaxation updates separately. Equilibration is checked by comparing the results from the two kinds of initial state and by confirming that the ensemble means agree with the values of a separate benchmark simulation within three combined standard errors. The compared quantities are the bond-direction means for Ising and the energy per site for Potts and clock.

\paragraph*{Three dimensions.}
For $L=4$, the partition function and the mean energy are computed exactly. For $L=8$ and $L=12$, the mean energy is taken from a separate Swendsen-Wang simulation, which measures 64 independent chains after 1,000 burn-in sweeps and takes the standard error from the scatter of the chain means. Over all chains, it takes $2\times10^5$ samples at each evaluation inverse temperature and $10^6$ at each of 257 integration inverse temperatures. For both sizes, the log partition function is obtained by integrating the mean energy for $\beta\le0.5$ from the exact value $N\ln2$ at $\beta=0$, using the trapezoidal rule with Richardson extrapolation. To account for first-site pinning, $\ln2$ is subtracted from the log partition function. The reverse KL estimate is the average of $\ln q_\theta+\beta H$ over model samples plus this log partition function, and for $L=8$ and $L=12$ it inherits both the statistical error and the integration error of the thermodynamic integration. At $\beta_c$, the estimated statistical errors in $\ln Z$ are 0.0015 and 0.0027 for $L=8$ and $L=12$, respectively, and are common to all training seeds at each size.

\paragraph*{Removing one Ising bond.}
Let $x,z$ be the endpoints of the bond beyond reach in Fig.~\ref{fig:learned-couplings}(b), and write $s=\sigma_x\sigma_z$ and $K=\beta J$. To remove the Boltzmann factor $e^{Ks}$ from the target distribution $p$, we reweight each configuration by $e^{-Ks}$ and normalize. Since $s^2=1$, we have $e^{-Ks}=\cosh K-s\sinh K$. If the original correlation is $c=\langle s\rangle_p$, the correlation after removing the bond is
\begin{equation}
c_{\mathrm{cut}}
=\frac{\langle s e^{-Ks}\rangle_p}{\langle e^{-Ks}\rangle_p}
=\frac{c-\tanh K}{1-c\tanh K}.
\end{equation}

On the periodic $16\times16$ lattice, fixing the first spin leaves the mean of $s$ unchanged because $s$ is invariant under global spin reversal. Substituting the exact nearest-neighbor correlation $c\simeq0.726532$ for this lattice at criticality and $K_c=\tfrac12\ln(1+\sqrt{2})$ gives $c_{\mathrm{cut}}\simeq0.446769$.

\paragraph*{Removing two bonds simultaneously.}
The two missing bonds \mbox{F--J} and \mbox{G--K} in diagonal order form opposite sides of the plaquette in Fig.~\ref{fig:learned-couplings}(a). Denote the spin products on the two bonds by $s_1,s_2$ and set $t=\tanh K$ and $f=\langle s_1s_2\rangle_p$. To remove both bonds, we reweight each configuration by $(1-ts_1)(1-ts_2)$ and normalize. By symmetry, $\langle s_1\rangle_p=\langle s_2\rangle_p=c$, so the correlation across either bond becomes
\begin{equation}
\frac{\langle s_1(1-ts_1)(1-ts_2)\rangle_p}
{\langle(1-ts_1)(1-ts_2)\rangle_p}
=\frac{(1+t^2)c-t(1+f)}{1-2tc+t^2f}.
\end{equation}

The product $s_1s_2$ is unchanged if we pair the four spins along the other two sides of the plaquette. We changed the weights of these two sides from $t$ to $1/t$ in the sum over even subgraphs. To obtain $f$, we divided the modified sum by the original sum and multiplied by $t^2$. We evaluated each sum as a signed sum of Pfaffians for the four combinations of boundary signs on the torus. At criticality, $f\simeq0.614701$ and the correlation after removing both bonds is $0.362112$.

\paragraph*{Comparison with the trained models.}
For each model, we averaged the spin product across the missing bond over 32,768 configurations generated at criticality. For diagonal order, we first averaged the products across the two missing bonds in each configuration. The first two numerical columns of Table~\ref{tab:cut-bonds} give exact values for the same pairs in the target and after bond removal. The remaining columns give means and standard errors for each training seed.

\begin{table*}[t]
\caption{Correlations across the missing bonds at criticality. The last three columns give the trained results by seed.}
\label{tab:cut-bonds}
\begin{ruledtabular}
\begin{tabular}{lccccc}
Generation order & Target & After bond removal & 125 & 137 & 2269 \\
\colrule
snake & 0.7265 & 0.4468 & $0.6799\pm0.0047$ & $0.6819\pm0.0036$ & $0.6832\pm0.0041$ \\
diagonal & 0.7265 & 0.3621 & $0.6819\pm0.0023$ & $0.6825\pm0.0032$ & $0.6794\pm0.0047$ \\
\end{tabular}
\end{ruledtabular}
\end{table*}

\subsection{Observables and uncertainties}
\label{app:F2}

Observables are evaluated on the full configuration $\widetilde{\boldsymbol\sigma}$ obtained by restoring the fixed value of the first site to the configuration of the free variables. Physical bonds incident to the fixed site are included in the observables, and no bonds wrap across an open direction.

Let $q$ be the number of states and represent each spin by a unit vector $\mathbf u_x$ in its state space. For Ising, $\mathbf u_x=\widetilde\sigma_x$ is a scalar. Each Potts state $a$ is represented by a unit vector of a $(q-1)$-dimensional regular simplex satisfying $\mathbf u_a\cdot\mathbf u_b=(q\delta_{ab}-1)/(q-1)$~\cite{Alvarez_Ba_os_2010}. With $f_a$ the fraction of state $a$ in a configuration, the magnetization vector $\mathbf M=\sum_a f_a\mathbf u_a$ has magnitude $|\mathbf M|=[(q\sum_a f_a^2-1)/(q-1)]^{1/2}$. For clock, each spin is represented by the unit vector on a circle at angle $2\pi\widetilde\sigma_x/q$, and the two components of the magnetization vector are the real and imaginary parts of the complex number $N^{-1}\sum_xe^{2\pi i\widetilde\sigma_x/q}$~\cite{Lapilli_2006}.

The magnetization used for the observables of Fig.~\ref{fig:observables-by-regime} is $\mathbf M=N^{-1}\sum_x\mathbf u_x$, where $N=L^2$ is the number of sites including the fixed spin. The specific heat is estimated as the energy variance of the generated samples divided by $NT^2$. The Fourier power is $G_1=N^{-1}\langle\|\sum_x\mathbf u_xe^{-i\boldsymbol k_1\cdot x}\|^2\rangle$ with $\boldsymbol k_1=(2\pi/L,0)$. The Binder cumulant $U_4$ is normalized for the number $D$ of independent components~\cite{Sandvik_2010}.
\begin{equation}
\begin{aligned}
\chi_0&=N\left(\langle|\mathbf M|^2\rangle-|\langle\mathbf M\rangle|^2\right),\\
U_4&=\frac{D+2}{2}-\frac{D}{2}\frac{\langle|\mathbf M|^4\rangle}{\langle|\mathbf M|^2\rangle^2}.
\end{aligned}
\label{eq:F1}
\end{equation}

Here $D=1$ for Ising and $D=2$ for three-state Potts and 12-state clock. Unlike the zero-field susceptibility in Sec.~\ref{sec:results-3d}, $\chi_0$ measures fluctuations about the mean magnetization of the fixed-spin ensemble. The relative deviation in Fig.~\ref{fig:observables-by-regime} is $100(X/X^{\mathrm{ref}}-1)$.

The reference center $X^{\mathrm{ref}}$ of a two-dimensional standard observable is computed by pooling the sufficient statistics of the eight independent ensembles ($n_{\mathrm{rep}}=8$), and the reference standard error $s_{\mathrm{ref}}$ is obtained from the scatter of the per-ensemble estimates $X^{(h)}$.
\begin{equation}
\begin{aligned}
\bar X&=\frac1{n_{\mathrm{rep}}}\sum_{h=1}^{n_{\mathrm{rep}}}X^{(h)},\\
s_{\mathrm{ref}}^2&=\frac1{n_{\mathrm{rep}}(n_{\mathrm{rep}}-1)}\sum_{h=1}^{n_{\mathrm{rep}}}\bigl(X^{(h)}-\bar X\bigr)^2.
\end{aligned}
\label{eq:F2}
\end{equation}

In two dimensions, the observables and the ESS of a model are all computed from the same 32,768 samples, and samples from different trained models are not pooled. The standard error of a model estimate is obtained by delete-one jackknife over eight blocks of 4,096 samples.

\paragraph*{Direction of the deviations below the threshold.}
Among the 222 models below the threshold, 220 have a larger energy magnitude than the reference, 220 a larger Binder cumulant, and 220 a smaller $G_1$, and 218 satisfy all three conditions.

\paragraph*{Three-dimensional finite-size scaling.}
In Sec.~\ref{sec:results-3d}, we evaluate the three-dimensional observables at the literature critical point $\beta_c=0.2216546$~\cite{ferrenberg2018}, independently of the finite-size Binder crossings. At each of the five grid points nearest $\beta_c$, the samples are reweighted to $\beta_c$, the neural samples with importance weights $e^{-\beta_c H}/q_\theta$ and the Wolff samples with $e^{-(\beta_c-\beta)H}$, and the five estimates are averaged without fitting in $\beta$. The slope follows from energy covariances as
\begin{equation}
\partial_\beta U_4=\Bigl(\frac32-U_4\Bigr)\!\left[\langle H\rangle-\frac{2\langle m^2H\rangle}{\langle m^2\rangle}+\frac{\langle m^4H\rangle}{\langle m^4\rangle}\right].
\end{equation}
The effective exponents are the slopes of $\ln\chi(\beta_c)$ and $\ln\partial_\beta U_4(\beta_c)$ against $\ln L$ between neighboring sizes. To locate the Binder crossing for each pair of successive sizes, we fit a quadratic to the difference between their $U_4(\beta)$ curves at four grid points on each side of the first sign change. We use 200 bootstrap replicates for both the sampler and Wolff data. Sampler uncertainties are bootstrap standard errors over samples with the trained models fixed. Because all models were sampled with the same random-number streams, the bootstrap resamples the same sample indices in every model and size, keeping the resulting covariance in the model averages, crossings, and effective exponents.

At each lattice size and inverse temperature, we fixed the number of Wolff cluster updates between measurements so that approximately $N$ spins were flipped on average, using the mean cluster size estimated in a preliminary run. After 2,000 such intervals for equilibration, we collected 200,000 measurements. We estimated the Wolff standard errors by block bootstrap using 200 consecutive blocks of 1,000 measurements each. Combined standard errors add the sampler and Wolff errors in quadrature.

\begin{figure*}[t]
\centering
\includegraphics[width=\textwidth]{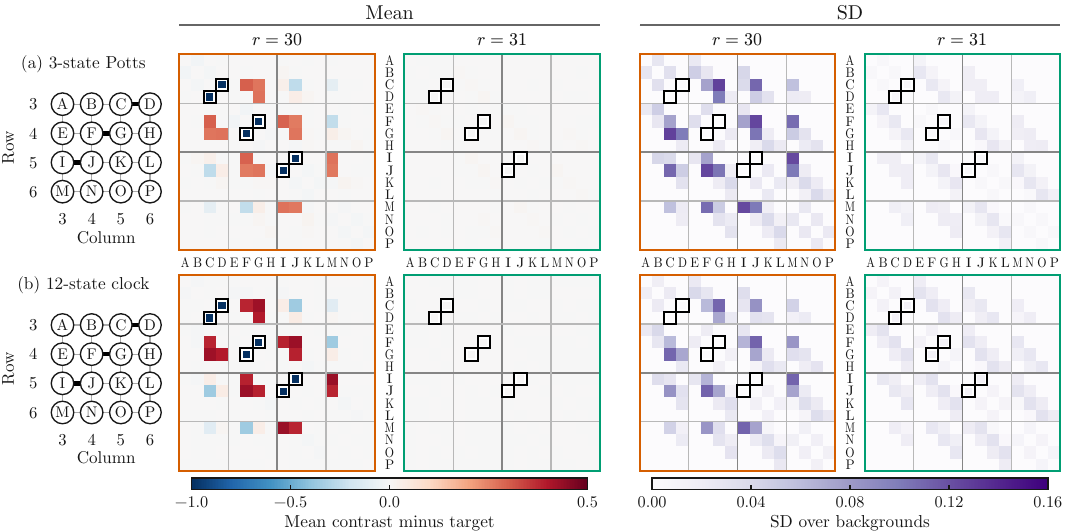}
\caption{Conditional interactions in (a) three-state Potts and (b) 12-state clock models. Thick lines on the site maps at left and black outlines in the matrices mark the three bonds of span $R=31$. The two left matrices in each row show the mean normalized contrast minus its target value, and the two right matrices show the standard deviation (SD) over backgrounds. Each statistic is computed over 2,048 backgrounds per model and then averaged over three training seeds.}
\label{fig:potts-clock-interactions}
\end{figure*}

\subsection{Conditional interactions in the Potts and clock models}
\label{app:F3}

We compare the three-state Potts and 12-state clock models trained with folded-shell order on the periodic $L=16$ lattice of Fig.~\ref{fig:threshold-pairs}(d). Both systems have threshold $R=31$. The $4\times4$ block spanning rows and columns 3 through 6 contains three of the 28 bonds of span 31. For all 120 pairs of sites in this block, we fix the two state pairs in Eq.~\eqref{eq:mixed-q} to $(0,0)$ and $(s,s)$, with $s=1$ for Potts and the antipodal state $s=6$ for clock. We divide the mixed difference by its value on a nearest-neighbor bond of the target, $2\beta J$ for Potts and $4\beta J$ for clock. The resulting contrast is 1 for nearest neighbors and 0 otherwise in the target. With the endpoint states fixed, any dependence of this contrast on the remaining spins implies a many-body term involving both endpoints.

In Fig.~\ref{fig:potts-clock-interactions} each model supplies its own backgrounds. For each model we take the largest absolute mean contrast among pairs that are not nearest neighbors. Across the three seeds at $r=30$, this maximum ranges from 0.280 to 0.325 for Potts and from 0.385 to 0.408 for clock. At $r=31$ the respective ranges are 0.008 to 0.013 and 0.004 to 0.008. The largest standard deviation over all pairs ranges from 0.125 to 0.133 for Potts and from 0.102 to 0.119 for clock at $r=30$, compared with 0.023 to 0.031 and 0.031 to 0.033 at $r=31$.

To isolate the effect of changing the background distribution, we also evaluated both models on the same 2,048 backgrounds from the $r=31$ model for each seed. Over the 46 pairs within reach of both models, the root mean square of the pairwise standard deviations was 3.18 to 4.76 times as large at $r=30$ as at $r=31$ for Potts and 2.20 to 2.36 times as large for clock.

\subsection{Details of the target-bond presence test}
\label{app:F4}

\paragraph*{Choice of states.}
For Ising, each selected spin is flipped. For three-state Potts and 12-state clock, one alternative state is drawn uniformly from the other $q-1$ states for each sampled configuration and site. The ratio in Eq.~\eqref{eq:rho} requires a nonzero target mixed difference for at least one of the 16 configurations. This condition was satisfied for every target bond tested.

\paragraph*{History of the criterion.}
The criterion $10^{-3}$ was set using 77 combinations of trained models and temperatures from two pilot studies, involving 38 distinct models. The interaction ratios were at most $9.2\times10^{-5}$ for vanished bonds and at least 0.58 for retained bonds. The criterion was then fixed for the full evaluation. Of the 426 models in the two-dimensional analysis population, 392 had not been examined in either pilot study.

\paragraph*{Numbers for the two-dimensional population.}
In the 222 models below the threshold, the ratios of all 20,685 bonds whose span exceeds $r$ are at most $3.2\times10^{-5}$, and in all 426 models the ratios of the remaining target bonds are at least 0.71. Across the six models highlighted in Figs.~\ref{fig:observables-by-regime} and~\ref{fig:bond-presence-population}, nine wrap-around bonds have span greater than $r$. Their ratios range from $4.3\times10^{-6}$ to $8.7\times10^{-6}$, so all nine are classified as vanished.

\paragraph*{Other temperatures.}
The presence test also separates the two sides of the threshold at other temperatures. We evaluated 24 models on the temperature grid of their target within the training range: the diagonal and snake threshold pairs of periodic $L=16$ Ising at 16 temperatures from $T/T_c=0.22$ to 4.4, and the folded-shell threshold pairs of three-state Potts and 12-state clock at 12 and 11 temperatures. In all 330 model-temperature conditions, the set of bonds classified as vanished was identical to the set of bonds whose span exceeds $r$. The ratios of such bonds were all at most $1.1\times10^{-4}$, and the ratios of the remaining target bonds were at least 0.44, except at the lowest Ising temperature, $T/T_c=0.22$, where the smallest was about 0.0049, about five times the criterion.

\paragraph*{Three dimensions.}
At $\beta_c$, all bonds of span $R$ in the models below the threshold, 8 at $L=4$ and 24 at $L=8$, are classified as vanished. The largest of these ratios, obtained from log probabilities computed in FP32, is $8.6\times10^{-6}$ at $L=4$ and $6.9\times10^{-5}$ at $L=8$, and it is the same for the three seeds at each size. The corresponding largest absolute mixed differences are $2^{-17}$ and $2^{-14}$, consistent with finite-precision residuals left in values that vanish in theory. The remaining target bonds and all target bonds of the threshold models have ratios of at least 0.996.

\subsection{Computational cost measurements}
\label{app:F5}

\paragraph*{Conditions.}
The costs in Fig.~\ref{fig:sampling-cost} and below were measured on one NVIDIA GeForce RTX 5090 with no other GPU jobs running. We used freshly initialized single-layer models with the same architecture as the trained models, and the two conditions differ only in generation order and attention width. TensorFloat-32 (TF32) was not used. Sampling was timed by generating batches of 1,024 samples in FP32 with the decoder used for training and evaluation. Each condition was measured five times after two warmup runs, except raster at $L=128$, which was measured three times. Model initialization and the first compilation were excluded, while the construction of the position-bias and mask tables and the initialization of the sampling state in each call were included in the timing.

\paragraph*{Operation count for several layers.}
With the hidden dimension and the number of heads fixed and the keys and values of earlier sites reused in each layer, local attention reads a past of width $w$ in each layer, so generating $N$ sites costs $O(Nw)$ operations per layer. For $\ell$ layers forming the reach $r=\ell(w-1)+1$, the total is $O(N\ell w)=O(N(r+\ell-1))$. For $w\ge2$, $\ell\le r-1$, so the total is $O(Nr)$, and $O(NR)$ at the threshold.

\begin{figure}[t]
\centering
\includegraphics[width=\columnwidth]{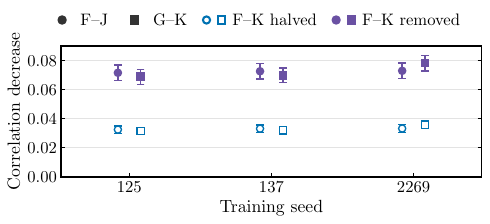}
\caption{Decrease in the correlations across \mbox{F--J} (circles) and \mbox{G--K} (squares) when the conditional interaction of \mbox{F--K} is halved (open symbols) or removed (filled symbols) in the trained models. Each point gives the original correlation minus the reweighted correlation. Error bars show the standard error of the paired difference on 2,048 configurations per seed.}
\label{fig:fk-intervention}
\end{figure}

\paragraph*{Two-dimensional sampling.}
The sampling time per site in Fig.~\ref{fig:sampling-cost}(a) is nearly constant at 0.17 to 0.25 ms for folded-shell, whereas for raster it grows with the reach and reaches 3.7 ms at $L=128$. The time ratio of the two orders is 1.4 at $L=16$, 5.2 at $L=64$, and 15 at $L=128$. The difference in the peak allocated memory during sampling also grows with the lattice, from 181 MiB for raster and 95 MiB for folded-shell at $L=32$ (a factor of 1.9) to 23,335 MiB (22.8 GiB) and 684 MiB (0.67 GiB) at $L=128$ (a factor of 34).

\paragraph*{Two-dimensional training.}
The training epoch time was measured by running the training code unchanged. One epoch contains 16 updates, each using 512 samples at each of eight inverse temperatures, plus one validation, and the log probabilities are computed in mixed precision using bfloat16 (BF16). The reported epoch times include the updates, the validation, and the checkpoint and CSV writes, and exclude the logging of the correlation length that the two-dimensional runs perform every fifth epoch. Excluding the first epoch, which contains the first compilation, we averaged four epochs for square lattices with $L\le32$. On small lattices the epoch times of the two orders are similar, 2.0 s for raster and 2.2 s for folded-shell at $L=8$. They are 5.2 s and 4.2 s at $L=16$ (a factor of 1.25) and 40.9 s and 16.1 s at $L=32$ (a factor of 2.5). Unlike sequential sampling, training requires storing activations across the full lattice for backpropagation. Even with a narrow attention window, this storage cost grows with the lattice volume. Without microbatching the log-probability calculation, both orders exceeded the 32~GB GPU memory limit at $L=64$, $96$, and $128$.

\paragraph*{Three dimensions.}
On cubic lattices the costs were measured under the same conditions. At $L=4$, 8, and 12 the threshold is 48, 448, and 1,584 for raster and 23, 96, and 217 for the Karakhanyan-Riordan order. The sampling time of raster divided by that of the Karakhanyan-Riordan order is 1.08, 1.35, and 2.25. The training epoch time is about 2 s for both orders at $L=4$, 12.8 s for raster and 8.8 s for Karakhanyan-Riordan at $L=8$, and 106.6 s and 33.4 s at $L=12$. The three-dimensional runs do not log the correlation length. Excluding the first epoch, we averaged six, seven, and three epochs at $L=4$, 8, and 12, and the training epochs of $8^3$ and $12^3$ were measured separately on the same machine.

\subsection{Removing a learned conditional interaction}
\label{app:F6}

We used the three diagonal-order Ising models at criticality with $L=16$ and $r=190$. Write $s_{xy}=\sigma_x\sigma_y$ and let $\boldsymbol\eta$ denote all spins except F and K in Fig.~\ref{fig:learned-couplings}(a). At fixed $\boldsymbol\eta$, the four values of $\ln q$ have a unique expansion in $1$, $\sigma_{\mathrm F}$, $\sigma_{\mathrm K}$, and $s_{\textrm{F--K}}$. By Eq.~\eqref{eq:conditional-interaction}, the coefficient of $s_{\textrm{F--K}}$ is $C_{\textrm{F--K}}(\boldsymbol\eta)$. We reweighted each configuration by
\begin{equation}
 w_\alpha=\exp[-\alpha C_{\textrm{F--K}}(\boldsymbol\eta)s_{\textrm{F--K}}].
\end{equation}
After normalization, the coefficient becomes $(1-\alpha)C_{\textrm{F--K}}(\boldsymbol\eta)$ for every background. Thus $\alpha=1$ removes all terms involving both F and K, including many-body terms.

For each training seed, we kept the original F and K spins with each of the 2,048 backgrounds used to evaluate $C_{\textrm{F--K}}$. For $xy=\textrm{F--J}$ or $\textrm{G--K}$, we estimated the reweighted correlation as $\sum_i w_{\alpha,i}s_{xy,i}/\sum_i w_{\alpha,i}$. Figure~\ref{fig:fk-intervention} compares it with the unweighted mean on the same configurations. At $\alpha=1$, the ESS of the reweighting factors was approximately 0.96 for all three seeds. Both correlations remained above $0.362$, the value after deleting \mbox{F--J} and \mbox{G--K} from the target (Table~\ref{tab:cut-bonds}). The \mbox{F--K} interaction thus explains only part of the difference.

\FloatBarrier
\section{High-temperature origin of the induced interactions}
\label{app:compensation}

To derive Eq.~\eqref{eq:path}, we expand the variational optimum about the uniform distribution $u$ at $K=0$.

\paragraph*{Allowed interactions.}
Fix the order and reach $r$. Write $p_K\propto\exp[K(U+V)]$, counting each bond once. The $K$-independent sums $U$ and $V$ contain the spin products on retained and missing bonds, respectively. Bonds to the pinned spin enter $U$ as local fields. For nonempty sets $A$ of free sites, the products $s_A=\prod_{x\in A}\sigma_x$ are orthonormal under $u$.

Let $\mathcal A_r$ contain all such sets $A$ with $\max_{x\in A}\pi(x)-\min_{x\in A}\pi(x)\le r$, including many-body terms and pairs absent from the target. Expanding the log conditionals gives
\begin{equation}
 q_\kappa\propto\exp\left(\sum_{A\in\mathcal A_r}\kappa_A s_A\right),
 \qquad U=\sum_{A\in\mathcal A_r}j_A s_A.
\end{equation}
Eliminating spins in reverse order leaves factors on at most the preceding $r$ spins, so this family covers exactly the positive window distributions. The target fixes $j_A$, but the variational coefficient $\kappa_A$ can be nonzero even for $j_A=0$.

\paragraph*{Expansion of the optimum.}
Differentiating the reverse KL divergence gives~\cite{barber1999}
\begin{equation}
\frac{\partial D(q_\kappa\Vert p_K)}{\partial\kappa_A}
=\operatorname{Cov}_{q_\kappa}\!\left(s_A,\ln\frac{q_\kappa}{p_K}\right).
\end{equation}
Expanding the log ratio and setting the derivative to zero gives
\begin{equation}
\begin{aligned}
&\sum_{B\in\mathcal A_r}(\kappa_B-Kj_B)\operatorname{Cov}_{q_\kappa}(s_A,s_B)\\
&\qquad=K\operatorname{Cov}_{q_\kappa}(s_A,V).
\end{aligned}
\end{equation}
We justify expanding the global minimizer about $u$. At $K=0$, only $u$ minimizes the divergence. The equations are analytic. By orthonormality their Jacobian with respect to $\kappa$ at the origin is the identity. The analytic implicit function theorem gives a unique local branch~\cite{krantz2003}. The window family is compact, being the continuous image of a finite product of closed simplices. Since the minimum is bounded above by $D(u\Vert p_K)\to0$, continuity forces all minimizers to approach $u$. They are therefore positive for sufficiently small $|K|$, with $\kappa_A=\langle s_A\ln q\rangle_u\to0$, and lie on this branch.

Since $\langle s_A V\rangle_u=0$ for every allowed product, $\kappa_A^\star=Kj_A+O(K^2)$. Inserting $q_r^\star/u=1+KU+O(K^2)$ and using $\langle UV\rangle_u=0$ gives
\begin{equation}
\begin{aligned}
\operatorname{Cov}_{q_r^\star}(s_A,V)&=K\langle s_AUV\rangle_u+O(K^2),\\
\kappa_A^\star&=Kj_A+K^2\langle s_AUV\rangle_u+O(K^3).
\end{aligned}
\end{equation}
Missing bonds leave the first-order coefficients unchanged and enter at second order through $UV$. Disjoint factors leave both ends of a missing bond and thus exceed the allowed span. A field at one endpoint leaves a single spin. A retained bond sharing one endpoint leaves the two outer spins. Each allowed path contributes once, with no many-body term at this order. The mixed difference in Eq.~\eqref{eq:conditional-interaction} therefore isolates the pair coefficient through second order.

Flipping the sublattice opposite the pinned spin (either sublattice without pinning) maps $K$ to $-K$ and preserves the window constraint. By uniqueness it maps the optima into one another. For two spins on the same sublattice, the mixed difference is unchanged under this transformation of spins and background. Its mean is thus even in $K$, giving Eq.~\eqref{eq:path}.

\paragraph*{Measurements.}
We used pairs at lattice distance two with span $\le R-1$ and at least one site on a missing bond. In diagonal order, 20, 6, and 1 pairs have zero, one, and two paths, respectively. At $K=0.1$ we averaged the signed interaction over each group, 512 backgrounds per seed, and three seeds. In Fig.~\ref{fig:critical-pairs}(b) we averaged each pair over 2,048 backgrounds per seed for snake and diagonal orders and 1,024 for raster, then over three seeds.

\bibliography{refs}

\begin{thebibliography}{80}%
\makeatletter
\providecommand \@ifxundefined [1]{%
 \@ifx{#1\undefined}
}%
\providecommand \@ifnum [1]{%
 \ifnum #1\expandafter \@firstoftwo
 \else \expandafter \@secondoftwo
 \fi
}%
\providecommand \@ifx [1]{%
 \ifx #1\expandafter \@firstoftwo
 \else \expandafter \@secondoftwo
 \fi
}%
\providecommand \natexlab [1]{#1}%
\providecommand \enquote  [1]{``#1''}%
\providecommand \bibnamefont  [1]{#1}%
\providecommand \bibfnamefont [1]{#1}%
\providecommand \citenamefont [1]{#1}%
\providecommand \href@noop [0]{\@secondoftwo}%
\providecommand \href [0]{\begingroup \@sanitize@url \@href}%
\providecommand \@href[1]{\@@startlink{#1}\@@href}%
\providecommand \@@href[1]{\endgroup#1\@@endlink}%
\providecommand \@sanitize@url [0]{\catcode `\\12\catcode `\$12\catcode
  `\&12\catcode `\#12\catcode `\^12\catcode `\_12\catcode `\%12\relax}%
\providecommand \@@startlink[1]{}%
\providecommand \@@endlink[0]{}%
\providecommand \url  [0]{\begingroup\@sanitize@url \@url }%
\providecommand \@url [1]{\endgroup\@href {#1}{\urlprefix }}%
\providecommand \urlprefix  [0]{URL }%
\providecommand \Eprint [0]{\href }%
\providecommand \doibase [0]{https://doi.org/}%
\providecommand \selectlanguage [0]{\@gobble}%
\providecommand \bibinfo  [0]{\@secondoftwo}%
\providecommand \bibfield  [0]{\@secondoftwo}%
\providecommand \translation [1]{[#1]}%
\providecommand \BibitemOpen [0]{}%
\providecommand \bibitemStop [0]{}%
\providecommand \bibitemNoStop [0]{.\EOS\space}%
\providecommand \EOS [0]{\spacefactor3000\relax}%
\providecommand \BibitemShut  [1]{\csname bibitem#1\endcsname}%
\let\auto@bib@innerbib\@empty
\bibitem [{\citenamefont {Wu}\ \emph {et~al.}(2019)\citenamefont {Wu},
  \citenamefont {Wang},\ and\ \citenamefont {Zhang}}]{wu2019}%
  \BibitemOpen
  \bibfield  {author} {\bibinfo {author} {\bibfnamefont {D.}~\bibnamefont
  {Wu}}, \bibinfo {author} {\bibfnamefont {L.}~\bibnamefont {Wang}},\ and\
  \bibinfo {author} {\bibfnamefont {P.}~\bibnamefont {Zhang}},\ }\bibfield
  {title} {\bibinfo {title} {Solving statistical mechanics using variational
  autoregressive networks},\ }\href
  {https://doi.org/10.1103/PhysRevLett.122.080602} {\bibfield  {journal}
  {\bibinfo  {journal} {Phys. Rev. Lett.}\ }\textbf {\bibinfo {volume} {122}},\
  \bibinfo {pages} {080602} (\bibinfo {year} {2019})}\BibitemShut {NoStop}%
\bibitem [{\citenamefont {Sharir}\ \emph {et~al.}(2020)\citenamefont {Sharir},
  \citenamefont {Levine}, \citenamefont {Wies}, \citenamefont {Carleo},\ and\
  \citenamefont {Shashua}}]{sharir2020}%
  \BibitemOpen
  \bibfield  {author} {\bibinfo {author} {\bibfnamefont {O.}~\bibnamefont
  {Sharir}}, \bibinfo {author} {\bibfnamefont {Y.}~\bibnamefont {Levine}},
  \bibinfo {author} {\bibfnamefont {N.}~\bibnamefont {Wies}}, \bibinfo {author}
  {\bibfnamefont {G.}~\bibnamefont {Carleo}},\ and\ \bibinfo {author}
  {\bibfnamefont {A.}~\bibnamefont {Shashua}},\ }\bibfield  {title} {\bibinfo
  {title} {Deep autoregressive models for the efficient variational simulation
  of many-body quantum systems},\ }\href
  {https://doi.org/10.1103/PhysRevLett.124.020503} {\bibfield  {journal}
  {\bibinfo  {journal} {Phys. Rev. Lett.}\ }\textbf {\bibinfo {volume} {124}},\
  \bibinfo {pages} {020503} (\bibinfo {year} {2020})}\BibitemShut {NoStop}%
\bibitem [{\citenamefont {Nicoli}\ \emph {et~al.}(2020)\citenamefont {Nicoli},
  \citenamefont {Nakajima}, \citenamefont {Strodthoff}, \citenamefont {Samek},
  \citenamefont {M{\"u}ller},\ and\ \citenamefont {Kessel}}]{nicoli2020}%
  \BibitemOpen
  \bibfield  {author} {\bibinfo {author} {\bibfnamefont {K.~A.}\ \bibnamefont
  {Nicoli}}, \bibinfo {author} {\bibfnamefont {S.}~\bibnamefont {Nakajima}},
  \bibinfo {author} {\bibfnamefont {N.}~\bibnamefont {Strodthoff}}, \bibinfo
  {author} {\bibfnamefont {W.}~\bibnamefont {Samek}}, \bibinfo {author}
  {\bibfnamefont {K.-R.}\ \bibnamefont {M{\"u}ller}},\ and\ \bibinfo {author}
  {\bibfnamefont {P.}~\bibnamefont {Kessel}},\ }\bibfield  {title} {\bibinfo
  {title} {Asymptotically unbiased estimation of physical observables with
  neural samplers},\ }\href {https://doi.org/10.1103/PhysRevE.101.023304}
  {\bibfield  {journal} {\bibinfo  {journal} {Phys. Rev. E}\ }\textbf {\bibinfo
  {volume} {101}},\ \bibinfo {pages} {023304} (\bibinfo {year}
  {2020})}\BibitemShut {NoStop}%
\bibitem [{\citenamefont {Albergo}\ \emph {et~al.}(2019)\citenamefont
  {Albergo}, \citenamefont {Kanwar},\ and\ \citenamefont
  {Shanahan}}]{albergo2019}%
  \BibitemOpen
  \bibfield  {author} {\bibinfo {author} {\bibfnamefont {M.~S.}\ \bibnamefont
  {Albergo}}, \bibinfo {author} {\bibfnamefont {G.}~\bibnamefont {Kanwar}},\
  and\ \bibinfo {author} {\bibfnamefont {P.~E.}\ \bibnamefont {Shanahan}},\
  }\bibfield  {title} {\bibinfo {title} {Flow-based generative models for
  {Markov} chain {Monte Carlo} in lattice field theory},\ }\href
  {https://doi.org/10.1103/PhysRevD.100.034515} {\bibfield  {journal} {\bibinfo
   {journal} {Phys. Rev. D}\ }\textbf {\bibinfo {volume} {100}},\ \bibinfo
  {pages} {034515} (\bibinfo {year} {2019})}\BibitemShut {NoStop}%
\bibitem [{\citenamefont {Kanwar}\ \emph {et~al.}(2020)\citenamefont {Kanwar},
  \citenamefont {Albergo}, \citenamefont {Boyda}, \citenamefont {Cranmer},
  \citenamefont {Hackett}, \citenamefont {Racani{\`e}re}, \citenamefont
  {Rezende},\ and\ \citenamefont {Shanahan}}]{kanwar2020}%
  \BibitemOpen
  \bibfield  {author} {\bibinfo {author} {\bibfnamefont {G.}~\bibnamefont
  {Kanwar}}, \bibinfo {author} {\bibfnamefont {M.~S.}\ \bibnamefont {Albergo}},
  \bibinfo {author} {\bibfnamefont {D.}~\bibnamefont {Boyda}}, \bibinfo
  {author} {\bibfnamefont {K.}~\bibnamefont {Cranmer}}, \bibinfo {author}
  {\bibfnamefont {D.~C.}\ \bibnamefont {Hackett}}, \bibinfo {author}
  {\bibfnamefont {S.}~\bibnamefont {Racani{\`e}re}}, \bibinfo {author}
  {\bibfnamefont {D.~J.}\ \bibnamefont {Rezende}},\ and\ \bibinfo {author}
  {\bibfnamefont {P.~E.}\ \bibnamefont {Shanahan}},\ }\bibfield  {title}
  {\bibinfo {title} {Equivariant flow-based sampling for lattice gauge
  theory},\ }\href {https://doi.org/10.1103/PhysRevLett.125.121601} {\bibfield
  {journal} {\bibinfo  {journal} {Phys. Rev. Lett.}\ }\textbf {\bibinfo
  {volume} {125}},\ \bibinfo {pages} {121601} (\bibinfo {year}
  {2020})}\BibitemShut {NoStop}%
\bibitem [{\citenamefont {Wang}()}]{Wang:2026pmv}%
  \BibitemOpen
  \bibfield  {author} {\bibinfo {author} {\bibfnamefont {L.}~\bibnamefont
  {Wang}},\ }\href@noop {} {\bibinfo {title} {Stochastic quantization as
  optimal control}},\ \Eprint {https://arxiv.org/abs/2607.21436}
  {arXiv:2607.21436} \BibitemShut {NoStop}%
\bibitem [{\citenamefont {Nicoli}\ \emph {et~al.}(2021)\citenamefont {Nicoli},
  \citenamefont {Anders}, \citenamefont {Funcke}, \citenamefont {Hartung},
  \citenamefont {Jansen}, \citenamefont {Kessel}, \citenamefont {Nakajima},\
  and\ \citenamefont {Stornati}}]{nicoli2021}%
  \BibitemOpen
  \bibfield  {author} {\bibinfo {author} {\bibfnamefont {K.~A.}\ \bibnamefont
  {Nicoli}}, \bibinfo {author} {\bibfnamefont {C.~J.}\ \bibnamefont {Anders}},
  \bibinfo {author} {\bibfnamefont {L.}~\bibnamefont {Funcke}}, \bibinfo
  {author} {\bibfnamefont {T.}~\bibnamefont {Hartung}}, \bibinfo {author}
  {\bibfnamefont {K.}~\bibnamefont {Jansen}}, \bibinfo {author} {\bibfnamefont
  {P.}~\bibnamefont {Kessel}}, \bibinfo {author} {\bibfnamefont
  {S.}~\bibnamefont {Nakajima}},\ and\ \bibinfo {author} {\bibfnamefont
  {P.}~\bibnamefont {Stornati}},\ }\bibfield  {title} {\bibinfo {title}
  {Estimation of thermodynamic observables in lattice field theories with deep
  generative models},\ }\href {https://doi.org/10.1103/PhysRevLett.126.032001}
  {\bibfield  {journal} {\bibinfo  {journal} {Phys. Rev. Lett.}\ }\textbf
  {\bibinfo {volume} {126}},\ \bibinfo {pages} {032001} (\bibinfo {year}
  {2021})}\BibitemShut {NoStop}%
\bibitem [{\citenamefont {Hohenberg}\ and\ \citenamefont
  {Halperin}(1977)}]{hohenberg1977}%
  \BibitemOpen
  \bibfield  {author} {\bibinfo {author} {\bibfnamefont {P.~C.}\ \bibnamefont
  {Hohenberg}}\ and\ \bibinfo {author} {\bibfnamefont {B.~I.}\ \bibnamefont
  {Halperin}},\ }\bibfield  {title} {\bibinfo {title} {Theory of dynamic
  critical phenomena},\ }\href {https://doi.org/10.1103/RevModPhys.49.435}
  {\bibfield  {journal} {\bibinfo  {journal} {Rev. Mod. Phys.}\ }\textbf
  {\bibinfo {volume} {49}},\ \bibinfo {pages} {435} (\bibinfo {year}
  {1977})}\BibitemShut {NoStop}%
\bibitem [{\citenamefont {Swendsen}\ and\ \citenamefont
  {Wang}(1987)}]{swendsen1987}%
  \BibitemOpen
  \bibfield  {author} {\bibinfo {author} {\bibfnamefont {R.~H.}\ \bibnamefont
  {Swendsen}}\ and\ \bibinfo {author} {\bibfnamefont {J.-S.}\ \bibnamefont
  {Wang}},\ }\bibfield  {title} {\bibinfo {title} {Nonuniversal critical
  dynamics in {Monte Carlo} simulations},\ }\href
  {https://doi.org/10.1103/PhysRevLett.58.86} {\bibfield  {journal} {\bibinfo
  {journal} {Phys. Rev. Lett.}\ }\textbf {\bibinfo {volume} {58}},\ \bibinfo
  {pages} {86} (\bibinfo {year} {1987})}\BibitemShut {NoStop}%
\bibitem [{\citenamefont {Wolff}(1989)}]{wolff1989}%
  \BibitemOpen
  \bibfield  {author} {\bibinfo {author} {\bibfnamefont {U.}~\bibnamefont
  {Wolff}},\ }\bibfield  {title} {\bibinfo {title} {Collective {Monte Carlo}
  updating for spin systems},\ }\href
  {https://doi.org/10.1103/PhysRevLett.62.361} {\bibfield  {journal} {\bibinfo
  {journal} {Phys. Rev. Lett.}\ }\textbf {\bibinfo {volume} {62}},\ \bibinfo
  {pages} {361} (\bibinfo {year} {1989})}\BibitemShut {NoStop}%
\bibitem [{\citenamefont {Kandel}\ \emph {et~al.}(1990)\citenamefont {Kandel},
  \citenamefont {Ben-Av},\ and\ \citenamefont {Domany}}]{kandel1990}%
  \BibitemOpen
  \bibfield  {author} {\bibinfo {author} {\bibfnamefont {D.}~\bibnamefont
  {Kandel}}, \bibinfo {author} {\bibfnamefont {R.}~\bibnamefont {Ben-Av}},\
  and\ \bibinfo {author} {\bibfnamefont {E.}~\bibnamefont {Domany}},\
  }\bibfield  {title} {\bibinfo {title} {Cluster dynamics for fully frustrated
  systems},\ }\href {https://doi.org/10.1103/PhysRevLett.65.941} {\bibfield
  {journal} {\bibinfo  {journal} {Phys. Rev. Lett.}\ }\textbf {\bibinfo
  {volume} {65}},\ \bibinfo {pages} {941} (\bibinfo {year} {1990})}\BibitemShut
  {NoStop}%
\bibitem [{\citenamefont {Bia{\l}as}\ \emph {et~al.}(2022)\citenamefont
  {Bia{\l}as}, \citenamefont {Korcyl},\ and\ \citenamefont
  {Stebel}}]{bialas2022}%
  \BibitemOpen
  \bibfield  {author} {\bibinfo {author} {\bibfnamefont {P.}~\bibnamefont
  {Bia{\l}as}}, \bibinfo {author} {\bibfnamefont {P.}~\bibnamefont {Korcyl}},\
  and\ \bibinfo {author} {\bibfnamefont {T.}~\bibnamefont {Stebel}},\
  }\bibfield  {title} {\bibinfo {title} {Hierarchical autoregressive neural
  networks for statistical systems},\ }\href
  {https://doi.org/10.1016/j.cpc.2022.108502} {\bibfield  {journal} {\bibinfo
  {journal} {Comput. Phys. Commun.}\ }\textbf {\bibinfo {volume} {281}},\
  \bibinfo {pages} {108502} (\bibinfo {year} {2022})}\BibitemShut {NoStop}%
\bibitem [{\citenamefont {Bia{\l}as}\ \emph {et~al.}(2026)\citenamefont
  {Bia{\l}as}, \citenamefont {Chahar}, \citenamefont {Korcyl}, \citenamefont
  {Stebel}, \citenamefont {Winiarski},\ and\ \citenamefont
  {Zapolski}}]{bialas2025_3d}%
  \BibitemOpen
  \bibfield  {author} {\bibinfo {author} {\bibfnamefont {P.}~\bibnamefont
  {Bia{\l}as}}, \bibinfo {author} {\bibfnamefont {V.}~\bibnamefont {Chahar}},
  \bibinfo {author} {\bibfnamefont {P.}~\bibnamefont {Korcyl}}, \bibinfo
  {author} {\bibfnamefont {T.}~\bibnamefont {Stebel}}, \bibinfo {author}
  {\bibfnamefont {M.}~\bibnamefont {Winiarski}},\ and\ \bibinfo {author}
  {\bibfnamefont {D.}~\bibnamefont {Zapolski}},\ }\bibfield  {title} {\bibinfo
  {title} {Hierarchical autoregressive neural networks in three-dimensional
  statistical system},\ }\href {https://doi.org/10.1016/j.cpc.2025.109892}
  {\bibfield  {journal} {\bibinfo  {journal} {Comput. Phys. Commun.}\ }\textbf
  {\bibinfo {volume} {318}},\ \bibinfo {pages} {109892} (\bibinfo {year}
  {2026})}\BibitemShut {NoStop}%
\bibitem [{\citenamefont {Biazzo}\ \emph {et~al.}(2024)\citenamefont {Biazzo},
  \citenamefont {Wu},\ and\ \citenamefont {Carleo}}]{biazzo2024}%
  \BibitemOpen
  \bibfield  {author} {\bibinfo {author} {\bibfnamefont {I.}~\bibnamefont
  {Biazzo}}, \bibinfo {author} {\bibfnamefont {D.}~\bibnamefont {Wu}},\ and\
  \bibinfo {author} {\bibfnamefont {G.}~\bibnamefont {Carleo}},\ }\bibfield
  {title} {\bibinfo {title} {Sparse autoregressive neural networks for
  classical spin systems},\ }\href {https://doi.org/10.1088/2632-2153/ad5783}
  {\bibfield  {journal} {\bibinfo  {journal} {Mach. Learn.: Sci. Technol.}\
  }\textbf {\bibinfo {volume} {5}},\ \bibinfo {pages} {025074} (\bibinfo {year}
  {2024})}\BibitemShut {NoStop}%
\bibitem [{\citenamefont {Bia{\l}as}\ \emph {et~al.}()\citenamefont
  {Bia{\l}as}, \citenamefont {Korcyl}, \citenamefont {Stebel}, \citenamefont
  {Stefa{\'n}ski},\ and\ \citenamefont {Zapolski}}]{bialas2026}%
  \BibitemOpen
  \bibfield  {author} {\bibinfo {author} {\bibfnamefont {P.}~\bibnamefont
  {Bia{\l}as}}, \bibinfo {author} {\bibfnamefont {P.}~\bibnamefont {Korcyl}},
  \bibinfo {author} {\bibfnamefont {T.}~\bibnamefont {Stebel}}, \bibinfo
  {author} {\bibfnamefont {A.}~\bibnamefont {Stefa{\'n}ski}},\ and\ \bibinfo
  {author} {\bibfnamefont {D.}~\bibnamefont {Zapolski}},\ }\href@noop {}
  {\bibinfo {title} {Sampling two-dimensional spin systems with
  transformers}},\ \Eprint {https://arxiv.org/abs/2604.27738}
  {arXiv:2604.27738} \BibitemShut {NoStop}%
\bibitem [{\citenamefont {Beltagy}\ \emph {et~al.}()\citenamefont {Beltagy},
  \citenamefont {Peters},\ and\ \citenamefont {Cohan}}]{beltagy2020}%
  \BibitemOpen
  \bibfield  {author} {\bibinfo {author} {\bibfnamefont {I.}~\bibnamefont
  {Beltagy}}, \bibinfo {author} {\bibfnamefont {M.~E.}\ \bibnamefont
  {Peters}},\ and\ \bibinfo {author} {\bibfnamefont {A.}~\bibnamefont
  {Cohan}},\ }\href@noop {} {\bibinfo {title} {{Longformer}: The long-document
  transformer}},\ \Eprint {https://arxiv.org/abs/2004.05150} {arXiv:2004.05150}
  \BibitemShut {NoStop}%
\bibitem [{\citenamefont {Zhong}\ \emph {et~al.}()\citenamefont {Zhong},
  \citenamefont {Duan}, \citenamefont {Liu}, \citenamefont {Zhang},\ and\
  \citenamefont {Tang}}]{zhong2026flashvan}%
  \BibitemOpen
  \bibfield  {author} {\bibinfo {author} {\bibfnamefont {L.}~\bibnamefont
  {Zhong}}, \bibinfo {author} {\bibfnamefont {W.}~\bibnamefont {Duan}},
  \bibinfo {author} {\bibfnamefont {J.}~\bibnamefont {Liu}}, \bibinfo {author}
  {\bibfnamefont {P.}~\bibnamefont {Zhang}},\ and\ \bibinfo {author}
  {\bibfnamefont {Y.}~\bibnamefont {Tang}},\ }\href@noop {} {\bibinfo {title}
  {Scalable physics-inspired transformers for spin glasses}},\ \Eprint
  {https://arxiv.org/abs/2606.22984} {arXiv:2606.22984} \BibitemShut {NoStop}%
\bibitem [{\citenamefont {{van den Oord}}\ \emph {et~al.}()\citenamefont {{van
  den Oord}}, \citenamefont {Dieleman}, \citenamefont {Zen}, \citenamefont
  {Simonyan}, \citenamefont {Vinyals}, \citenamefont {Graves}, \citenamefont
  {Kalchbrenner}, \citenamefont {Senior},\ and\ \citenamefont
  {Kavukcuoglu}}]{wavenet2016}%
  \BibitemOpen
  \bibfield  {author} {\bibinfo {author} {\bibfnamefont {A.}~\bibnamefont {{van
  den Oord}}}, \bibinfo {author} {\bibfnamefont {S.}~\bibnamefont {Dieleman}},
  \bibinfo {author} {\bibfnamefont {H.}~\bibnamefont {Zen}}, \bibinfo {author}
  {\bibfnamefont {K.}~\bibnamefont {Simonyan}}, \bibinfo {author}
  {\bibfnamefont {O.}~\bibnamefont {Vinyals}}, \bibinfo {author} {\bibfnamefont
  {A.}~\bibnamefont {Graves}}, \bibinfo {author} {\bibfnamefont
  {N.}~\bibnamefont {Kalchbrenner}}, \bibinfo {author} {\bibfnamefont
  {A.}~\bibnamefont {Senior}},\ and\ \bibinfo {author} {\bibfnamefont
  {K.}~\bibnamefont {Kavukcuoglu}},\ }\href@noop {} {\bibinfo {title}
  {{WaveNet}: A generative model for raw audio}},\ \Eprint
  {https://arxiv.org/abs/1609.03499} {arXiv:1609.03499} \BibitemShut {NoStop}%
\bibitem [{\citenamefont {Besag}(1974)}]{besag1974}%
  \BibitemOpen
  \bibfield  {author} {\bibinfo {author} {\bibfnamefont {J.}~\bibnamefont
  {Besag}},\ }\bibfield  {title} {\bibinfo {title} {Spatial interaction and the
  statistical analysis of lattice systems},\ }\href
  {https://doi.org/10.1111/j.2517-6161.1974.tb00999.x} {\bibfield  {journal}
  {\bibinfo  {journal} {J. R. Stat. Soc. Ser. B}\ }\textbf {\bibinfo {volume}
  {36}},\ \bibinfo {pages} {192} (\bibinfo {year} {1974})}\BibitemShut
  {NoStop}%
\bibitem [{\citenamefont {Lauritzen}(1996)}]{lauritzen1996}%
  \BibitemOpen
  \bibfield  {author} {\bibinfo {author} {\bibfnamefont {S.~L.}\ \bibnamefont
  {Lauritzen}},\ }\href {https://doi.org/10.1093/oso/9780198522195.001.0001}
  {\emph {\bibinfo {title} {Graphical Models}}}\ (\bibinfo  {publisher} {Oxford
  University Press},\ \bibinfo {address} {Oxford},\ \bibinfo {year}
  {1996})\BibitemShut {NoStop}%
\bibitem [{\citenamefont {Biazzo}(2023)}]{biazzo2023}%
  \BibitemOpen
  \bibfield  {author} {\bibinfo {author} {\bibfnamefont {I.}~\bibnamefont
  {Biazzo}},\ }\bibfield  {title} {\bibinfo {title} {The autoregressive neural
  network architecture of the {Boltzmann} distribution of pairwise interacting
  spins systems},\ }\href {https://doi.org/10.1038/s42005-023-01416-5}
  {\bibfield  {journal} {\bibinfo  {journal} {Commun. Phys.}\ }\textbf
  {\bibinfo {volume} {6}},\ \bibinfo {pages} {296} (\bibinfo {year}
  {2023})}\BibitemShut {NoStop}%
\bibitem [{\citenamefont {{Dinesh P. R.}}()}]{dinesh2023}%
  \BibitemOpen
  \bibfield  {author} {\bibinfo {author} {\bibnamefont {{Dinesh P. R.}}},\
  }\href@noop {} {\bibinfo {title} {Locality-constrained autoregressive cum
  conditional normalizing flow for lattice field theory simulations}},\ \Eprint
  {https://arxiv.org/abs/2304.01798} {arXiv:2304.01798} \BibitemShut {NoStop}%
\bibitem [{\citenamefont {Del~Bono}\ \emph {et~al.}(2025)\citenamefont
  {Del~Bono}, \citenamefont {Ricci-Tersenghi},\ and\ \citenamefont
  {Zamponi}}]{delbono2025}%
  \BibitemOpen
  \bibfield  {author} {\bibinfo {author} {\bibfnamefont {L.~M.}\ \bibnamefont
  {Del~Bono}}, \bibinfo {author} {\bibfnamefont {F.}~\bibnamefont
  {Ricci-Tersenghi}},\ and\ \bibinfo {author} {\bibfnamefont {F.}~\bibnamefont
  {Zamponi}},\ }\bibfield  {title} {\bibinfo {title} {Nearest-neighbors neural
  network architecture for efficient sampling of statistical physics models},\
  }\href {https://doi.org/10.1088/2632-2153/adcdc1} {\bibfield  {journal}
  {\bibinfo  {journal} {Mach. Learn.: Sci. Technol.}\ }\textbf {\bibinfo
  {volume} {6}},\ \bibinfo {pages} {025029} (\bibinfo {year}
  {2025})}\BibitemShut {NoStop}%
\bibitem [{\citenamefont {Chinn}\ \emph {et~al.}(1982)\citenamefont {Chinn},
  \citenamefont {Chv{\'a}talov{\'a}}, \citenamefont {Dewdney},\ and\
  \citenamefont {Gibbs}}]{chinn1982}%
  \BibitemOpen
  \bibfield  {author} {\bibinfo {author} {\bibfnamefont {P.~Z.}\ \bibnamefont
  {Chinn}}, \bibinfo {author} {\bibfnamefont {J.}~\bibnamefont
  {Chv{\'a}talov{\'a}}}, \bibinfo {author} {\bibfnamefont {A.~K.}\ \bibnamefont
  {Dewdney}},\ and\ \bibinfo {author} {\bibfnamefont {N.~E.}\ \bibnamefont
  {Gibbs}},\ }\bibfield  {title} {\bibinfo {title} {The bandwidth problem for
  graphs and matrices---a survey},\ }\href
  {https://doi.org/10.1002/jgt.3190060302} {\bibfield  {journal} {\bibinfo
  {journal} {J. Graph Theory}\ }\textbf {\bibinfo {volume} {6}},\ \bibinfo
  {pages} {223} (\bibinfo {year} {1982})}\BibitemShut {NoStop}%
\bibitem [{\citenamefont {Ciarella}\ \emph {et~al.}(2023)\citenamefont
  {Ciarella}, \citenamefont {Trinquier}, \citenamefont {Weigt},\ and\
  \citenamefont {Zamponi}}]{ciarella2023}%
  \BibitemOpen
  \bibfield  {author} {\bibinfo {author} {\bibfnamefont {S.}~\bibnamefont
  {Ciarella}}, \bibinfo {author} {\bibfnamefont {J.}~\bibnamefont {Trinquier}},
  \bibinfo {author} {\bibfnamefont {M.}~\bibnamefont {Weigt}},\ and\ \bibinfo
  {author} {\bibfnamefont {F.}~\bibnamefont {Zamponi}},\ }\bibfield  {title}
  {\bibinfo {title} {Machine-learning-assisted {Monte Carlo} fails at sampling
  computationally hard problems},\ }\href
  {https://doi.org/10.1088/2632-2153/acbe91} {\bibfield  {journal} {\bibinfo
  {journal} {Mach. Learn.: Sci. Technol.}\ }\textbf {\bibinfo {volume} {4}},\
  \bibinfo {pages} {010501} (\bibinfo {year} {2023})}\BibitemShut {NoStop}%
\bibitem [{\citenamefont {Ghio}\ \emph {et~al.}(2024)\citenamefont {Ghio},
  \citenamefont {Dandi}, \citenamefont {Krzakala},\ and\ \citenamefont
  {Zdeborov{\'a}}}]{ghio2024}%
  \BibitemOpen
  \bibfield  {author} {\bibinfo {author} {\bibfnamefont {D.}~\bibnamefont
  {Ghio}}, \bibinfo {author} {\bibfnamefont {Y.}~\bibnamefont {Dandi}},
  \bibinfo {author} {\bibfnamefont {F.}~\bibnamefont {Krzakala}},\ and\
  \bibinfo {author} {\bibfnamefont {L.}~\bibnamefont {Zdeborov{\'a}}},\
  }\bibfield  {title} {\bibinfo {title} {Sampling with flows, diffusion, and
  autoregressive neural networks from a spin-glass perspective},\ }\href
  {https://doi.org/10.1073/pnas.2311810121} {\bibfield  {journal} {\bibinfo
  {journal} {Proc. Natl. Acad. Sci. U.S.A.}\ }\textbf {\bibinfo {volume}
  {121}},\ \bibinfo {pages} {e2311810121} (\bibinfo {year} {2024})}\BibitemShut
  {NoStop}%
\bibitem [{\citenamefont {Del~Debbio}\ \emph {et~al.}(2021)\citenamefont
  {Del~Debbio}, \citenamefont {{Marsh Rossney}},\ and\ \citenamefont
  {Wilson}}]{deldebbio2021}%
  \BibitemOpen
  \bibfield  {author} {\bibinfo {author} {\bibfnamefont {L.}~\bibnamefont
  {Del~Debbio}}, \bibinfo {author} {\bibfnamefont {J.}~\bibnamefont {{Marsh
  Rossney}}},\ and\ \bibinfo {author} {\bibfnamefont {M.}~\bibnamefont
  {Wilson}},\ }\bibfield  {title} {\bibinfo {title} {Efficient modeling of
  trivializing maps for lattice $\phi^4$ theory using normalizing flows: {A}
  first look at scalability},\ }\href
  {https://doi.org/10.1103/PhysRevD.104.094507} {\bibfield  {journal} {\bibinfo
   {journal} {Phys. Rev. D}\ }\textbf {\bibinfo {volume} {104}},\ \bibinfo
  {pages} {094507} (\bibinfo {year} {2021})}\BibitemShut {NoStop}%
\bibitem [{\citenamefont {Paterson}\ \emph {et~al.}(1991)\citenamefont
  {Paterson}, \citenamefont {Schr{\"o}der}, \citenamefont {S{\'y}kora},\ and\
  \citenamefont {Vr{\v{t}}o}}]{paterson1991}%
  \BibitemOpen
  \bibfield  {author} {\bibinfo {author} {\bibfnamefont {M.~S.}\ \bibnamefont
  {Paterson}}, \bibinfo {author} {\bibfnamefont {H.}~\bibnamefont
  {Schr{\"o}der}}, \bibinfo {author} {\bibfnamefont {O.}~\bibnamefont
  {S{\'y}kora}},\ and\ \bibinfo {author} {\bibfnamefont {I.}~\bibnamefont
  {Vr{\v{t}}o}},\ }\href
  {https://pure.mpg.de/rest/items/item_1834971_4/component/file_2035141/content}
  {\emph {\bibinfo {title} {Optimal embedding of a toroidal mesh in a path}}},\
  \bibinfo {type} {Technical Report}\ \bibinfo {number} {MPI-I-91-126}\
  (\bibinfo  {institution} {Max-Planck-Institut f{\"u}r Informatik},\ \bibinfo
  {address} {Saarbr{\"u}cken},\ \bibinfo {year} {1991})\BibitemShut {NoStop}%
\bibitem [{\citenamefont {Schollw{\"o}ck}(2011)}]{schollwock2011}%
  \BibitemOpen
  \bibfield  {author} {\bibinfo {author} {\bibfnamefont {U.}~\bibnamefont
  {Schollw{\"o}ck}},\ }\bibfield  {title} {\bibinfo {title} {The density-matrix
  renormalization group in the age of matrix product states},\ }\href
  {https://doi.org/10.1016/j.aop.2010.09.012} {\bibfield  {journal} {\bibinfo
  {journal} {Ann. Phys. (N.Y.)}\ }\textbf {\bibinfo {volume} {326}},\ \bibinfo
  {pages} {96} (\bibinfo {year} {2011})}\BibitemShut {NoStop}%
\bibitem [{\citenamefont {Stoudenmire}\ and\ \citenamefont
  {White}(2012)}]{stoudenmire2012}%
  \BibitemOpen
  \bibfield  {author} {\bibinfo {author} {\bibfnamefont {E.~M.}\ \bibnamefont
  {Stoudenmire}}\ and\ \bibinfo {author} {\bibfnamefont {S.~R.}\ \bibnamefont
  {White}},\ }\bibfield  {title} {\bibinfo {title} {Studying two-dimensional
  systems with the density matrix renormalization group},\ }\href
  {https://doi.org/10.1146/annurev-conmatphys-020911-125018} {\bibfield
  {journal} {\bibinfo  {journal} {Annu. Rev. Condens. Matter Phys.}\ }\textbf
  {\bibinfo {volume} {3}},\ \bibinfo {pages} {111} (\bibinfo {year}
  {2012})}\BibitemShut {NoStop}%
\bibitem [{\citenamefont {Biswal}\ \emph {et~al.}()\citenamefont {Biswal},
  \citenamefont {Vuffray},\ and\ \citenamefont {Lokhov}}]{biswal2026}%
  \BibitemOpen
  \bibfield  {author} {\bibinfo {author} {\bibfnamefont {S.}~\bibnamefont
  {Biswal}}, \bibinfo {author} {\bibfnamefont {M.}~\bibnamefont {Vuffray}},\
  and\ \bibinfo {author} {\bibfnamefont {A.~Y.}\ \bibnamefont {Lokhov}},\
  }\href@noop {} {\bibinfo {title} {Selecting optimal variable order in
  autoregressive {Ising} models}},\ \Eprint {https://arxiv.org/abs/2602.20394}
  {arXiv:2602.20394} \BibitemShut {NoStop}%
\bibitem [{\citenamefont {{van den Oord}}\ \emph {et~al.}(2016)\citenamefont
  {{van den Oord}}, \citenamefont {Kalchbrenner}, \citenamefont {Espeholt},
  \citenamefont {Kavukcuoglu}, \citenamefont {Vinyals},\ and\ \citenamefont
  {Graves}}]{pixelcnn2016}%
  \BibitemOpen
  \bibfield  {author} {\bibinfo {author} {\bibfnamefont {A.}~\bibnamefont {{van
  den Oord}}}, \bibinfo {author} {\bibfnamefont {N.}~\bibnamefont
  {Kalchbrenner}}, \bibinfo {author} {\bibfnamefont {L.}~\bibnamefont
  {Espeholt}}, \bibinfo {author} {\bibfnamefont {K.}~\bibnamefont
  {Kavukcuoglu}}, \bibinfo {author} {\bibfnamefont {O.}~\bibnamefont
  {Vinyals}},\ and\ \bibinfo {author} {\bibfnamefont {A.}~\bibnamefont
  {Graves}},\ }\bibfield  {title} {\bibinfo {title} {Conditional image
  generation with {PixelCNN} decoders},\ }in\ \href
  {https://proceedings.neurips.cc/paper_files/paper/2016/file/b1301141feffabac455e1f90a7de2054-Paper.pdf}
  {\emph {\bibinfo {booktitle} {Advances in Neural Information Processing
  Systems}}},\ Vol.~\bibinfo {volume} {29}\ (\bibinfo  {publisher} {Curran
  Associates, Inc.},\ \bibinfo {address} {Red Hook, NY},\ \bibinfo {year}
  {2016})\ pp.\ \bibinfo {pages} {4790--4798}\BibitemShut {NoStop}%
\bibitem [{\citenamefont {Lin}\ and\ \citenamefont {Lin}(2011)}]{linlin2011}%
  \BibitemOpen
  \bibfield  {author} {\bibinfo {author} {\bibfnamefont {L.}~\bibnamefont
  {Lin}}\ and\ \bibinfo {author} {\bibfnamefont {Y.}~\bibnamefont {Lin}},\
  }\bibfield  {title} {\bibinfo {title} {Square-root rule of two-dimensional
  bandwidth problem},\ }\href {https://doi.org/10.1051/ita/2011120} {\bibfield
  {journal} {\bibinfo  {journal} {RAIRO Theor. Inform. Appl.}\ }\textbf
  {\bibinfo {volume} {45}},\ \bibinfo {pages} {399} (\bibinfo {year}
  {2011})}\BibitemShut {NoStop}%
\bibitem [{\citenamefont {Li}\ \emph {et~al.}(1981)\citenamefont {Li},
  \citenamefont {Tao},\ and\ \citenamefont {Shen}}]{litaoshen1981}%
  \BibitemOpen
  \bibfield  {author} {\bibinfo {author} {\bibfnamefont {Q.}~\bibnamefont
  {Li}}, \bibinfo {author} {\bibfnamefont {M.}~\bibnamefont {Tao}},\ and\
  \bibinfo {author} {\bibfnamefont {Y.}~\bibnamefont {Shen}},\ }\bibfield
  {title} {\bibinfo {title} {The bandwidth of the discrete tori {$C_m \times
  C_n$}},\ }\href@noop {} {\bibfield  {journal} {\bibinfo  {journal} {J. China
  Univ. Sci. Tech.}\ }\textbf {\bibinfo {volume} {11}},\ \bibinfo {pages} {1}
  (\bibinfo {year} {1981})},\ \bibinfo {note} {in Chinese}\BibitemShut
  {NoStop}%
\bibitem [{\citenamefont {Chv{\'a}talov{\'a}}(1975)}]{chvatalova1975}%
  \BibitemOpen
  \bibfield  {author} {\bibinfo {author} {\bibfnamefont {J.}~\bibnamefont
  {Chv{\'a}talov{\'a}}},\ }\bibfield  {title} {\bibinfo {title} {Optimal
  labelling of a product of two paths},\ }\href
  {https://doi.org/10.1016/0012-365X(75)90039-4} {\bibfield  {journal}
  {\bibinfo  {journal} {Discrete Math.}\ }\textbf {\bibinfo {volume} {11}},\
  \bibinfo {pages} {249} (\bibinfo {year} {1975})}\BibitemShut {NoStop}%
\bibitem [{\citenamefont {Riordan}(1998)}]{riordan1998}%
  \BibitemOpen
  \bibfield  {author} {\bibinfo {author} {\bibfnamefont {O.}~\bibnamefont
  {Riordan}},\ }\bibfield  {title} {\bibinfo {title} {An ordering on the even
  discrete torus},\ }\href {https://doi.org/10.1137/S0895480194278234}
  {\bibfield  {journal} {\bibinfo  {journal} {SIAM J. Discrete Math.}\ }\textbf
  {\bibinfo {volume} {11}},\ \bibinfo {pages} {110} (\bibinfo {year}
  {1998})}\BibitemShut {NoStop}%
\bibitem [{\citenamefont {Bezrukov}\ and\ \citenamefont
  {Leck}(2009)}]{bezrukov2009}%
  \BibitemOpen
  \bibfield  {author} {\bibinfo {author} {\bibfnamefont {S.~L.}\ \bibnamefont
  {Bezrukov}}\ and\ \bibinfo {author} {\bibfnamefont {U.}~\bibnamefont
  {Leck}},\ }\bibfield  {title} {\bibinfo {title} {A simple proof of the
  {Karakhanyan--Riordan} theorem on the even discrete torus},\ }\href
  {https://doi.org/10.1137/080715081} {\bibfield  {journal} {\bibinfo
  {journal} {SIAM J. Discrete Math.}\ }\textbf {\bibinfo {volume} {23}},\
  \bibinfo {pages} {1416} (\bibinfo {year} {2009})}\BibitemShut {NoStop}%
\bibitem [{\citenamefont {Otachi}\ and\ \citenamefont
  {Suda}(2011)}]{otachi2011}%
  \BibitemOpen
  \bibfield  {author} {\bibinfo {author} {\bibfnamefont {Y.}~\bibnamefont
  {Otachi}}\ and\ \bibinfo {author} {\bibfnamefont {R.}~\bibnamefont {Suda}},\
  }\bibfield  {title} {\bibinfo {title} {Bandwidth and pathwidth of
  three-dimensional grids},\ }\href
  {https://doi.org/10.1016/j.disc.2011.02.019} {\bibfield  {journal} {\bibinfo
  {journal} {Discrete Math.}\ }\textbf {\bibinfo {volume} {311}},\ \bibinfo
  {pages} {881} (\bibinfo {year} {2011})}\BibitemShut {NoStop}%
\bibitem [{\citenamefont {Kinnersley}(1992)}]{kinnersley1992}%
  \BibitemOpen
  \bibfield  {author} {\bibinfo {author} {\bibfnamefont {N.~G.}\ \bibnamefont
  {Kinnersley}},\ }\bibfield  {title} {\bibinfo {title} {The vertex separation
  number of a graph equals its path-width},\ }\href
  {https://doi.org/10.1016/0020-0190(92)90234-M} {\bibfield  {journal}
  {\bibinfo  {journal} {Inf. Process. Lett.}\ }\textbf {\bibinfo {volume}
  {42}},\ \bibinfo {pages} {345} (\bibinfo {year} {1992})}\BibitemShut
  {NoStop}%
\bibitem [{\citenamefont {Ellis}\ and\ \citenamefont
  {Warren}(2008)}]{ellis2008}%
  \BibitemOpen
  \bibfield  {author} {\bibinfo {author} {\bibfnamefont {J.}~\bibnamefont
  {Ellis}}\ and\ \bibinfo {author} {\bibfnamefont {R.}~\bibnamefont {Warren}},\
  }\bibfield  {title} {\bibinfo {title} {Lower bounds on the pathwidth of some
  grid-like graphs},\ }\href {https://doi.org/10.1016/j.dam.2007.02.006}
  {\bibfield  {journal} {\bibinfo  {journal} {Discrete Appl. Math.}\ }\textbf
  {\bibinfo {volume} {156}},\ \bibinfo {pages} {545} (\bibinfo {year}
  {2008})}\BibitemShut {NoStop}%
\bibitem [{\citenamefont {Teoh}\ and\ \citenamefont {Melko}()}]{teoh2024}%
  \BibitemOpen
  \bibfield  {author} {\bibinfo {author} {\bibfnamefont {Y.~H.}\ \bibnamefont
  {Teoh}}\ and\ \bibinfo {author} {\bibfnamefont {R.~G.}\ \bibnamefont
  {Melko}},\ }\href@noop {} {\bibinfo {title} {Autoregressive model path
  dependence near {Ising} criticality}},\ \Eprint
  {https://arxiv.org/abs/2408.15715} {arXiv:2408.15715} \BibitemShut {NoStop}%
\bibitem [{\citenamefont {Cataldi}\ \emph {et~al.}(2021)\citenamefont
  {Cataldi}, \citenamefont {Abedi}, \citenamefont {Magnifico}, \citenamefont
  {Notarnicola}, \citenamefont {Pozza}, \citenamefont {Giovannetti},\ and\
  \citenamefont {Montangero}}]{cataldi2021}%
  \BibitemOpen
  \bibfield  {author} {\bibinfo {author} {\bibfnamefont {G.}~\bibnamefont
  {Cataldi}}, \bibinfo {author} {\bibfnamefont {A.}~\bibnamefont {Abedi}},
  \bibinfo {author} {\bibfnamefont {G.}~\bibnamefont {Magnifico}}, \bibinfo
  {author} {\bibfnamefont {S.}~\bibnamefont {Notarnicola}}, \bibinfo {author}
  {\bibfnamefont {N.~D.}\ \bibnamefont {Pozza}}, \bibinfo {author}
  {\bibfnamefont {V.}~\bibnamefont {Giovannetti}},\ and\ \bibinfo {author}
  {\bibfnamefont {S.}~\bibnamefont {Montangero}},\ }\bibfield  {title}
  {\bibinfo {title} {{Hilbert} curve vs {Hilbert} space: exploiting fractal
  {2D} covering to increase tensor network efficiency},\ }\href
  {https://doi.org/10.22331/q-2021-09-29-556} {\bibfield  {journal} {\bibinfo
  {journal} {Quantum}\ }\textbf {\bibinfo {volume} {5}},\ \bibinfo {pages}
  {556} (\bibinfo {year} {2021})}\BibitemShut {NoStop}%
\bibitem [{\citenamefont {Vaswani}\ \emph {et~al.}(2017)\citenamefont
  {Vaswani}, \citenamefont {Shazeer}, \citenamefont {Parmar}, \citenamefont
  {Uszkoreit}, \citenamefont {Jones}, \citenamefont {Gomez}, \citenamefont
  {Kaiser},\ and\ \citenamefont {Polosukhin}}]{vaswani2017}%
  \BibitemOpen
  \bibfield  {author} {\bibinfo {author} {\bibfnamefont {A.}~\bibnamefont
  {Vaswani}}, \bibinfo {author} {\bibfnamefont {N.}~\bibnamefont {Shazeer}},
  \bibinfo {author} {\bibfnamefont {N.}~\bibnamefont {Parmar}}, \bibinfo
  {author} {\bibfnamefont {J.}~\bibnamefont {Uszkoreit}}, \bibinfo {author}
  {\bibfnamefont {L.}~\bibnamefont {Jones}}, \bibinfo {author} {\bibfnamefont
  {A.~N.}\ \bibnamefont {Gomez}}, \bibinfo {author} {\bibfnamefont
  {{\L}.}~\bibnamefont {Kaiser}},\ and\ \bibinfo {author} {\bibfnamefont
  {I.}~\bibnamefont {Polosukhin}},\ }\bibfield  {title} {\bibinfo {title}
  {Attention is all you need},\ }in\ \href
  {https://proceedings.neurips.cc/paper_files/paper/2017/hash/3f5ee243547dee91fbd053c1c4a845aa-Abstract.html}
  {\emph {\bibinfo {booktitle} {Advances in Neural Information Processing
  Systems}}},\ Vol.~\bibinfo {volume} {30}\ (\bibinfo  {publisher} {Curran
  Associates, Inc.},\ \bibinfo {address} {Red Hook, NY},\ \bibinfo {year}
  {2017})\ pp.\ \bibinfo {pages} {5998--6008}\BibitemShut {NoStop}%
\bibitem [{\citenamefont {Jiang}\ \emph {et~al.}()\citenamefont {Jiang} \emph
  {et~al.}}]{jiang2023}%
  \BibitemOpen
  \bibfield  {author} {\bibinfo {author} {\bibfnamefont {A.~Q.}\ \bibnamefont
  {Jiang}} \emph {et~al.},\ }\href@noop {} {\bibinfo {title} {{Mistral 7B}}},\
  \Eprint {https://arxiv.org/abs/2310.06825} {arXiv:2310.06825} \BibitemShut
  {NoStop}%
\bibitem [{\citenamefont {Araujo}\ \emph {et~al.}(2019)\citenamefont {Araujo},
  \citenamefont {Norris},\ and\ \citenamefont {Sim}}]{araujo2019}%
  \BibitemOpen
  \bibfield  {author} {\bibinfo {author} {\bibfnamefont {A.}~\bibnamefont
  {Araujo}}, \bibinfo {author} {\bibfnamefont {W.}~\bibnamefont {Norris}},\
  and\ \bibinfo {author} {\bibfnamefont {J.}~\bibnamefont {Sim}},\ }\bibfield
  {title} {\bibinfo {title} {{Computing receptive fields of convolutional
  neural networks}},\ }\href {https://doi.org/10.23915/distill.00021}
  {\bibfield  {journal} {\bibinfo  {journal} {Distill}\ }\textbf {\bibinfo
  {volume} {4}},\ \bibinfo {pages} {e21} (\bibinfo {year} {2019})}\BibitemShut
  {NoStop}%
\bibitem [{\citenamefont {Li}\ \emph {et~al.}(2025)\citenamefont {Li},
  \citenamefont {Zhang},\ and\ \citenamefont {Pan}}]{lizhangpan2026}%
  \BibitemOpen
  \bibfield  {author} {\bibinfo {author} {\bibfnamefont {S.-H.}\ \bibnamefont
  {Li}}, \bibinfo {author} {\bibfnamefont {Y.-W.}\ \bibnamefont {Zhang}},\ and\
  \bibinfo {author} {\bibfnamefont {D.}~\bibnamefont {Pan}},\ }\bibfield
  {title} {\bibinfo {title} {Deep generative modeling of the canonical ensemble
  with differentiable thermal properties},\ }\href
  {https://doi.org/10.1103/8wx7-kyx8} {\bibfield  {journal} {\bibinfo
  {journal} {Phys. Rev. Lett.}\ }\textbf {\bibinfo {volume} {135}},\ \bibinfo
  {pages} {027301} (\bibinfo {year} {2025})}\BibitemShut {NoStop}%
\bibitem [{\citenamefont {Jordan}\ \emph {et~al.}(1999)\citenamefont {Jordan},
  \citenamefont {Ghahramani}, \citenamefont {Jaakkola},\ and\ \citenamefont
  {Saul}}]{jordan1999}%
  \BibitemOpen
  \bibfield  {author} {\bibinfo {author} {\bibfnamefont {M.~I.}\ \bibnamefont
  {Jordan}}, \bibinfo {author} {\bibfnamefont {Z.}~\bibnamefont {Ghahramani}},
  \bibinfo {author} {\bibfnamefont {T.~S.}\ \bibnamefont {Jaakkola}},\ and\
  \bibinfo {author} {\bibfnamefont {L.~K.}\ \bibnamefont {Saul}},\ }\bibfield
  {title} {\bibinfo {title} {An introduction to variational methods for
  graphical models},\ }\href {https://doi.org/10.1023/A:1007665907178}
  {\bibfield  {journal} {\bibinfo  {journal} {Mach. Learn.}\ }\textbf {\bibinfo
  {volume} {37}},\ \bibinfo {pages} {183} (\bibinfo {year} {1999})}\BibitemShut
  {NoStop}%
\bibitem [{\citenamefont {Abbott}\ \emph {et~al.}(2023)\citenamefont {Abbott},
  \citenamefont {Albergo}, \citenamefont {Botev}, \citenamefont {Boyda},
  \citenamefont {Cranmer}, \citenamefont {Hackett}, \citenamefont {Matthews},
  \citenamefont {Racani{\`e}re}, \citenamefont {Razavi}, \citenamefont
  {Rezende}, \citenamefont {Romero-L{\'o}pez}, \citenamefont {Shanahan},\ and\
  \citenamefont {Urban}}]{abbott2023}%
  \BibitemOpen
  \bibfield  {author} {\bibinfo {author} {\bibfnamefont {R.}~\bibnamefont
  {Abbott}}, \bibinfo {author} {\bibfnamefont {M.~S.}\ \bibnamefont {Albergo}},
  \bibinfo {author} {\bibfnamefont {A.}~\bibnamefont {Botev}}, \bibinfo
  {author} {\bibfnamefont {D.}~\bibnamefont {Boyda}}, \bibinfo {author}
  {\bibfnamefont {K.}~\bibnamefont {Cranmer}}, \bibinfo {author} {\bibfnamefont
  {D.~C.}\ \bibnamefont {Hackett}}, \bibinfo {author} {\bibfnamefont {A.~G.
  D.~G.}\ \bibnamefont {Matthews}}, \bibinfo {author} {\bibfnamefont
  {S.}~\bibnamefont {Racani{\`e}re}}, \bibinfo {author} {\bibfnamefont
  {A.}~\bibnamefont {Razavi}}, \bibinfo {author} {\bibfnamefont {D.~J.}\
  \bibnamefont {Rezende}}, \bibinfo {author} {\bibfnamefont {F.}~\bibnamefont
  {Romero-L{\'o}pez}}, \bibinfo {author} {\bibfnamefont {P.~E.}\ \bibnamefont
  {Shanahan}},\ and\ \bibinfo {author} {\bibfnamefont {J.~M.}\ \bibnamefont
  {Urban}},\ }\bibfield  {title} {\bibinfo {title} {Aspects of scaling and
  scalability for flow-based sampling of lattice {QCD}},\ }\href
  {https://doi.org/10.1140/epja/s10050-023-01154-w} {\bibfield  {journal}
  {\bibinfo  {journal} {Eur. Phys. J. A}\ }\textbf {\bibinfo {volume} {59}},\
  \bibinfo {pages} {257} (\bibinfo {year} {2023})}\BibitemShut {NoStop}%
\bibitem [{\citenamefont {Elvira}\ \emph {et~al.}(2022)\citenamefont {Elvira},
  \citenamefont {Martino},\ and\ \citenamefont {Robert}}]{elvira2022}%
  \BibitemOpen
  \bibfield  {author} {\bibinfo {author} {\bibfnamefont {V.}~\bibnamefont
  {Elvira}}, \bibinfo {author} {\bibfnamefont {L.}~\bibnamefont {Martino}},\
  and\ \bibinfo {author} {\bibfnamefont {C.~P.}\ \bibnamefont {Robert}},\
  }\bibfield  {title} {\bibinfo {title} {Rethinking the effective sample
  size},\ }\href {https://doi.org/10.1111/insr.12500} {\bibfield  {journal}
  {\bibinfo  {journal} {Int. Stat. Rev.}\ }\textbf {\bibinfo {volume} {90}},\
  \bibinfo {pages} {525} (\bibinfo {year} {2022})}\BibitemShut {NoStop}%
\bibitem [{\citenamefont {Zheng}\ \emph {et~al.}(2023)\citenamefont {Zheng},
  \citenamefont {Ng}, \citenamefont {Fan},\ and\ \citenamefont
  {Zhang}}]{zheng2023}%
  \BibitemOpen
  \bibfield  {author} {\bibinfo {author} {\bibfnamefont {Y.}~\bibnamefont
  {Zheng}}, \bibinfo {author} {\bibfnamefont {I.}~\bibnamefont {Ng}}, \bibinfo
  {author} {\bibfnamefont {Y.}~\bibnamefont {Fan}},\ and\ \bibinfo {author}
  {\bibfnamefont {K.}~\bibnamefont {Zhang}},\ }\bibfield  {title} {\bibinfo
  {title} {Generalized precision matrix for scalable estimation of
  nonparametric {Markov} networks},\ }in\ \href
  {https://openreview.net/forum?id=qBvBycTqVJ} {\emph {\bibinfo {booktitle}
  {International Conference on Learning Representations (ICLR)}}}\ (\bibinfo
  {year} {2023})\BibitemShut {NoStop}%
\bibitem [{\citenamefont {Griffiths}(1967{\natexlab{a}})}]{griffiths1967a}%
  \BibitemOpen
  \bibfield  {author} {\bibinfo {author} {\bibfnamefont {R.~B.}\ \bibnamefont
  {Griffiths}},\ }\bibfield  {title} {\bibinfo {title} {Correlations in {Ising}
  ferromagnets. {I}},\ }\href {https://doi.org/10.1063/1.1705219} {\bibfield
  {journal} {\bibinfo  {journal} {J. Math. Phys.}\ }\textbf {\bibinfo {volume}
  {8}},\ \bibinfo {pages} {478} (\bibinfo {year}
  {1967}{\natexlab{a}})}\BibitemShut {NoStop}%
\bibitem [{\citenamefont {Griffiths}(1967{\natexlab{b}})}]{griffiths1967b}%
  \BibitemOpen
  \bibfield  {author} {\bibinfo {author} {\bibfnamefont {R.~B.}\ \bibnamefont
  {Griffiths}},\ }\bibfield  {title} {\bibinfo {title} {Correlations in {Ising}
  ferromagnets. {II}. {External} magnetic fields},\ }\href
  {https://doi.org/10.1063/1.1705220} {\bibfield  {journal} {\bibinfo
  {journal} {J. Math. Phys.}\ }\textbf {\bibinfo {volume} {8}},\ \bibinfo
  {pages} {484} (\bibinfo {year} {1967}{\natexlab{b}})}\BibitemShut {NoStop}%
\bibitem [{\citenamefont {Pelissetto}\ and\ \citenamefont
  {Vicari}(2002)}]{pelissetto2002}%
  \BibitemOpen
  \bibfield  {author} {\bibinfo {author} {\bibfnamefont {A.}~\bibnamefont
  {Pelissetto}}\ and\ \bibinfo {author} {\bibfnamefont {E.}~\bibnamefont
  {Vicari}},\ }\bibfield  {title} {\bibinfo {title} {Critical phenomena and
  renormalization-group theory},\ }\href
  {https://doi.org/10.1016/S0370-1573(02)00219-3} {\bibfield  {journal}
  {\bibinfo  {journal} {Phys. Rep.}\ }\textbf {\bibinfo {volume} {368}},\
  \bibinfo {pages} {549} (\bibinfo {year} {2002})}\BibitemShut {NoStop}%
\bibitem [{\citenamefont {Halasz}\ \emph {et~al.}(1998)\citenamefont {Halasz},
  \citenamefont {Jackson}, \citenamefont {Shrock}, \citenamefont {Stephanov},\
  and\ \citenamefont {Verbaarschot}}]{halasz1998}%
  \BibitemOpen
  \bibfield  {author} {\bibinfo {author} {\bibfnamefont {A.~M.}\ \bibnamefont
  {Halasz}}, \bibinfo {author} {\bibfnamefont {A.~D.}\ \bibnamefont {Jackson}},
  \bibinfo {author} {\bibfnamefont {R.~E.}\ \bibnamefont {Shrock}}, \bibinfo
  {author} {\bibfnamefont {M.~A.}\ \bibnamefont {Stephanov}},\ and\ \bibinfo
  {author} {\bibfnamefont {J.~J.~M.}\ \bibnamefont {Verbaarschot}},\ }\bibfield
   {title} {\bibinfo {title} {Phase diagram of {QCD}},\ }\href
  {https://doi.org/10.1103/PhysRevD.58.096007} {\bibfield  {journal} {\bibinfo
  {journal} {Phys. Rev. D}\ }\textbf {\bibinfo {volume} {58}},\ \bibinfo
  {pages} {096007} (\bibinfo {year} {1998})}\BibitemShut {NoStop}%
\bibitem [{\citenamefont {Stephanov}\ \emph {et~al.}(1998)\citenamefont
  {Stephanov}, \citenamefont {Rajagopal},\ and\ \citenamefont
  {Shuryak}}]{stephanov1998}%
  \BibitemOpen
  \bibfield  {author} {\bibinfo {author} {\bibfnamefont {M.~A.}\ \bibnamefont
  {Stephanov}}, \bibinfo {author} {\bibfnamefont {K.}~\bibnamefont
  {Rajagopal}},\ and\ \bibinfo {author} {\bibfnamefont {E.~V.}\ \bibnamefont
  {Shuryak}},\ }\bibfield  {title} {\bibinfo {title} {Signatures of the
  tricritical point in {QCD}},\ }\href
  {https://doi.org/10.1103/PhysRevLett.81.4816} {\bibfield  {journal} {\bibinfo
   {journal} {Phys. Rev. Lett.}\ }\textbf {\bibinfo {volume} {81}},\ \bibinfo
  {pages} {4816} (\bibinfo {year} {1998})}\BibitemShut {NoStop}%
\bibitem [{\citenamefont {Pan}\ \emph {et~al.}(2013)\citenamefont {Pan},
  \citenamefont {Chen}, \citenamefont {Chen},\ and\ \citenamefont
  {Wu}}]{Pan:2013mja}%
  \BibitemOpen
  \bibfield  {author} {\bibinfo {author} {\bibfnamefont {X.}~\bibnamefont
  {Pan}}, \bibinfo {author} {\bibfnamefont {L.}~\bibnamefont {Chen}}, \bibinfo
  {author} {\bibfnamefont {X.~S.}\ \bibnamefont {Chen}},\ and\ \bibinfo
  {author} {\bibfnamefont {Y.}~\bibnamefont {Wu}},\ }\bibfield  {title}
  {\bibinfo {title} {{Cumulants in the 3-dimensional Ising, O(2) and O(4) spin
  models}},\ }\href {https://doi.org/10.1088/1674-1137/37/12/124103} {\bibfield
   {journal} {\bibinfo  {journal} {Chin. Phys. C}\ }\textbf {\bibinfo {volume}
  {37}},\ \bibinfo {pages} {124103} (\bibinfo {year} {2013})}\BibitemShut
  {NoStop}%
\bibitem [{\citenamefont {Pan}\ \emph {et~al.}(2021)\citenamefont {Pan},
  \citenamefont {Xu},\ and\ \citenamefont {Wu}}]{Pan:2021svt}%
  \BibitemOpen
  \bibfield  {author} {\bibinfo {author} {\bibfnamefont {X.}~\bibnamefont
  {Pan}}, \bibinfo {author} {\bibfnamefont {M.}~\bibnamefont {Xu}},\ and\
  \bibinfo {author} {\bibfnamefont {Y.}~\bibnamefont {Wu}},\ }\bibfield
  {title} {\bibinfo {title} {{Cumulants and factorial cumulants in the
  three-dimensional Ising universality class}},\ }\href
  {https://doi.org/10.1142/S0218301321500361} {\bibfield  {journal} {\bibinfo
  {journal} {Int. J. Mod. Phys. E}\ }\textbf {\bibinfo {volume} {30}},\
  \bibinfo {pages} {2150036} (\bibinfo {year} {2021})}\BibitemShut {NoStop}%
\bibitem [{\citenamefont {Li}\ \emph {et~al.}(2023)\citenamefont {Li},
  \citenamefont {Guo}, \citenamefont {Zhou}, \citenamefont {Liu}, \citenamefont
  {Zhao}, \citenamefont {Long}, \citenamefont {Wu},\ and\ \citenamefont
  {Li}}]{Li:2021yet}%
  \BibitemOpen
  \bibfield  {author} {\bibinfo {author} {\bibfnamefont {X.}~\bibnamefont
  {Li}}, \bibinfo {author} {\bibfnamefont {R.}~\bibnamefont {Guo}}, \bibinfo
  {author} {\bibfnamefont {Y.}~\bibnamefont {Zhou}}, \bibinfo {author}
  {\bibfnamefont {K.}~\bibnamefont {Liu}}, \bibinfo {author} {\bibfnamefont
  {J.}~\bibnamefont {Zhao}}, \bibinfo {author} {\bibfnamefont {F.}~\bibnamefont
  {Long}}, \bibinfo {author} {\bibfnamefont {Y.}~\bibnamefont {Wu}},\ and\
  \bibinfo {author} {\bibfnamefont {Z.}~\bibnamefont {Li}},\ }\bibfield
  {title} {\bibinfo {title} {{Machine learning phase transitions of the
  three-dimensional Ising universality class}},\ }\href
  {https://doi.org/10.1088/1674-1137/aca5f5} {\bibfield  {journal} {\bibinfo
  {journal} {Chin. Phys. C}\ }\textbf {\bibinfo {volume} {47}},\ \bibinfo
  {pages} {034101} (\bibinfo {year} {2023})}\BibitemShut {NoStop}%
\bibitem [{\citenamefont {Ferrenberg}\ \emph {et~al.}(2018)\citenamefont
  {Ferrenberg}, \citenamefont {Xu},\ and\ \citenamefont
  {Landau}}]{ferrenberg2018}%
  \BibitemOpen
  \bibfield  {author} {\bibinfo {author} {\bibfnamefont {A.~M.}\ \bibnamefont
  {Ferrenberg}}, \bibinfo {author} {\bibfnamefont {J.}~\bibnamefont {Xu}},\
  and\ \bibinfo {author} {\bibfnamefont {D.~P.}\ \bibnamefont {Landau}},\
  }\bibfield  {title} {\bibinfo {title} {Pushing the limits of {Monte} {Carlo}
  simulations for the three-dimensional {Ising} model},\ }\href
  {https://doi.org/10.1103/PhysRevE.97.043301} {\bibfield  {journal} {\bibinfo
  {journal} {Phys. Rev. E}\ }\textbf {\bibinfo {volume} {97}},\ \bibinfo
  {pages} {043301} (\bibinfo {year} {2018})}\BibitemShut {NoStop}%
\bibitem [{\citenamefont {Hasenbusch}(2010)}]{hasenbusch2010}%
  \BibitemOpen
  \bibfield  {author} {\bibinfo {author} {\bibfnamefont {M.}~\bibnamefont
  {Hasenbusch}},\ }\bibfield  {title} {\bibinfo {title} {Finite size scaling
  study of lattice models in the three-dimensional {Ising} universality
  class},\ }\href {https://doi.org/10.1103/PhysRevB.82.174433} {\bibfield
  {journal} {\bibinfo  {journal} {Phys. Rev. B}\ }\textbf {\bibinfo {volume}
  {82}},\ \bibinfo {pages} {174433} (\bibinfo {year} {2010})}\BibitemShut
  {NoStop}%
\bibitem [{\citenamefont {Kos}\ \emph {et~al.}(2016)\citenamefont {Kos},
  \citenamefont {Poland}, \citenamefont {Simmons-Duffin},\ and\ \citenamefont
  {Vichi}}]{kos2016}%
  \BibitemOpen
  \bibfield  {author} {\bibinfo {author} {\bibfnamefont {F.}~\bibnamefont
  {Kos}}, \bibinfo {author} {\bibfnamefont {D.}~\bibnamefont {Poland}},
  \bibinfo {author} {\bibfnamefont {D.}~\bibnamefont {Simmons-Duffin}},\ and\
  \bibinfo {author} {\bibfnamefont {A.}~\bibnamefont {Vichi}},\ }\bibfield
  {title} {\bibinfo {title} {Precision islands in the {Ising} and {$O(N)$}
  models},\ }\href {https://doi.org/10.1007/JHEP08(2016)036} {\bibfield
  {journal} {\bibinfo  {journal} {J. High Energy Phys.}\ }\textbf {\bibinfo
  {volume} {2016}}\bibinfo  {number} { (08)},\ \bibinfo {pages}
  {036}}\BibitemShut {NoStop}%
\bibitem [{\citenamefont {Yang}\ \emph {et~al.}()\citenamefont {Yang},
  \citenamefont {Soleimanifar}, \citenamefont {Bergamaschi},\ and\
  \citenamefont {Preskill}}]{yang2024nqs}%
  \BibitemOpen
\bibfield  {number} {  }\bibfield  {author} {\bibinfo {author} {\bibfnamefont
  {T.-H.}\ \bibnamefont {Yang}}, \bibinfo {author} {\bibfnamefont
  {M.}~\bibnamefont {Soleimanifar}}, \bibinfo {author} {\bibfnamefont
  {T.}~\bibnamefont {Bergamaschi}},\ and\ \bibinfo {author} {\bibfnamefont
  {J.}~\bibnamefont {Preskill}},\ }\href@noop {} {\bibinfo {title} {When can
  classical neural networks represent quantum states?}},\ \Eprint
  {https://arxiv.org/abs/2410.23152} {arXiv:2410.23152} \BibitemShut {NoStop}%
\bibitem [{\citenamefont {Castelnovo}\ \emph {et~al.}(2005)\citenamefont
  {Castelnovo}, \citenamefont {Chamon}, \citenamefont {Mudry},\ and\
  \citenamefont {Pujol}}]{castelnovo2005rk}%
  \BibitemOpen
  \bibfield  {author} {\bibinfo {author} {\bibfnamefont {C.}~\bibnamefont
  {Castelnovo}}, \bibinfo {author} {\bibfnamefont {C.}~\bibnamefont {Chamon}},
  \bibinfo {author} {\bibfnamefont {C.}~\bibnamefont {Mudry}},\ and\ \bibinfo
  {author} {\bibfnamefont {P.}~\bibnamefont {Pujol}},\ }\bibfield  {title}
  {\bibinfo {title} {From quantum mechanics to classical statistical physics:
  Generalized {Rokhsar-Kivelson} {Hamiltonians} and the ``{Stochastic Matrix
  Form}'' decomposition},\ }\href {https://doi.org/10.1016/j.aop.2005.01.006}
  {\bibfield  {journal} {\bibinfo  {journal} {Ann. Phys. (N.Y.)}\ }\textbf
  {\bibinfo {volume} {318}},\ \bibinfo {pages} {316} (\bibinfo {year}
  {2005})}\BibitemShut {NoStop}%
\bibitem [{\citenamefont {Verstraete}\ \emph {et~al.}(2006)\citenamefont
  {Verstraete}, \citenamefont {Wolf}, \citenamefont {Perez-Garcia},\ and\
  \citenamefont {Cirac}}]{verstraete2006peps}%
  \BibitemOpen
  \bibfield  {author} {\bibinfo {author} {\bibfnamefont {F.}~\bibnamefont
  {Verstraete}}, \bibinfo {author} {\bibfnamefont {M.~M.}\ \bibnamefont
  {Wolf}}, \bibinfo {author} {\bibfnamefont {D.}~\bibnamefont {Perez-Garcia}},\
  and\ \bibinfo {author} {\bibfnamefont {J.~I.}\ \bibnamefont {Cirac}},\
  }\bibfield  {title} {\bibinfo {title} {Criticality, the area law, and the
  computational power of projected entangled pair states},\ }\href
  {https://doi.org/10.1103/PhysRevLett.96.220601} {\bibfield  {journal}
  {\bibinfo  {journal} {Phys. Rev. Lett.}\ }\textbf {\bibinfo {volume} {96}},\
  \bibinfo {pages} {220601} (\bibinfo {year} {2006})}\BibitemShut {NoStop}%
\bibitem [{\citenamefont {Bryutkin}\ and\ \citenamefont
  {Marzouk}()}]{bryutkin2025}%
  \BibitemOpen
  \bibfield  {author} {\bibinfo {author} {\bibfnamefont {A.}~\bibnamefont
  {Bryutkin}}\ and\ \bibinfo {author} {\bibfnamefont {Y.}~\bibnamefont
  {Marzouk}},\ }\href@noop {} {\bibinfo {title} {Neural triangular transport
  maps: A new approach towards sampling in lattice {QCD}}},\ \Eprint
  {https://arxiv.org/abs/2510.13112} {arXiv:2510.13112} \BibitemShut {NoStop}%
\bibitem [{\citenamefont {Spantini}\ \emph {et~al.}(2018)\citenamefont
  {Spantini}, \citenamefont {Bigoni},\ and\ \citenamefont
  {Marzouk}}]{spantini2018}%
  \BibitemOpen
  \bibfield  {author} {\bibinfo {author} {\bibfnamefont {A.}~\bibnamefont
  {Spantini}}, \bibinfo {author} {\bibfnamefont {D.}~\bibnamefont {Bigoni}},\
  and\ \bibinfo {author} {\bibfnamefont {Y.}~\bibnamefont {Marzouk}},\
  }\bibfield  {title} {\bibinfo {title} {Inference via low-dimensional
  couplings},\ }\href {https://jmlr.org/papers/v19/17-747.html} {\bibfield
  {journal} {\bibinfo  {journal} {J. Mach. Learn. Res.}\ }\textbf {\bibinfo
  {volume} {19}},\ \bibinfo {pages} {1} (\bibinfo {year} {2018})}\BibitemShut
  {NoStop}%
\bibitem [{\citenamefont {Baptista}\ \emph {et~al.}(2024)\citenamefont
  {Baptista}, \citenamefont {Morrison}, \citenamefont {Zahm},\ and\
  \citenamefont {Marzouk}}]{baptista2024}%
  \BibitemOpen
  \bibfield  {author} {\bibinfo {author} {\bibfnamefont {R.}~\bibnamefont
  {Baptista}}, \bibinfo {author} {\bibfnamefont {R.}~\bibnamefont {Morrison}},
  \bibinfo {author} {\bibfnamefont {O.}~\bibnamefont {Zahm}},\ and\ \bibinfo
  {author} {\bibfnamefont {Y.}~\bibnamefont {Marzouk}},\ }\bibfield  {title}
  {\bibinfo {title} {Learning non-{Gaussian} graphical models via {Hessian}
  scores and triangular transport},\ }\href
  {https://jmlr.org/papers/v25/21-0022.html} {\bibfield  {journal} {\bibinfo
  {journal} {J. Mach. Learn. Res.}\ }\textbf {\bibinfo {volume} {25}},\
  \bibinfo {pages} {1} (\bibinfo {year} {2024})}\BibitemShut {NoStop}%
\bibitem [{sup()}]{supplement}%
  \BibitemOpen
  \href@noop {} {}\bibinfo {note} {See Supplemental Material for the proof of
  Proposition D1, a direct proof of the lower bound, and the Lean 4
  formalization.}\BibitemShut {Stop}%
\bibitem [{\citenamefont {Harper}(1966)}]{harper1966}%
  \BibitemOpen
  \bibfield  {author} {\bibinfo {author} {\bibfnamefont {L.~H.}\ \bibnamefont
  {Harper}},\ }\bibfield  {title} {\bibinfo {title} {Optimal numberings and
  isoperimetric problems on graphs},\ }\href
  {https://doi.org/10.1016/S0021-9800(66)80059-5} {\bibfield  {journal}
  {\bibinfo  {journal} {J. Comb. Theory}\ }\textbf {\bibinfo {volume} {1}},\
  \bibinfo {pages} {385} (\bibinfo {year} {1966})}\BibitemShut {NoStop}%
\bibitem [{\citenamefont {Paterson}\ \emph {et~al.}(1993)\citenamefont
  {Paterson}, \citenamefont {Schr{\"o}der}, \citenamefont {S{\'y}kora},\ and\
  \citenamefont {Vr{\v{t}}o}}]{paterson1993}%
  \BibitemOpen
  \bibfield  {author} {\bibinfo {author} {\bibfnamefont {M.~S.}\ \bibnamefont
  {Paterson}}, \bibinfo {author} {\bibfnamefont {H.}~\bibnamefont
  {Schr{\"o}der}}, \bibinfo {author} {\bibfnamefont {O.}~\bibnamefont
  {S{\'y}kora}},\ and\ \bibinfo {author} {\bibfnamefont {I.}~\bibnamefont
  {Vr{\v{t}}o}},\ }\bibfield  {title} {\bibinfo {title} {A short proof of the
  dilation of a toroidal mesh in a path},\ }\href
  {https://doi.org/10.1016/0020-0190(93)90145-Y} {\bibfield  {journal}
  {\bibinfo  {journal} {Inf. Process. Lett.}\ }\textbf {\bibinfo {volume}
  {48}},\ \bibinfo {pages} {197} (\bibinfo {year} {1993})}\BibitemShut
  {NoStop}%
\bibitem [{\citenamefont {Henry}\ \emph {et~al.}(2020)\citenamefont {Henry},
  \citenamefont {Dachapally}, \citenamefont {Pawar},\ and\ \citenamefont
  {Chen}}]{henry2020}%
  \BibitemOpen
  \bibfield  {author} {\bibinfo {author} {\bibfnamefont {A.}~\bibnamefont
  {Henry}}, \bibinfo {author} {\bibfnamefont {P.~R.}\ \bibnamefont
  {Dachapally}}, \bibinfo {author} {\bibfnamefont {S.~S.}\ \bibnamefont
  {Pawar}},\ and\ \bibinfo {author} {\bibfnamefont {Y.}~\bibnamefont {Chen}},\
  }\bibfield  {title} {\bibinfo {title} {Query-key normalization for
  transformers},\ }in\ \href
  {https://doi.org/10.18653/v1/2020.findings-emnlp.379} {\emph {\bibinfo
  {booktitle} {Findings of the Association for Computational Linguistics:
  {EMNLP} 2020}}}\ (\bibinfo  {publisher} {Association for Computational
  Linguistics},\ \bibinfo {address} {Stroudsburg, PA},\ \bibinfo {year}
  {2020})\ pp.\ \bibinfo {pages} {4246--4253}\BibitemShut {NoStop}%
\bibitem [{\citenamefont {Peebles}\ and\ \citenamefont
  {Xie}(2023)}]{Peebles_2023_ICCV}%
  \BibitemOpen
  \bibfield  {author} {\bibinfo {author} {\bibfnamefont {W.}~\bibnamefont
  {Peebles}}\ and\ \bibinfo {author} {\bibfnamefont {S.}~\bibnamefont {Xie}},\
  }\bibfield  {title} {\bibinfo {title} {Scalable diffusion models with
  transformers},\ }in\ \href {https://doi.org/10.1109/ICCV51070.2023.00387}
  {\emph {\bibinfo {booktitle} {Proceedings of the IEEE/CVF International
  Conference on Computer Vision (ICCV)}}}\ (\bibinfo  {publisher} {IEEE},\
  \bibinfo {address} {Piscataway, NJ},\ \bibinfo {year} {2023})\ pp.\ \bibinfo
  {pages} {4172--4182}\BibitemShut {NoStop}%
\bibitem [{\citenamefont {Williams}(1992)}]{williams1992}%
  \BibitemOpen
  \bibfield  {author} {\bibinfo {author} {\bibfnamefont {R.~J.}\ \bibnamefont
  {Williams}},\ }\bibfield  {title} {\bibinfo {title} {Simple statistical
  gradient-following algorithms for connectionist reinforcement learning},\
  }\href {https://doi.org/10.1007/BF00992696} {\bibfield  {journal} {\bibinfo
  {journal} {Mach. Learn.}\ }\textbf {\bibinfo {volume} {8}},\ \bibinfo {pages}
  {229} (\bibinfo {year} {1992})}\BibitemShut {NoStop}%
\bibitem [{\citenamefont {Frans}\ \emph {et~al.}(2025)\citenamefont {Frans},
  \citenamefont {Levine},\ and\ \citenamefont {Abbeel}}]{frans2025splus}%
  \BibitemOpen
  \bibfield  {author} {\bibinfo {author} {\bibfnamefont {K.}~\bibnamefont
  {Frans}}, \bibinfo {author} {\bibfnamefont {S.}~\bibnamefont {Levine}},\ and\
  \bibinfo {author} {\bibfnamefont {P.}~\bibnamefont {Abbeel}},\ }\bibfield
  {title} {\bibinfo {title} {A stable whitening optimizer for efficient neural
  network training},\ }in\ \href {https://doi.org/10.52202/085713-5790} {\emph
  {\bibinfo {booktitle} {Advances in Neural Information Processing Systems}}},\
  Vol.~\bibinfo {volume} {38}\ (\bibinfo  {publisher} {Neural Information
  Processing Systems Foundation},\ \bibinfo {address} {San Diego, CA},\
  \bibinfo {year} {2025})\ pp.\ \bibinfo {pages} {192840--192864}\BibitemShut
  {NoStop}%
\bibitem [{\citenamefont {Kim}()}]{kim2024hyperboliclr}%
  \BibitemOpen
  \bibfield  {author} {\bibinfo {author} {\bibfnamefont {T.-G.}\ \bibnamefont
  {Kim}},\ }\href@noop {} {\bibinfo {title} {{HyperbolicLR}: Epoch insensitive
  learning rate scheduler}},\ \Eprint {https://arxiv.org/abs/2407.15200}
  {arXiv:2407.15200} \BibitemShut {NoStop}%
\bibitem [{\citenamefont {{Alvarez Ba{\~n}os}}\ \emph
  {et~al.}(2010)\citenamefont {{Alvarez Ba{\~n}os}} \emph
  {et~al.}}]{Alvarez_Ba_os_2010}%
  \BibitemOpen
  \bibfield  {author} {\bibinfo {author} {\bibfnamefont {R.}~\bibnamefont
  {{Alvarez Ba{\~n}os}}} \emph {et~al.},\ }\bibfield  {title} {\bibinfo {title}
  {Critical behavior of three-dimensional disordered {Potts} models with many
  states},\ }\href {https://doi.org/10.1088/1742-5468/2010/05/P05002}
  {\bibfield  {journal} {\bibinfo  {journal} {J. Stat. Mech.: Theory Exp.}\
  }\textbf {\bibinfo {volume} {2010}}\bibinfo  {number} { (05)},\ \bibinfo
  {pages} {P05002}}\BibitemShut {NoStop}%
\bibitem [{\citenamefont {Lapilli}\ \emph {et~al.}(2006)\citenamefont
  {Lapilli}, \citenamefont {Pfeifer},\ and\ \citenamefont
  {Wexler}}]{Lapilli_2006}%
  \BibitemOpen
\bibfield  {number} {  }\bibfield  {author} {\bibinfo {author} {\bibfnamefont
  {C.~M.}\ \bibnamefont {Lapilli}}, \bibinfo {author} {\bibfnamefont
  {P.}~\bibnamefont {Pfeifer}},\ and\ \bibinfo {author} {\bibfnamefont
  {C.}~\bibnamefont {Wexler}},\ }\bibfield  {title} {\bibinfo {title}
  {Universality away from critical points in two-dimensional phase
  transitions},\ }\href {https://doi.org/10.1103/PhysRevLett.96.140603}
  {\bibfield  {journal} {\bibinfo  {journal} {Phys. Rev. Lett.}\ }\textbf
  {\bibinfo {volume} {96}},\ \bibinfo {pages} {140603} (\bibinfo {year}
  {2006})}\BibitemShut {NoStop}%
\bibitem [{\citenamefont {Sandvik}(2010)}]{Sandvik_2010}%
  \BibitemOpen
  \bibfield  {author} {\bibinfo {author} {\bibfnamefont {A.~W.}\ \bibnamefont
  {Sandvik}},\ }\bibfield  {title} {\bibinfo {title} {Computational studies of
  quantum spin systems},\ }\href {https://doi.org/10.1063/1.3518900} {\bibfield
   {journal} {\bibinfo  {journal} {AIP Conf. Proc.}\ }\textbf {\bibinfo
  {volume} {1297}},\ \bibinfo {pages} {135} (\bibinfo {year}
  {2010})}\BibitemShut {NoStop}%
\bibitem [{\citenamefont {Barber}\ and\ \citenamefont {van~de
  Laar}(1999)}]{barber1999}%
  \BibitemOpen
  \bibfield  {author} {\bibinfo {author} {\bibfnamefont {D.}~\bibnamefont
  {Barber}}\ and\ \bibinfo {author} {\bibfnamefont {P.}~\bibnamefont {van~de
  Laar}},\ }\bibfield  {title} {\bibinfo {title} {Variational cumulant
  expansions for intractable distributions},\ }\href
  {https://doi.org/10.1613/jair.567} {\bibfield  {journal} {\bibinfo  {journal}
  {J. Artif. Intell. Res.}\ }\textbf {\bibinfo {volume} {10}},\ \bibinfo
  {pages} {435} (\bibinfo {year} {1999})}\BibitemShut {NoStop}%
\bibitem [{\citenamefont {Krantz}\ and\ \citenamefont
  {Parks}(2003)}]{krantz2003}%
  \BibitemOpen
  \bibfield  {author} {\bibinfo {author} {\bibfnamefont {S.~G.}\ \bibnamefont
  {Krantz}}\ and\ \bibinfo {author} {\bibfnamefont {H.~R.}\ \bibnamefont
  {Parks}},\ }\href {https://doi.org/10.1007/978-1-4612-0059-8_6} {\emph
  {\bibinfo {title} {The Implicit Function Theorem: History, Theory, and
  Applications}}}\ (\bibinfo  {publisher} {Birkh{\"a}user},\ \bibinfo {address}
  {Boston},\ \bibinfo {year} {2003})\ Chap.~\bibinfo {chapter} {6}, pp.\
  \bibinfo {pages} {117--144}\BibitemShut {NoStop}%
\end{thebibliography}%


\begin{thebibliography}{1}%
\makeatletter
\providecommand \@ifxundefined [1]{%
 \@ifx{#1\undefined}
}%
\providecommand \@ifnum [1]{%
 \ifnum #1\expandafter \@firstoftwo
 \else \expandafter \@secondoftwo
 \fi
}%
\providecommand \@ifx [1]{%
 \ifx #1\expandafter \@firstoftwo
 \else \expandafter \@secondoftwo
 \fi
}%
\providecommand \natexlab [1]{#1}%
\providecommand \enquote  [1]{``#1''}%
\providecommand \bibnamefont  [1]{#1}%
\providecommand \bibfnamefont [1]{#1}%
\providecommand \citenamefont [1]{#1}%
\providecommand \href@noop [0]{\@secondoftwo}%
\providecommand \href [0]{\begingroup \@sanitize@url \@href}%
\providecommand \@href[1]{\@@startlink{#1}\@@href}%
\providecommand \@@href[1]{\endgroup#1\@@endlink}%
\providecommand \@sanitize@url [0]{\catcode `\\12\catcode `\$12\catcode
  `\&12\catcode `\#12\catcode `\^12\catcode `\_12\catcode `\%12\relax}%
\providecommand \@@startlink[1]{}%
\providecommand \@@endlink[0]{}%
\providecommand \url  [0]{\begingroup\@sanitize@url \@url }%
\providecommand \@url [1]{\endgroup\@href {#1}{\urlprefix }}%
\providecommand \urlprefix  [0]{URL }%
\providecommand \Eprint [0]{\href }%
\providecommand \doibase [0]{https://doi.org/}%
\providecommand \selectlanguage [0]{\@gobble}%
\providecommand \bibinfo  [0]{\@secondoftwo}%
\providecommand \bibfield  [0]{\@secondoftwo}%
\providecommand \translation [1]{[#1]}%
\providecommand \BibitemOpen [0]{}%
\providecommand \bibitemStop [0]{}%
\providecommand \bibitemNoStop [0]{.\EOS\space}%
\providecommand \EOS [0]{\spacefactor3000\relax}%
\providecommand \BibitemShut  [1]{\csname bibitem#1\endcsname}%
\let\auto@bib@innerbib\@empty
\bibitem [{\citenamefont {Paterson}\ \emph {et~al.}(1991)\citenamefont
  {Paterson}, \citenamefont {Schr{\"o}der}, \citenamefont {S{\'y}kora},\ and\
  \citenamefont {Vr{\v{t}}o}}]{paterson1991}%
  \BibitemOpen
  \bibfield  {author} {\bibinfo {author} {\bibfnamefont {M.~S.}\ \bibnamefont
  {Paterson}}, \bibinfo {author} {\bibfnamefont {H.}~\bibnamefont
  {Schr{\"o}der}}, \bibinfo {author} {\bibfnamefont {O.}~\bibnamefont
  {S{\'y}kora}},\ and\ \bibinfo {author} {\bibfnamefont {I.}~\bibnamefont
  {Vr{\v{t}}o}},\ }\href
  {https://pure.mpg.de/rest/items/item_1834971_4/component/file_2035141/content}
  {\emph {\bibinfo {title} {Optimal embedding of a toroidal mesh in a path}}},\
  \bibinfo {type} {Technical Report}\ \bibinfo {number} {MPI-I-91-126}\
  (\bibinfo  {institution} {Max-Planck-Institut f{\"u}r Informatik},\ \bibinfo
  {address} {Saarbr{\"u}cken},\ \bibinfo {year} {1991})\BibitemShut {NoStop}%
\end{thebibliography}%

\end{document}

\title{Supplemental Material for: Geometric Memory Thresholds and Hidden Bias in Learning Equilibrium States}

\author{Tae-Geun~Kim-Morgen}
\affiliation{Key Laboratory of Nuclear Physics and Ion-beam Application (MOE),
Institute of Modern Physics, Fudan University, Shanghai 200433, China}
\affiliation{Shanghai Research Center for Theoretical Nuclear Physics,
NSFC and Fudan University, Shanghai 200438, China}
\affiliation{RIKEN Center for Interdisciplinary Theoretical and Mathematical Sciences (iTHEMS),
Wako, Saitama 351-0198, Japan}

\author{Lingxiao~Wang}
\affiliation{RIKEN Center for Interdisciplinary Theoretical and Mathematical Sciences (iTHEMS),
Wako, Saitama 351-0198, Japan}
\affiliation{Institute for Physics of Intelligence, Graduate School of Science,
The University of Tokyo, Bunkyo-ku, Tokyo 113-0033, Japan}

\author{Guo-Liang~Ma}
\affiliation{Key Laboratory of Nuclear Physics and Ion-beam Application (MOE),
Institute of Modern Physics, Fudan University, Shanghai 200433, China}
\affiliation{Shanghai Research Center for Theoretical Nuclear Physics,
NSFC and Fudan University, Shanghai 200438, China}

\maketitle

\section{Proof of Proposition D1}

For every $L\ge3$, the folded-shell order on the periodic $L\times L$ lattice gives $R(\pi_{\mathrm{fs}})=2L-1$. Following Appendix D.4, we first express the span as a shell size plus an offset. The row shift in Fig.~12 of the main text lets us bound this offset for all four bond directions. We then combine the bounds, check the periodic seams, and exhibit a bond of span $2L-1$.

\begin{figure}[t]
\centering
\includegraphics[width=\columnwidth]{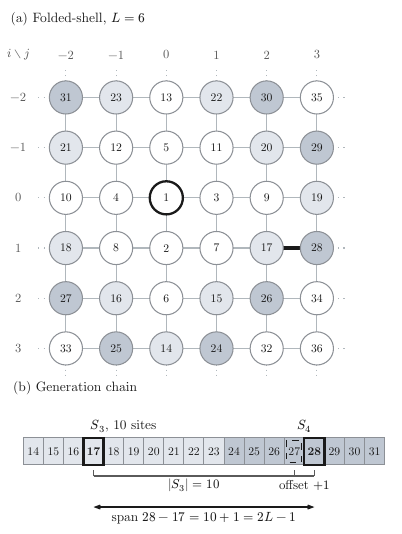}
\caption{Folded-shell order on the $L=6$ periodic lattice in minimum-image coordinates ($h=3$, each component $-2,\dots,3$). The row index $i$ increases downward and the column index $j$ to the right. (a) Rank $\pi_{\mathrm{fs}}$ of every site. The base site is outlined, and the light and dark fills mark the shells $S_3$ and $S_4$. The thick bond joins ranks 17 and 28. (b) The same ranks along the generation chain. The site of rank 17 is the fourth site of $S_3$, and the dashed cell (rank 27) is the fourth site of $S_4$, $\lvert S_3\rvert=10$ steps later. The site of rank 28 is one place further, so the span is $10+1=11=2L-1$.}
\label{fig:s-row-shift}
\end{figure}

\subsection{Setup}

We place the base site at the origin and represent each site by its displacement $(i,j)$ measured from the nearest periodic image of the base site (minimum-image convention). With the half-width
\begin{equation}
h=\lfloor L/2\rfloor,
\end{equation}
each component is one of the $L$ integers $h-L+1,\dots,h$. For odd $L$ the range is symmetric, $-h,\dots,h$; for even $L$ the antipodal displacement of each component is taken as $+h$, so the range is $-h+1,\dots,h$. For $L=6$ it is $-2,\dots,3$. The lattice distance to the base site is $d=|i|+|j|$.

The folded-shell order $\pi_{\mathrm{fs}}$ lists the sites in ascending lexicographic order of
\begin{equation}
(|i|+|j|,\,-i,\,-j)
\label{eq:s-order}
\end{equation}
and numbers them $1,\dots,L^2$. It visits the shells $S_d=\{(i,j):|i|+|j|=d\}$ in increasing $d$; within a shell it visits rows of larger $i$ first and, within a row, the site of larger $j$ first. For $L=6$ the shell sizes $|S_0|,\dots,|S_6|$ are $1,4,8,10,8,4,1$. The place $n(z)$ of a site $z\in S_d$ is the number of sites of $S_d$ visited before it, so the first site of a shell has place 0. The quantity to be computed is, on the full set $\mathcal B$ of nearest-neighbor bonds,
\begin{equation}
R(\pi_{\mathrm{fs}})=\max_{\{u,v\}\in\mathcal B}\lvert\pi_{\mathrm{fs}}(u)-\pi_{\mathrm{fs}}(v)\rvert.
\end{equation}

There are two kinds of bonds. An ordinary bond joins two neighboring sites within the coordinate range and changes $d$ by exactly one. A seam bond joins the two end values $h-L+1$ and $h$ of one component through the periodic boundary; seam bonds are treated in Sec.~\ref{sec:s-seam}.

\subsection{Step 1: span as shell size plus offset}

Consider an ordinary bond joining $u\in S_d$ and $v\in S_{d+1}$. Between the two endpoints lie the $|S_d|-n(u)-1$ sites of $S_d$ after $u$ and the $n(v)+1$ sites of $S_{d+1}$ up to and including $v$, so
\begin{equation}
\pi_{\mathrm{fs}}(v)-\pi_{\mathrm{fs}}(u)=|S_d|+\lambda,\qquad \lambda=n(v)-n(u)
\label{eq:s-decomposition}
\end{equation}
[Eq.~(D3) of the main text]. We call $\lambda$ the offset. In Fig.~\ref{fig:s-row-shift}, $u=(1,2)$ has rank 17 and place 3 in $S_3$, and $v=(1,3)$ has rank 28 and place 4 in $S_4$, so $\lambda=1$ and the span is $10+1=11=2L-1$.

\subsection{Step 2: sites per row and the row shift}

In a row $s$ of the coordinate range, the sites of $S_d$ are $(s,\pm(d-|s|))$. The site with $j=d-|s|\ge0$ exists when $0\le d-|s|\le h$, and the site with $j=-(d-|s|)<0$ exists when $1\le d-|s|\le L-1-h$. We write $m_d(s)\in\{0,1,2\}$ for the number of these sites, the occupancy of row $s$. It depends on $s$ only through $d-|s|$. The range of negative $j$ is never longer than that of positive $j$, so a site with $j<0$ always has its partner $(s,-j)$, which by Eq.~\eqref{eq:s-order} is visited immediately before it. The place of a site is therefore the number of sites in the rows visited before it, plus one if it is the second site of its row:
\begin{equation}
n(i,j)=\sum_{s=i+1}^{h}m_d(s)+\begin{cases}0, & j\ge0,\\ 1, & j<0.\end{cases}
\label{eq:s-rank}
\end{equation}
Because $m_d(s)$ depends only on $d-|s|$, growing the diamond by one step moves each row one row away from row 0 (Fig.~12 of the main text):
\begin{equation}
\begin{aligned}
m_{d+1}(s)&=m_d(s-1)\quad(1\le s\le h),\\
m_{d+1}(s)&=m_d(s+1)\quad(h-L+1\le s\le-1).
\end{aligned}
\label{eq:sp-row-shift}
\end{equation}
Three things change the place of a site from one shell to the next. Row $h$ of $S_d$ has no row to move to. Row 0 of $S_d$ moves to both rows $\pm1$ of $S_{d+1}$. Row 0 of $S_{d+1}$ is new. For $L=6$, the occupancies of rows $i=-2,\dots,3$ are $(2,2,1,2,2,1)$ in $S_3$ and $(2,1,0,1,2,2)$ in $S_4$.

\subsection{Step 3: offsets of the four bond directions}

In Fig.~\ref{fig:s-row-shift}, consider the bond from $(1,2)$ to $(2,2)$. Both sites come first in their rows. In $S_3$, rows 3 and 2 contribute $1+2$ sites before the first endpoint. In $S_4$, row 3 alone contributes 2 before the second. The two contributions of 2 cancel, leaving $\lambda=-1$. The table compares direct counts with the row counts derived below for all four directions. Here row 0 of $S_4$ is empty.
\begin{center}
\begin{tabular}{@{}cccc@{}}
$u\to v$ & ranks & $n(v)-n(u)$ & by rows \\ \hline
$(1,2)\to(2,2)$ & $17\to26$ & $2-3=-1$ & $-1$ \\
$(1,2)\to(1,3)$ & $17\to28$ & $4-3=1$ & $2-1$ \\
$(-1,2)\to(-2,2)$ & $20\to30$ & $6-6=0$ & $1+0-1$ \\
$(-1,2)\to(-1,3)$ & $20\to29$ & $5-6=-1$ & $1+0-1-1$
\end{tabular}
\end{center}

In general, for $u=(i,j)\in S_d$, the neighbor $v\in S_{d+1}$ has $|i|$ or $|j|$ larger by one. Take first $i\ge0$ and $v=(i+1,j)$. By Eqs.~\eqref{eq:s-rank} and \eqref{eq:sp-row-shift}, the rows of $S_{d+1}$ visited before $v$ are the images of rows $i+1,\dots,h-1$ of $S_d$, so
\begin{equation}
n(v)=\sum_{s=i+1}^{h-1}m_d(s)+\begin{cases}0, & j\ge0\\ 1, & j<0\end{cases}\ =\ n(u)-m_d(h),
\end{equation}
and $\lambda=-m_d(h)$: the place drops by the number of sites in row $h$, which has no row to move to. Counting the other three directions in the same way gives
\begin{equation}
\begin{array}{l|l}
v & \lambda\\ \hline
(i+1,j),\ i\ge0 & -m_d(h)\\
(i,j'),\ i\ge0 & m_d(i)-m_d(h)+c\\
(i-1,j),\ i\le0 & m_d(0)+m_{d+1}(0)-m_d(h)\\
(i,j'),\ i<0 & m_d(0)+m_{d+1}(0)-m_d(h)\\ & \quad{}-m_d(i+1)+c
\end{array}
\label{eq:sp-offsets}
\end{equation}
Here $|j'|=|j|+1$, and $c=1$ when $u$ lies on the axis $j=0$ and $v=(i,-1)$, and $c=0$ otherwise. In words:
\begin{itemize}
\item Outward in the same column, $i\ge0$: only the lost row $h$ counts.
\item Sideways, $i\ge0$: the rows before $v$ inherit their occupancies from rows $i,\dots,h-1$ of $S_d$. Compared with the rows before $u$, this gives $m_d(i)-m_d(h)$, zero when $i=h$. The change of place within the row adds $c$.
\item Outward in the same column, $i\le0$: if $i=0$, then $v$ is in row $-1$, so only the copy at $+1$ precedes its row. If $i<0$, both copies precede the row of $v$, but the original row 0 already precedes $u$. Either way, one extra copy and the new row 0 contribute $m_d(0)+m_{d+1}(0)$, from which we subtract $m_d(h)$.
\item Sideways, $i<0$: the count stops before row $i$ rather than after it. Subtract the occupancy of row $i$ of $S_{d+1}$, namely $m_d(i+1)$, from the preceding expression and add $c$ for the change within the row.
\end{itemize}

If $j=0$, the site $u$ is alone in its row, so $m_d(i)+c\le2$, and in the fourth row of Eq.~\eqref{eq:sp-offsets} $(i+1,j')\in S_d$, so $m_d(i+1)\ge c$. Every ordinary bond therefore satisfies
\begin{equation}
\lambda\le\max\{2,\ m_d(0)+m_{d+1}(0)\}-m_d(h).
\label{eq:sp-offset-bound}
\end{equation}

\subsection{Step 4: bounds by shell}

The occupancies entering Eq.~\eqref{eq:sp-offset-bound} depend on whether the shell reaches the edge of the coordinate range:
\begin{equation}
\begin{array}{c|c|c|c}
d & |S_d| & m_d(h) & m_d(0)\\ \hline
0 & 1 & 0 & 1\\
1\le d<h & 4d & 0 & 2\\
h\ (\text{odd }L) & 2L-2 & 1 & 2\\
h\ (\text{even }L) & 2L-2 & 1 & 1\\
d>h & \le 2L-2 & 2\ (\text{if }S_{d+1}\ne\varnothing) & 0
\end{array}
\end{equation}
For $d<h$ the whole diamond lies within the coordinate range. At $d=h$ every row is occupied, and only two rows hold a single site ($i=\pm h$ for odd $L$, $i=0,h$ for even $L$). For $d>h$ row 0 is empty, and if $S_{d+1}$ exists, then $d<2h$, so row $h$ contains both $(h,\pm(d-h))$. Substituting these values into Eqs.~\eqref{eq:s-decomposition} and \eqref{eq:sp-offset-bound} gives upper bounds on the offset and the span of ordinary bonds, which need not be attained in every shell:
\begin{equation}
\begin{array}{c|c|c}
d & \begin{array}{@{}c@{}}\text{offset}\\\text{bound}\end{array} & \begin{array}{@{}c@{}}\text{span bound}\\|S_d|+\lambda\end{array}\\ \hline
0 & 3 & 4\\
1\le d\le h-2 & 4 & 4d+4\le 2L-4\\
h-1\ (\text{odd }L,\ h\ge2) & 4 & 2L-2\\
h-1\ (\text{even }L,\ h\ge2) & 3 & 2L-1\\
h & 1 & 2L-1\\
h<d<2h & 0 & 2L-2
\end{array}
\label{eq:s-bounds}
\end{equation}
[Table~II in Appendix D.4 of the main text]. Every bound is at most $2L-1$, and it reaches $2L-1$ at $d=h$ and, for even $L$, at $d=h-1$. In the largest shell $S_h$ the first row $h$ holds a single site, so $\lambda\le1$. At $d=h-1$ for even $L$, the coordinate range removes $(0,-h)$ from row 0 of $S_h$, so $\lambda\le3$. In either case an offset larger by one would have given the span $2L$. At $L=3,4$ some rows of the table are empty, but the remaining rows still hold.

\subsection{Step 5: seam bonds and attainment}
\label{sec:s-seam}

A seam bond joins the two end values $h-L+1$ and $h$ of one component.

\begin{itemize}
\item Odd $L$: the ends are $-h$ and $h$, so the two endpoints lie in the same shell, and the span is at most $|S_d|-1$, hence does not exceed $2L-3$.
\item Row seam $(-h+1,j)\to(h,j)$ for even $L$: the endpoint $u$ with component $-h+1$ lies in the last row of $S_d$ and the endpoint $v$ with component $h$ in the first row of $S_{d+1}$. Between them lie only the partner of $u$ in its row, which follows $u$ when $j>0$, and the partner of $v$ in its row, which precedes $v$ when $j<0$. At most one of the two applies, so the span is at most 2.
\item Column seam $(i,-h+1)\to(i,h)$ for even $L$: it joins two sites of the same row like a sideways bond, but $u$ is the second site of its row and $v$ the first, so $\lambda$ is the value in the second or fourth row of Eq.~\eqref{eq:sp-offsets} with $c$ replaced by $-1$. For $i\ge0$, $\lambda\le1$; for $i<0$, $d=h-1+|i|\ge h$, so $m_d(0)+m_{d+1}(0)\le1$ and $\lambda\le0$. The span is therefore at most $|S_d|+1$, hence does not exceed $2L-1$.
\end{itemize}

Every bond falls into one of the cases above, so $R(\pi_{\mathrm{fs}})\le2L-1$. Conversely, $(h,0)$ is the first site of $S_h$, and $(h,-1)$ is the second site of $S_{h+1}$, after $(h,1)$, so
\begin{equation}
\pi_{\mathrm{fs}}(h,-1)-\pi_{\mathrm{fs}}(h,0)=|S_h|+1=2L-1.
\label{eq:s-attain}
\end{equation}
At $L=6$ this is the bond joining ranks 14 and 25. Hence $R(\pi_{\mathrm{fs}})=2L-1$.

\section{Direct proof of the lower bound}
For $L\ge3$, we show that in every order on the periodic $L\times L$ lattice, the effective past contains at least $2L-1$ spins at some step. These are the past spins bonded to the current or a future spin. We adapt the boundary argument from the proof of Theorem~3.1 in Ref.~\cite{paterson1991} to the square lattice. As in Appendix~D.2, we read the order backward. The spins on the outer boundary of the generated set in this reversed order form the effective past in the original order. We seek two sites on this outer boundary in every row but one, and one in the remaining row. A column with just one site left to fill gives us a generated site in every row but one.

In the reversed order, let $A_s$ be the set of the first $s$ sites, and let $s$ be the first step at which some row or column keeps only one site outside $A_s$. By the symmetry between rows and columns, let it be column $k$, let $w=(j,k)$ be its remaining site outside $A_s$, and let $l$ be the row of the site added at step $s$ (necessarily $l\ne j$, since that site lies in column $k$ and differs from $w$). At step $s-1$ every row and column keeps at least two sites outside the generated set.

A row is a cycle of length $L$, so a row that contains a generated site and keeps at least two sites outside holds at least two outer-boundary sites. Every row other than $j$ and $l$ contains the generated site in column $k$ and therefore holds at least two outer-boundary sites at both steps $s-1$ and $s$. Row $j$ holds the outer-boundary site $w$ at both steps, because $w$ has two distinct neighbors in column $k$ (for $L\ge3$) and at least one of them is generated before step $s$. Row $l$ holds at least two outer-boundary sites at step $s-1$ if it contains a site of $A_{s-1}$, and at step $s$ otherwise. At one of the two steps the outer boundary therefore has at least $2(L-2)+1+2=2L-1$ sites.

Formal proofs of the representation-threshold theorem, its many-body extension (Proposition~B2), Proposition~D1, and the lower bound in Sec.~S2 are available in our \href{https://github.com/Axect/NeuralSampler_Lean/tree/50501ffe9cad094923c1cc51b8c9210314eafe67}{Lean~4 repository}.

\bibliography{refs}